\documentclass[11pt]{article}

\usepackage{fullpage}
\usepackage[numbers]{natbib}
\usepackage[auth-sc-lg]{authblk}

\usepackage{amsthm}
\usepackage{amsmath}
\usepackage{amssymb}
\usepackage{mathrsfs}
\usepackage{mathtools}
\usepackage{bbm}
\usepackage{booktabs}
\usepackage{graphicx}
\usepackage{algorithm}
\usepackage[noend]{algpseudocode}
\usepackage[hidelinks]{hyperref}
\usepackage[utf8]{inputenc}
\usepackage[small]{caption}

\usepackage{url}
\usepackage{bm}
\usepackage{soul}
\usepackage{times}
\usepackage{xfrac}
\usepackage{xspace}
\usepackage{csquotes}
\usepackage{needspace}
\usepackage[f]{esvect}
\usepackage[capitalise]{cleveref}
\usepackage[shortlabels]{enumitem}
\usepackage{multirow}

\usepackage{array}

\usepackage{nicefrac}
\renewcommand{\tfrac}[2]{\nicefrac{#1}{#2}}

\usepackage{enumitem}
\setlist[itemize]{topsep=5pt, itemsep=0pt}
\setlist[enumerate]{topsep=5pt, itemsep=0pt}

\usepackage{tikz}
\usetikzlibrary{arrows.meta}

\theoremstyle{plain}
\newtheorem{theorem}{Theorem}
\newtheorem{informaltheorem}{Theorem}

\crefname{informaltheorem}{Theorem}{Theorems}
\Crefname{informaltheorem}{Theorem}{Theorems}
\newtheorem{proposition}{Proposition}
\newtheorem{lemma}{Lemma}
\newtheorem{corollary}{Corollary}

\newtheorem{conjecture}{Conjecture}

\theoremstyle{definition}
\newtheorem{definition}{Definition}

\DeclarePairedDelimiter{\ceil}{\lceil}{\rceil}
\DeclarePairedDelimiter{\floor}{\lfloor}{\rfloor}

\providecommand{\set}[1]{\ensuremath{\{ #1 \}}\xspace}

\providecommand{\card}[1]{\ensuremath{| #1 |}\xspace}
\providecommand{\setbuild}[2]{\ensuremath{\set{#1 \mid #2}}\xspace}
\providecommand{\tuple}[1]{\ensuremath{( #1 )}\xspace}

\newcommand{\Z}{\mathbb{Z}}
\DeclareMathSymbol{\R}{\mathord}{AMSb}{"52}

\DeclareMathOperator{\supp}{supp}
\providecommand{\Expect}[2][]{\ensuremath{%
\ifthenelse{\equal{#1}{}}{\mathbb{E}}{\mathbb{E}_{#1}}%
\left[#2\right]}\xspace}

\newcommand{\indicator}[1]{\ensuremath{\mathbbm{1}_{[#1]}}\xspace}

\providecommand{\Kth}[1]{\ensuremath{{#1}^{\text{th}}}\xspace}

\newcommand{\half}{\sfrac{1}{2}}

\newcommand{\LPlabel}{}

\newenvironment{LP}[3][]{%
\renewcommand{\LPlabel}{#1}
\ifthenelse{\equal{\LPlabel}{}}{%
\[ \begin{array}{ll}
\mbox{#2} & \;\;#3 \\
\mbox{subject to} & \begin{array}[t]{ll}%
}{%
\begin{equation} \begin{array}{ll}
\mbox{#2} & \;\;#3 \\
\mbox{subject to} & \begin{array}[t]{ll}%
}}{%
\ifthenelse{\equal{\LPlabel}{}}{%
\end{array} \end{array} \]}{%
\end{array} \end{array} \label{\LPlabel} \end{equation}}%
}

\providecommand{\Expect}[2][]{\ensuremath{%
\ifthenelse{\equal{#1}{}}{\mathbb{E}}{\mathbb{E}_{#1}}%
\left[#2\right]}\xspace}

\newcommand{\vc}[1]{\mathbf{#1}}

\newcommand{\avec}{\ensuremath{\vc{a}}\xspace}
\newcommand{\avecp}{\ensuremath{\vc{a}'}\xspace}
\newcommand{\acomp}[1]{a_{#1}}
\newcommand{\acompp}[1]{a'_{#1}}

\newcommand{\bvec}{\ensuremath{\vc{b}}\xspace}

\newcommand{\bcomp}[1]{b_{#1}}

\newcommand{\pvec}{\ensuremath{\vc{p}}\xspace}

\newcommand{\pcomp}[1]{p_{#1}}
\newcommand{\pcompp}[1]{p'_{#1}}

\newcommand{\wvec}{\ensuremath{\vc{p}}\xspace}
\newcommand{\wcomp}[1]{p_{#1}}

\newcommand{\xvec}{\ensuremath{\vc{x}}\xspace}

\newcommand{\xcomp}[1]{x_{#1}}

\newcommand{\yvec}{\ensuremath{\vc{y}}\xspace}

\newcommand{\zvec}{\ensuremath{\vc{z}}\xspace}

\newcommand{\zerovec}{\ensuremath{\vc{0}}\xspace}
\newcommand{\onevec}{\ensuremath{\vc{1}}\xspace}

\newcommand{\elec}[1][]{\ensuremath{\ifthenelse{\equal{#1}{}}{\mathcal{E}}{\mathcal{E}_{#1}}}\xspace}
\newcommand{\VOTERS}[1][]{\ensuremath{\ifthenelse{\equal{#1}{}}{\mathcal{V}}{\mathcal{V}_{#1}}}\xspace}
\newcommand{\CANDS}[1][]{\ensuremath{\ifthenelse{\equal{#1}{}}{\mathcal{C}}{\mathcal{C}_{#1}}}\xspace}
\newcommand{\prof}[1][]{\ensuremath{\ifthenelse{\equal{#1}{}}{\vv{\succ}}{\vv{\succ}_{#1}}}\xspace}

\newcommand{\election}[1][]{\ensuremath{\ifthenelse{\equal{#1}{}}{\elec = \tuple{\VOTERS, \CANDS, \prof}}{\elec[#1] = \tuple{\VOTERS[#1], \CANDS[#1], \prof[#1]}}}\xspace}

\newcommand{\alg}{\ensuremath{\mathcal{A}}\xspace}
\newcommand{\cons}{\sim} 
\newcommand{\cost}{\mathsf{cost}}
\newcommand{\dist}{\mathsf{dist}}

\newcommand{\dig}{\ensuremath{G}\xspace}
\newcommand{\nodes}[1][]{\ensuremath{\ifthenelse{\equal{#1}{}}{V}{V_{#1}}}\xspace}
\newcommand{\arcs}[1][]{\ensuremath{\ifthenelse{\equal{#1}{}}{E}{E_{#1}}}\xspace}
\newcommand{\digraph}{\ensuremath{\dig = (\nodes, \arcs)}\xspace}

\newcommand{\girthlb}{\ensuremath{\gamma}\xspace} %
\newcommand{\girth}{\ensuremath{g}\xspace}
\newcommand{\dominator}[1][]{\ensuremath{\ifthenelse{\equal{#1}{}}{N^-}{N^-}_{#1}}\xspace}
\newcommand{\indegree}[2][]{\ensuremath{\ifthenelse{\equal{#1}{}}{\deg^-(#2)}{\deg^-_{#1}(#2)}}\xspace}

\newcommand{\minin}{\ensuremath{\delta^-}\xspace}
\newcommand{\minindegree}[1]{\ensuremath{\delta^-(#1)}\xspace}
\newcommand{\mininratio}[1]{\ensuremath{\delta^-(#1)}\xspace}

\newcommand{\graphclass}{\ensuremath{\mathcal{H}}\xspace}

\newcommand{\tour}{\ensuremath{T}\xspace}
\newcommand{\edges}{\ensuremath{E}\xspace}
\newcommand{\tourelec}{\ensuremath{\dig^{\half}_{\elec}}\xspace}
\newcommand{\tournament}{\ensuremath{\tour = \tuple{\CANDS, \arcs}}\xspace}

\newcommand{\digalpha}{\ensuremath{\dig^\alpha}\xspace}
\newcommand{\edgesalpha}{\ensuremath{\edges^\alpha}\xspace}
\newcommand{\digraphalpha}{\ensuremath{\digalpha = (\CANDS, \edgesalpha)}\xspace}
\newcommand{\digalphaelec}{\ensuremath{\dig^\alpha_{\elec}}\xspace}
\newcommand{\digraphalphaelec}{\ensuremath{\digalphaelec = (\CANDS, \edgesalpha)}\xspace}

\newcommand{\majoritygraphs}[1]{\ensuremath{\mathcal{M}_{#1}}\xspace}

\newcommand{\game}{\ensuremath{\mathcal{G}}\xspace}

\newcommand{\abcgame}{\ensuremath{\game^{\text{\tiny ABC}}}\xspace}

\newcommand{\abcgametourelec}{\ensuremath{\abcgame_{\tourelec}}\xspace}
\newcommand{\abcgamedig}{\ensuremath{\abcgame_\dig}\xspace}

\newcommand{\abcgamedigalphaelec}{\ensuremath{\abcgame_{\digalphaelec}}\xspace}

\newcommand{\abcp}{\ensuremath{p^{\text{\tiny ABC}}}\xspace} %

\newcommand{\allmaximal}[1]{\ensuremath{\mathsf{ABC}(#1)}\xspace}
\newcommand{\allmaximalalpha}[2][\alpha]{\ensuremath{\mathsf{ABC}^{#1}(#2)}\xspace}
\newcommand{\allcover}[1]{\ensuremath{\mathsf{USMC}(#1)}\xspace}

\newcommand{\GV}{\ensuremath{\nu}\xspace}
\newcommand{\GVH}{\ensuremath{\hat{\GV}}\xspace}
\newcommand{\gamevalue}[1]{\ensuremath{\GV\left( #1 \right)}\xspace}

\newcommand{\pluveto}{Plurality Veto\xspace}
\newcommand{\simpluveto}{Simultaneous Plurality Veto\xspace}
\newcommand{\cml}{C1-Maximal Lotteries\xspace}
\newcommand{\abcml}{ABC$\half$-Maximal Lotteries\xspace}
\newcommand{\abcalphaml}{ABC$\alpha$-Maximal Lotteries\xspace}
\newcommand{\usmc}{Uncovered Set Min-Cover\xspace}

\newcommand{\power}{\ensuremath{r}\xspace}
\newcommand{\cl}{\ensuremath{\ell}\xspace}
\newcommand{\glb}{\ensuremath{s}\xspace}
\newcommand{\projv}[1]{\ensuremath{\vc{\pi}^{(#1)}}\xspace}
\newcommand{\proj}[2]{\ensuremath{\pi^{(#1)}_{#2}}\xspace}
\newcommand{\inblockv}[2]{\ensuremath{\vc{\phi}^{(#1)}_{#2}}\xspace}
\newcommand{\inblock}[3]{\ensuremath{\phi^{(#1)}_{#2,#3}}\xspace}
\newcommand{\MC}{\ensuremath{\text{MC}}\xspace}
\newcommand{\MCP}{\ensuremath{\text{MC}'}\xspace}

\newcommand{\num}{\ensuremath{n}\xspace} %
\newcommand{\rs}[2]{\ensuremath{\rho_{#1}(#2)}\xspace} %

\title{The Percentile Distortion of Asymmetric Maximal Lotteries and \\ 
the Surprising Equivalence to the Caccetta-H\"{a}ggkvist Conjecture}

\author[1]{Fatih Erdem Kizilkaya\thanks{Contact Author: Fatih.Erdem.Kizilkaya@gmail.com}}
\author[2]{Yusuf Hakan Kalayci\thanks{Yusuf Hakan Kalayci's work was conducted while he was at the University of Southern California.}}
\author[1]{David Kempe}
\author[1]{Evi Micha}
\affil[1]{\textit{University of Southern California}}
\affil[2]{\textit{IDEAL Institute, University of Illinois Chicago}}

\date{}

\begin{document}

\maketitle

\begin{abstract}
	We study randomized metric distortion under \emph{$\alpha$-percentile objectives} that range from median cost at $\alpha=1/2$ to maximum cost as $\alpha\to1$.
We propose a new and intuitive randomized voting rule we call \abcalphaml, defined as the equilibrium distribution of an asymmetric version of the Condorcet game on the $\alpha$-majority digraph of the election.
The $\alpha$-majority digraph contains an arc from node $i$ to $j$ if and only if strictly more than an $\alpha$ fraction of voters prefer $i$ to $j$.
In our asymmetrically biased Condorcet (ABC) game, Alice and Bob choose nodes, and Alice wins if and only if there is no arc from Bob's node to hers; otherwise, Bob wins.
ABC$\alpha$-maximal lotteries are defined as Alice's equilibrium distributions under the ABC game.

Our main theorem states that the expected $\alpha$-percentile distortion of \abcalphaml is $3+\frac{2}{\floor{1/(1-\alpha)}}$ if and only if the Caccetta-H\"{a}ggkvist (CH) Conjecture holds for all $\alpha$-majority graphs; the restricted conjecture is also called the Thomass\'{e}-Charbit (TC) Conjecture. 
We furthermore show a matching lower bound of $3+\frac{2}{\floor{1/(1-\alpha)}}$ for all weighted tournament rules, i.e., voting rules that take as input only pairwise vote counts rather than the full rankings. 
For arbitrary randomized voting rules, we show a slightly weaker lower bound of $5-2\alpha$, which coincides with the stronger lower bound whenever $\alpha=1-1/s$ for an integer $s$.
Thus, under the CH/TC conjecture, \abcalphaml is optimal among weighted tournament rules, and among all randomized rules for infinitely many values of $\alpha$.

Finally, we prove a weaker but unconditional upper bound of $6-3\alpha$ on the $\alpha$-percentile distortion of \abcalphaml.
We do so by proving a new approximate Caccetta-H\"{a}ggkvist  bound, specifically that every oriented digraph on $n$ vertices with minimum in/out-degree at least $\delta$ has directed girth strictly less than $\frac{3}{2} \cdot \frac{n}{\delta}$. 
This extremal graph theory result improves on a bound of Chv\'{a}tal and Szemer\'{e}di, and is likely of interest in its own right.

\end{abstract}

\section{Introduction}

How well can a voting rule select a winning candidate when voters provide only rankings that reveal which candidates they prefer but not by how much? 
The notion of \emph{distortion} quantifies the suboptimality of a voting rule due to this missing information \citep{procaccia:rosenschein:distortion}. 
In its metric formulation, $n$ voters and $m$ candidates are embedded in an~unknown metric space: each voter ranks candidates from nearest to farthest, with smaller distances indicating stronger preferences \citep{anshelevich:bhardwaj:postl,anshelevich:bhardwaj:elkind:postl:skowron}. 
A voting rule observes only these rankings, 
and its distortion is the worst-case ratio between the social cost of its chosen candidate and that of an optimal candidate, over all elections and all metrics consistent with these rankings.
Distortion thus treats voting rules as approximation algorithms for elections, measuring the loss due to limited ordinal information.

The search for optimal distortion under the \emph{total-cost objective}---the sum of all voter costs---has attracted sustained attention in computational social choice and theoretical computer science.
This pursuit provides a precise quantitative target for exposing structure in social choice, motivating both the design of new (and in some cases very practical) voting rules such as \pluveto \cite{PluralityVeto,VetoCore} and the renewed study of classical notions such as maximal lotteries \cite{kreweras1965,fishburn1984}.
(See \cref{subsec:related-work} for a detailed discussion.)

Yet total cost is only one of the objectives within the original metric distortion framework. 
From the outset, \citet{anshelevich:bhardwaj:elkind:postl:skowron} considered several ways to aggregate voter costs, including the median and maximum cost of voters, and their generalization, the \emph{$\alpha$-percentile objective}. 
This objective equals the ${\floor{\alpha n + 1}^{\text{th}}}$ smallest cost among voters;
it recovers the median cost at $\alpha=\half$ and maximum cost for $\alpha\in[1-\sfrac{1}{n},1)$ as special cases. 

For \emph{deterministic} voting rules, the optimum $\alpha$-percentile cost is quite well understood. 
\citet{anshelevich:bhardwaj:elkind:postl:skowron} already determined the optimal deterministic distortion for the median and maximum costs to be $5$ and $3$, respectively.
Furthermore, they proved that for $\alpha \in [0,\half)$, every voting rule (deterministic or randomized) must have unbounded distortion.
\citet{kApprovalVeto} subsequently extended the lower bound, showing that not only for the median objective, but for all $\alpha \in [\half, 1-\sfrac{1}{m})$, every deterministic voting rule has distortion at least 5. 
They matched this lower bound by proving that the \pluveto voting rule \citep{PluralityVeto} alluded to above achieves the optimal $\alpha$-percentile distortion of 5 for every fixed percentile $\alpha \in [\half, 1-\sfrac{1}{m})$, as well as max-cost distortion 3.\footnote{The guarantees for \pluveto extend to the \emph{$k$-centrum objectives}, which sum the $k$ largest voter costs: 
it attains the optimal \emph{fairness~ratio} of $3$, bounding distortion simultaneously for every $k$ \citep{goel:krishnaswamy:munagala,gkatzelis:halpern:shah:resolving}.}

Much less is known about the $\alpha$-percentile distortion of randomized rules.
\citet{anshelevich:postl:randomized} showed a lower bound of $3$ for the median distortion of any randomized voting rule, and gave a randomized voting rule, \usmc, achieving median distortion (at most) 4.
Interestingly, while one deterministic voting rule (\pluveto) achieves optimal $\alpha$-percentile distortion for all $\alpha$ as well as the total-cost objective, the same phenomenon cannot arise for randomized voting rules:
any randomized rule guaranteeing total-cost distortion at~most $\rho<3$ must have unbounded median distortion.\footnote{Consider two candidates $a=0$ and $b=2$ on the line, with a fraction $1/2+\varepsilon$ of voters preferring $a$. Placing each group arbitrarily close to its preferred candidate makes the median cost of $a$ approach zero while that of $b$ approaches $2$. Thus, finite median distortion forces the rule to choose $a$ deterministically. Keeping the same rankings, instead place the majority just to the left of~$1$ and the remaining voters arbitrarily close to $b$. Choosing $a$ now gives total-cost distortion approaching $(3-2\varepsilon)/(1+2\varepsilon)$, which tends to $3$ as $\varepsilon \to 0$.}
This applies, in particular, to the stable lottery rules behind the recent improvements in total-cost distortion \citep{shah:improving:2026,cai:etal:stable:2026}, and emphasizes the need for genuinely different approaches to achieve optimal $\alpha$-percentile distortion.
Our goal is therefore to understand the $\alpha$-percentile distortion achievable by randomized voting rules, by developing such rules and establishing upper and lower bounds across the percentile spectrum.

\subsection{Our Contributions}

We remarked above that the search for voting rules with low metric distortion for the total-cost objective has led to novel deterministic and randomized voting rules, as well as the discovery of interesting combinatorial structure.
In this work, we show that the same is true for the goal of designing randomized voting rules with low $\alpha$-percentile distortion.
We show that introducing a slight asymmetry into the well-known maximal lotteries \citep{kreweras1965,fishburn1984} allows them to be naturally generalized from tournaments to arbitrary digraphs, and in particular $\alpha$-majority digraphs, which contain an arc from candidate $c$ to candidate $c'$ exactly when more than an $\alpha$ fraction of voters prefer $c$ to $c'$.
The lotteries defined in this way constitute a  very natural voting rule in their own right.
Quite surprisingly, they are optimal among all weighted tournament rules\footnote{Recall that a voting rule is a \emph{weighted tournament rule} (defined formally in \cref{sec:prelims}, along with all other central concepts) if its output depends only on pairwise vote counts, that is, the number of voters preferring candidate $c$ to $c'$, for all pairs $(c,c')$ of candidates (rather than the full rankings).} and among \emph{all} randomized voting rules for all $\alpha$ of the form $\alpha=1-\sfrac{1}{s}$ for integer $s$ if the \emph{Caccetta-H\"aggkvist conjecture} \citep{CH1978,CHSurvey} (or more precisely, its restriction to $\alpha$-majority digraphs, known as the \emph{Thomass\'{e}-Charbit conjecture} \citep{CH_charbit_thesis}) holds. 
Moreover, this connection is an equivalence: our lotteries attain the matching lower-bound guarantee if and only if the Thomass\'{e}-Charbit conjecture holds  (\cref{thm:intro:distortion-via-degrees}).
Thus, the study of $\alpha$-percentile distortion reveals an unexpected connection between one of the most notorious open questions in graph theory and a natural class of voting rules.

We first establish the quantitative targets guiding our work, then present our conceptual contributions and main technical results in turn.

\subsubsection*{\centering Lower Bounds: Setting the Target}

\cref{thm:intro-lower-bound}, proved in \cref{sec:lower_bound}, gives lower bounds on $\alpha$-percentile distortion for arbitrary randomized voting rules, with stronger bounds for weighted tournament rules.

\begin{informaltheorem}[Lower Bounds on Percentile Distortion]
\label{thm:intro-lower-bound}
Fix a percentile $\alpha \in [\half,1)$.
\begin{enumerate}
\item Every randomized voting rule has expected $\alpha$-percentile distortion at least
$5-\frac{2\lfloor\alpha m+2\rfloor}{m}$, which approaches $5-2\alpha$ as the number $m$ of candidates grows. 
\item Every randomized \emph{weighted tournament} rule has expected $\alpha$-percentile distortion at least $3+\frac{2}{\floor{1/(1-\alpha)}}$ as the number $m$ of candidates grows.
\end{enumerate}
\end{informaltheorem} 

Notice that whenever $\alpha=1-\sfrac{1}{s}$ for an integer $s \geq 2$, the two bounds coincide.
However, for other values of $\alpha$, the bound for weighted tournament rules is strictly stronger.
Also observe that for $\alpha=\half$, 
\cref{thm:intro-lower-bound} improves the lower bound on median distortion of \citet{anshelevich:postl:randomized} from 3 to $4-\sfrac{3}{m}$ (for odd $m$) or $4-\sfrac{4}{m}$ (for even $m$).

The first part of \cref{thm:intro-lower-bound} (proven in \cref{thm:lower_bound}) uses cyclic preferences, along with a family of metrics
such that every lottery incurs a large cost relative to the optimum under at least one of them.
The~second~part (proven in \cref{thm:weighted-tournament-lower-bound}) is more intricate: it uses cyclic preferences recursively nested inside other cyclic preferences, of increasing depth.

\subsubsection*{\centering Conceptual Contribution: Asymmetric Maximal Lotteries}

Our quest for randomized voting rules whose percentile distortion matches the lower bounds of \cref{thm:intro-lower-bound} begins by revisiting the Condorcet game underlying \cml
\citep{kreweras1965,fishburn1984,frank:lederer:c1}, the unweighted version of maximal lotteries.\footnote{Recall that a voting rule is an \emph{unweighted tournament rule} if its output depends only on who wins each pairwise comparison, not by how much.}
The \emph{Condorcet game} of an election is a zero-sum game played among two players, Alice and Bob, who choose candidates $a$ and $b$, respectively. 
If the majority of voters prefers $a$ to $b$, Alice wins; if the majority prefers $b$ to $a$, Bob wins.
Ties between distinct candidates are broken arbitrarily (but consistently), so each pair of distinct candidates $(a,b)$ results in a winner. 
When both players choose the same candidate, however, the outcome is considered a tie. 
This convention preserves the symmetry between the players and forces the~game’s value (of Alice) to be zero. 
C1-maximal lotteries are precisely the maximin/equilibrium strategies of this~game.

The convention of considering $a=b$ a tie is not essential.
When we break the symmetry by awarding Alice a win when both players choose the same candidate,
the value \GV of the resulting game---which we will refer to as the \emph{Asymmetrically Biased Condorcet (ABC) game}---becomes an insightful quantity.\footnote{Just like standard C1-maximal lotteries, the ABC-maximal lotteries defined by Alice's equilibrium strategies are Condorcet extensions, i.e., if a candidate pairwise defeats all other candidates, that candidate is chosen with probability 1. Furthermore, the~game's value \GV is 1 if and only if a Condorcet winner exists.}
We show that when the game has value \GV, the percentile distortion is at most $4-\GV$ (\cref{thm:abcalpha-distortion}), and that 
the~ABC~game always has value $\GV \ge 1/m$ (\cref{prop:oriented-game-value}); this  straightforwardly allows us
to improve the~best known upper bounds for unweighted tournament rules under both total cost (\cref{sec:total-cost}) and median cost (\cref{sec:game-value-degree}) by an additive $1/m$.
We further show that the resulting rule is equivalent to \usmc (\cref{prop:abc-min-cover}), thereby sharpening its~distortion bound from $4$ to $4-1/m$, and extending its guarantee from median cost ($\alpha = \half$) to every $\alpha$-percentile objective with $\alpha \in [\half, 1)$ (\cref{cor:abc-distortion}).

However, the real power of this slight change in the definition of the Condorcet game becomes apparent when we generalize it from majority comparisons (tournaments) to general directed graphs (digraphs), in \cref{sec:abc-game}.
The definition of ABC games naturally extends to arbitrary digraphs: Alice and Bob choose nodes $a$ and $b$, respectively, and Alice wins unless there is an arc from $b$ to $a$.
Thus, as the digraph gets sparser, Alice's payoff increases.

For the purpose of analyzing randomized voting rules under the $\alpha$-percentile cost objective, the natural digraphs to consider are $\alpha$-majority digraphs (see, e.g., \citet{mala:majority-voting-paradoxes,CH_charbit_thesis})
generalizing tournaments via supermajority comparisons.
The $\alpha$-majority digraph of an election contains an arc $(c,c')$ if and only if strictly more than $\alpha n$ voters prefer $c$ over $c'$; tournament graphs are, up to the arbitrary orientation for tied candidates, the special case $\alpha=\half$.
We then define \emph{ABC$\alpha$-maximal lotteries} of an election to be exactly Alice's maximin/equilibrium strategies for the~ABC game on the $\alpha$-majority digraph of the election. 
We~denote by \emph{\abcalphaml} the voting rule that returns an~arbitrary (e.g., lexicographically first) ABC$\alpha$-maximal lottery.

\subsubsection*{\centering Main Technical Contributions: Distortion Characterization and Approximate Caccetta-H\"{a}ggkvist}

Our main technical result is the following conditional exact characterization of the $\alpha$-percentile distortion of \abcalphaml.

\begin{informaltheorem}[Characterization]
\label{thm:intro:distortion-via-degrees}
\abcalphaml has expected $\alpha$-percentile distortion at most ${3+\frac{2}{\floor{1/(1-\alpha)}}}$ if and only if every $\alpha$-majority digraph \digraph has a vertex of in-degree at most $\frac{\card{\nodes}}{\floor{1/(1-\alpha)}}$.
\end{informaltheorem}

The proof of \cref{thm:intro:distortion-via-degrees} occupies \cref{sec:abc-game,sec:game-value-distortion,sec:game-value-degree}, through a sequence of intermediate results that establish  several relationships between distortion, game values, and digraph structure which may be of interest in their own right.
Notice that we could not hope for a better bound than \cref{thm:intro:distortion-via-degrees} because \abcalphaml falls into the category of weighted tournament rules, and the bound matches the lower bound on weighted tournament rules from \cref{thm:intro-lower-bound}.
Thus, under the assumption of the theorem, \abcalphaml is the optimal weighted tournament rule.

The question whether every $\alpha$-majority digraph \digraph has a vertex of in-degree at most $\frac{\card{\nodes}}{\floor{1/(1-\alpha)}}$ is precisely the Thomass\'{e}-Charbit (TC) Conjecture \citep{CH_charbit_thesis,CHSurvey}, which has remained open for about 20 years.
The Thomass\'{e}-Charbit Conjecture was formulated as a potentially easier version of, or stepping stone towards, the notorious Caccetta-H\"{a}ggkvist (CH) Conjecture \citep{CH1978,CHSurvey}, which states that every digraph of directed girth strictly more than \girthlb has a node with in-degree less than $\card{\nodes}/\girthlb$.
Because every $\alpha$-majority graph has girth more than $\floor{1/(1-\alpha)}$ (which is easy to see, and we will show for completeness later), a positive resolution of the Caccetta-H\"{a}ggkvist Conjecture would prove that \abcalphaml has optimal $\alpha$-percentile distortion among weighted tournament rules. 

While the Caccetta-H\"{a}ggkvist Conjecture has been open for almost 50 years, several approximation results have been shown: typically, they show that the assumed girth bound implies the existence of a node with in-degree somewhat larger than the bound in the conjecture. (See \cref{subsec:related-work,sec:CH} for a discussion.)
Up to minor adjustments, such approximation results imply corresponding weaker upper bounds on the $\alpha$-percentile distortion.
As our second main technical result, in \cref{sec:CH}, we prove a new approximate in-degree bound under a large-girth assumption, which improves on past bounds for some relevant regimes. 
In particular, it improves the multiplicative coefficient of \citet{2approxCH} from $2$ to $3/2$, which is best possible for bounds of this form.

\begin{informaltheorem}[$\sfrac{3}{2}$-Approximate Caccetta-H\"{a}ggkvist Bound]
\label{thm:intro-caccetta-haggkvist}
For every $r \ge 2$, every oriented digraph \digraph with no directed cycle of length at most $r$ has a vertex with in-degree strictly less than $\sfrac{3}{2} \cdot \sfrac{\card{\nodes}}{r}$.
\end{informaltheorem}

Combined with \cref{thm:intro:distortion-via-degrees}, this bound on in-degrees yields the following bound on the $\alpha$-percentile distortion of \abcalphaml.

\begin{informaltheorem}[Unconditional Distortion Bound]
\label{thm:intro-percentile-bounds}
For every ${\alpha\in[\half,1)}$, \abcalphaml achieves $\alpha$-percentile distortion at most $6-3\alpha$.
\end{informaltheorem}

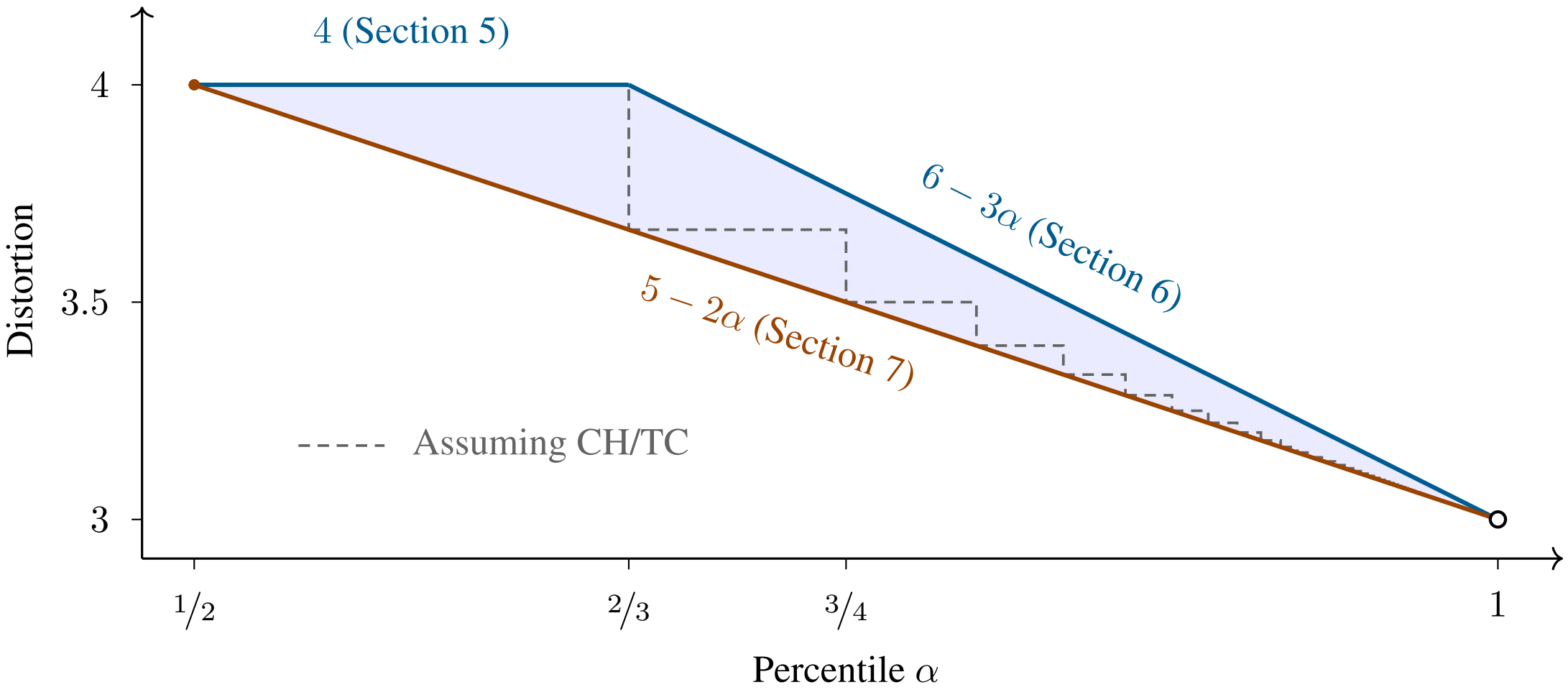
\begin{figure}[!ht]
\centering
\begin{tikzpicture}[x=24cm,y=4cm,font=\small]
    \definecolor{introUpper}{RGB}{0,92,145}
    \definecolor{introLower}{RGB}{155,67,0}
    \definecolor{introCH}{RGB}{100,100,100}
    \fill[blue!8] (0.5,4) -- ({2/3},4) -- (1,3) -- cycle;
    \foreach \k in {2,...,120} {
        \pgfmathsetmacro{\introLeft}{1-1/\k}
        \pgfmathsetmacro{\introRight}{1-1/(\k+1)}
        \pgfmathsetmacro{\introHeight}{3+2/\k}
        \pgfmathsetmacro{\introNext}{3+2/(\k+1)}
        \draw[introCH,densely dashed,line width=0.7pt]
            (\introLeft,\introHeight) -- (\introRight,\introHeight) -- (\introRight,\introNext);
    }
    \draw[introUpper,line width=1.15pt] (0.5,4) -- ({2/3},4)
        node[midway,above=5pt] {$4$ (\cref{sec:game-value-degree})};
    \draw[introUpper,line width=1.15pt] ({2/3},4) -- (1,3)
        node[pos=0.46,above=5pt,sloped] {$6-3\alpha$ (\cref{sec:CH})};
    \draw[introLower,line width=1.15pt] (0.5,4) -- (1,3)
        node[pos=0.46,below=5pt,sloped] {$5-2\alpha$ (\cref{sec:lower_bound})};
    \fill[introLower] (0.5,4) circle[radius=1.5pt];
    \draw[fill=white,line width=0.8pt] (1,3) circle[radius=2pt];
    \draw[->,line width=0.6pt] (0.48,2.91) -- (1.025,2.91);
    \draw[->,line width=0.6pt] (0.48,2.91) -- (0.48,4.18);
    \foreach \x/\introTick in {0.5/{\tfrac12},{0.6666667}/{\tfrac23},0.75/{\tfrac34},1/{1}} {
        \draw (\x,2.91) -- ++(0,-0.025) node[below=2pt] {$\introTick$};
    }
    \foreach \y in {3,3.5,4} {
        \draw (0.48,\y) -- ++(-0.004,0) node[left=2pt] {$\y$};
    }
    \node[below] at (0.75,2.72) {Percentile $\alpha$};
    \node[rotate=90] at (0.433,3.55) {Distortion};
    \draw[introCH,densely dashed,line width=0.7pt] (0.54,3.17) -- (0.573,3.17);
    \node[anchor=west,text=introCH] at (0.578,3.17) {Assuming CH/TC};
\end{tikzpicture}
\caption{Bounds on optimal randomized percentile distortion as $m \to \infty$.
The shaded triangle lies between the lower bound $5-2\alpha$ and the unconditional upper bound $\min\set{4,6-3\alpha}$; its three edges correspond to the indicated sections.
The horizontal edge comes from \abcml' guarantee $4-1/m$ for every percentile; the sloping upper edge comes from \abcalphaml.
The dashed staircase shows the CH-based bound, which meets the lower bound at $\alpha=1-1/k$ for every integer $k \ge 2$.
The endpoint $\alpha=1$ is shown only as a limit.}
\label{fig:intro-percentile-bounds}
\end{figure}

\Cref{fig:intro-percentile-bounds} below illustrates the bounds on optimal randomized percentile distortion.
Selecting between \abcml (\usmc), whose guarantee holds for every $\alpha \in [\half, 1)$, and \abcalphaml, tailored to the chosen percentile $\alpha \in [\half, 1)$, gives the combined upper bound $\min \set{4-1/m, 6-3\alpha}$.
As $m \to \infty$, this becomes the piecewise upper bound: \pagebreak
\[
\text{Optimal $\alpha$-Percentile Distortion} \le
\begin{cases}
4, & \text{if } \alpha \in [\sfrac{1}{2}, \sfrac{2}{3}),\\[2pt]
6-3\alpha, & \text{if } \alpha \in [\sfrac{2}{3}, 1).
\end{cases}
\]

For a more detailed comparison, including bounds derived from other multiplicative and additive approximations to the Caccetta-H\"{a}ggkvist conjecture, see \cref{sec:CH,fig:percentile-prior-bounds}.

\subsubsection*{\centering Proof Overview for \cref{thm:intro:distortion-via-degrees}}

The proof of \cref{thm:intro:distortion-via-degrees} consists of three high-level steps.

First, in \cref{sec:abc-game}, we show that if the ABC game played over the $\alpha$-majority graph of an election \elec has value \GV, then \abcalphaml has $\alpha$-percentile distortion at most $4-\GV$ for \elec.
The proof of this result is fairly standard, using the absence of an arc $(c',c)$ to bound the distortion of $c$ in terms of the distortion of $c'$, then using the game value to show that Alice's distribution is likely to play low-distortion candidates.

Next, in \cref{sec:game-value-distortion}, we show a somewhat weaker version of the converse: that low game value of the ABC game on $\alpha$-majority graphs implies high distortion.
However, this bound does not hold on an instance-by-instance basis, and also applies only to game value bounds of the form $1-2/s$.
Specifically, we show that if there is an election \elec such that the value of the ABC game on its $\alpha$-majority digraph is strictly less than $1-2/s$, for some integer $s \geq 3$, then there exists another election $\elec'$ such that the $\alpha$-percentile distortion of every ABC$\alpha$-maximal lottery for $\elec'$ is strictly more than $3 + 2/s$.
When $\alpha = 1-1/s$ for an integer $s$, the distortion lower bound matches the upper bound of the preceding paragraph.

The proof of this result is technically the most challenging.
From \elec, we construct $\elec'$ as the composition of many copies of \elec with a directed cycle of preferences, whose equilibrium distributions can be cleanly enough characterized.
We use this characterization to show that the game value for the new election is still less than $1-2/s$, but in addition, we can now relate this low game value with Alice's probability of playing certain nodes, and give those nodes high distortion.

Finally, in \cref{sec:game-value-degree}, we relate the game value of \abcalphaml to the minimum in-degrees of $\alpha$-majority digraphs.\footnote{In fact, we show that such a relationship holds for all classes of digraphs closed under extensions.}
While the correspondence again does not hold for each digraph in isolation, it does hold when taken over the class of all $\alpha$-majority digraphs.
Specifically, we let $\delta^-$ denote the supremum, over all $\alpha$-majority digraphs \digraph, of the minimum in-degree of any node in \dig, normalized by the number of nodes of \dig.
That is, $\delta^- = \sup_{\digraph} \min_{u \in \nodes} \indegree[\dig]{u}/\card{\nodes}$, with the supremum taken over $\alpha$-majority digraphs.
Then, the infimum of the values of the ABC game for all $\alpha$-majority digraphs is exactly
$1-2\delta^-$.

The easy direction of the proof of this characterization is to show that a large minimum in-degree results in small game value for Alice: this is witnessed by the uniform strategy for Bob.
For the converse direction, we approximate an arbitrary (non-uniform) optimal strategy for Bob by a uniform strategy over an extension of the original digraph (i.e., identical copies are made of individual nodes). 
Then, under Bob's uniform strategy, Alice's best response is the node of minimum in-degree.

\subsubsection*{\centering Additional Result: Max-Cost Analysis is Tight for Lower-Order Terms}

Our main results focus on the $\alpha$-percentile distortion as the number of candidates $m \to \infty$.
However, note that the first part of \cref{thm:intro-lower-bound} gives a more nuanced bound for every finite $m$. 
It is a natural goal to match the percentile distortion upper and lower bounds even to the low-order terms in terms of $m$, the number of candidates.
For the maximum cost, we do so in \cref{sec:max-cost}, showing that choosing a uniformly random uncovered candidate in the digraph whose arcs capture \emph{unanimous} preference gives distortion exactly $3-2/m$.
This bound matches the lower bound obtained from (the proof of) \cref{thm:intro-lower-bound}.

\subsection{Related Work}
\label{subsec:related-work}

For a broad survey of distortion in social choice, see \citet{anshelevich:filos-ratsikas:shah:voudouris:retrospective}.
\citet{charikar:ramakrishnan:wang:toolkit} survey specifically the two-player games underlying maximal and stable lotteries and their applications to distortion and committee selection.

In the deterministic setting, the search for optimal total-cost distortion has led to the optimal bound of $3$ \citep{gkatzelis:halpern:shah:resolving}, followed by the simple \pluveto algorithm \citep{PluralityVeto} and its refinement into \simpluveto, rules designed for practical use \citep{VetoCore}.
The methods and structural insights developed along the way have since inspired further mechanisms \citep{BestOfBothDistortionWorlds,learning_augmented,ebadian:halpern:micha:elicited,frank:lederer:c1,charikar:ramakrishnan:tan:wang:tournament,kApprovalVeto,ye:half:2026} 
and found applications across a~broad range of collective decision problems \citep{amanatidis:anshelevich:jerrett:voudouris:group-fair,voudouris:obnoxious-distributed,kellerhals:peters:proportional-clustering,lederer:proportional-rank-aggregation,han:anshelevich:compatible-objectives,jerrett:han:anshelevich:line-up,kizilkaya:aggarwal:micha:social-welfare}. 
The framework has also revealed connections to classical notions of proportionality, veto power, and Condorcet winning sets \citep{petersNote2023,nguyen:song:lin:few:preliminary,peters:distortion:condorcet:2026,cai:etal:stable:2026}.

For randomized rules, i.e., lotteries over candidates evaluated by expected social~cost, recent advances have nearly closed the gap between the best upper and lower bounds.
The problem's simple formulation and persistent technical difficulty have made it a central benchmark in computational social choice.
A recent series of improvements offers a particularly vivid illustration of this role.
Independent work by \citet{frank:improved:2026} and \citet{ye:half:2026} improved the upper bound from $2.753$ \citep{breaking_barrier} to $2.5$.
\citet{shah:improving:2026} lowered the bound to $2.3282$ and later sharpened it to $2.13609$ for random-size stable lotteries.
\citet{cai:etal:stable:2026} obtained an upper bound of $2.1248$ using a more general family of stable lotteries, leaving a gap of less than $0.013$ from the lower bound of $2.11264$ established by \citet{charikar:ramakrishnan:randomized-distortion}.
This pursuit has brought renewed attention to the classical notion of maximal lotteries \citep{breaking_barrier,frank:improved:2026,ye:half:2026}
and spurred the~development of voting rules based on stable lotteries \citep{charikar:ramakrishnan:tan:wang:tournament,shah:improving:2026,cai:etal:stable:2026}.

Approximations to CH take both multiplicative and additive forms; see \cite{CHSurvey,reiher:girth:2026} for surveys.
Let $\digraph$ be a simple digraph with $k=\card{\nodes}$ nodes, girth $g$ and minimum in-degree $\minin$.
\citet{2approxCH} proved that $g\le 2k/(\minin+1)$ and $g\le k/\minin+2500$.
The additive constant was reduced to $304$ by \citet{nishimura:short:1988} and to $73$ by \citet{shen:ch:2002}.
\citet{shen:ch:2002} also obtained $g\le3\ceil{\lambda k/\minin}$, where $\lambda=\ln((2+\sqrt7)/3)$ and $3\lambda\approx1.312$.
For oriented~digraphs, our bound in \cref{thm:intro-caccetta-haggkvist} gives $g\le3k/2\minin$, which is strictly stronger exactly on the~intervals $(j-1)/\lambda<k/\minin<2j$, for $j=2,\ldots,7$.

Our definition of ABC games can be considered as a digraph analogue of hide-and-seek games on undirected graphs considered under the broad umbrella of \emph{security games} \citep{tambe:security-games-book}.
In particular, \citet{fisher:games:1991,fisher:fractional:2002} defines and analyzes a so-called \emph{Fox and Rabbit game} in which the rabbit hides at a node of an undirected graph, while the fox probes a node.
In the open-neighborhood variant, the rabbit is caught exactly when its vertex is adjacent to the fox's (in the closed-neighborhood variant, the rabbit is also caught if both choose the same vertex). 

Beyond metric preferences, distortion was studied in a utilitarian model, in which the implicit goal is to maximize the sum of voters' utilities for the elected candidate \citep{BCHLPS:utilitarian:distortion}.
To allow for meaningful guarantees, work in this area generally imposes 
unit-sum or unit-range normalizations \citep{BCHLPS:utilitarian:distortion}.
\citet{ebadian:kahng:peters:shah:optimized-distortion} obtain optimal $\Theta(\sqrt m)$ randomized distortion in both models and connect ordinal welfare guarantees with proportional fairness.
The framework also extends to settings such as committee selection, matching, sortition, and rank aggregation \citep{caragiannisMetricDistortionMultiwinner2022,anari:charikar:ramakrishnan:distortion-metric-matching,caragiannis:micha:peters:sortition,kizilkaya:aggarwal:micha:social-welfare}.
Other work varies the available information, studying limited pairwise comparisons, cardinal queries, and predictions \citep{ebadian:halpern:micha:elicited,limited2,learning_augmented}.

\section{Preliminaries} \label{sec:prelims}

Throughout, we use bold lowercase letters to denote vectors.
We denote the~$i^{\text{th}}$ element of a vector $\xvec$ by~$\xcomp{i}$.
Given a set $S$, let $\Delta_S$ denote the probability simplex over $S$, that is, the set of non-negative weight vectors over $S$ that add to 1.
Given  $\xvec \in \Delta_S$, we use $\supp(\xvec) = \setbuild{i \in S}{\xcomp{i} > 0}$ to denote the support of $\xvec$. \linebreak
For any positive integer $k$, let $[k] :=\set{1, \ldots, k}$.

An \emph{election} is a triple \election, where $\VOTERS$ is a set of $n$ \emph{voters}, $\CANDS$ is a set of $m$ \emph{candidates}, and $\prof = (\succ_v)_{v \in \VOTERS}$ is a \emph{ranking profile}.
Each ranking $\succ_v$ is a total order on $\CANDS$, where $a \succ_v b$ means that voter $v$ (strictly) \emph{prefers} $a$ to $b$.
 
 A \emph{randomized voting~rule} $\alg$ is an algorithm that, given an election \election as input, returns a \emph{lottery} ${\alg(\elec) \in \Delta_{\CANDS}}$, that is, a~probability distribution over candidates.
A \emph{deterministic voting rule} is a~randomized voting rule such that $\alg(\elec)$ is always supported on a single candidate.

\subsection{Metric Distortion}

We specify voter–candidate distances by a function $d:\VOTERS\times\CANDS\to\R_{\geq0}$ satisfying the \emph{quadrilateral inequality} $d(v,c) \le d(v,c')+d(v',c')+d(v',c)$ for all $v,v' \in \VOTERS$ and $c,c'\in\CANDS$. 
By \citet{goel:krishnaswamy:munagala}, this condition is necessary and sufficient for $d$ to extend to a pseudometric on $\VOTERS\cup\CANDS$. 
We refer to these distance functions as \emph{metrics} and use the same notation for a pseudometric extension when needed.
	
The key assumption in the notion of metric distortion is that rankings are induced by some metric which is not available to the decision maker, but is consistent with the observed rankings in the following sense.
Given an election \election, we say that a metric $d: \VOTERS \times \CANDS \to \R_{\geq 0}$ is \emph{consistent with $\prof$}, and write $d \cons \prof$, if $d(v, c) \leq d(v, c')$ for all $v \in \VOTERS$ and $c, c' \in \CANDS$ such that $c \succ_v c'$.

For a metric $d \cons \prof$, the distance $d(v,c)$ is the \emph{cost} to voter $v$ if candidate $c$ wins.
The notion of metric distortion can then be defined with respect to different social cost objectives, which aggregate voter costs into a single number, such as the total cost, the median cost, or the maximum cost.
Here, we focus specifically on $\alpha$-percentile cost objectives; some results for the total-cost objective are given in Appendix~\ref{sec:total-cost}.

Given a percentile parameter $\alpha \in [0,1)$, the \emph{$\alpha$-percentile cost} \citep{anshelevich:bhardwaj:elkind:postl:skowron} of a candidate $c$ under a metric $d \cons \prof$ is defined by $\cost^\alpha_d(c) = \min^{\floor{\alpha n + 1}}_{v \in \VOTERS} d(v,c)$, that is, the $(\floor{\alpha n}+1)^{\text{st}}$ smallest voter cost of candidate $c$.
Note that the family of $\alpha$-percentile cost objectives subsumes both the median-cost objective, obtained when $\alpha=\sfrac{1}{2}$, and the max-cost objective, obtained when $\alpha \in [1-\sfrac{1}{n}, 1)$.

We extend this notation to lotteries by taking expectations, 
that is, given a lottery $\wvec \in \Delta_{\CANDS}$, 
we write $\cost^{\alpha}_d(\wvec) = \Expect[c \sim \wvec]{\cost^{\alpha}_d(c)} = \sum_{c \in \CANDS} \wcomp{c} \cdot \cost^{\alpha}_d(c)$.
 
\begin{definition}[$\alpha$-Percentile Distortion]
Given an election \election and $\alpha$, the \emph{$\alpha$-percentile distortion} of a lottery $\wvec \in \Delta_{\CANDS}$ is the largest possible ratio between the cost of~$\wvec$ and that of an optimal candidate, over all metrics~${d \cons \prof}$:

\[
\dist^{\alpha}_{\elec}(\wvec) := \sup_{d \cons \prof} \frac{\cost^{\alpha}_d(\wvec)}{\min_{c \in \CANDS} \cost^{\alpha}_d(c)}.
\]

Given a randomized voting rule $\alg$ and constant $\alpha \in [0, 1)$, the \emph{$\alpha$-percentile distortion} of $\alg$ is $\dist^\alpha(\alg) := \sup_{\elec} \dist^\alpha_{\elec}(\alg(\elec))$. 
That is, the distortion is the worst-case distortion over all elections.
\end{definition}

For all $\alpha \in [0, \half)$, the $\alpha$-percentile distortion of every deterministic voting rule is unbounded \citep{anshelevich:bhardwaj:postl, anshelevich:bhardwaj:elkind:postl:skowron}.
This lower bound extends immediately to randomized rules, since the $\alpha$-percentile cost of a lottery is defined in expectation. 
Hence, we will restrict our attention to the case $\alpha \in [\half, 1)$.

\subsection{Digraphs}

We extensively use directed graphs (digraphs) as an analysis tool.
See \citet{bang-jensen:gutin:digraphs} for a~comprehensive reference and source of notation.
We write $\dig=(\nodes,\arcs)$ for a digraph with node set $\nodes$ and arc set \arcs.
All our~digraphs will be \emph{simple}, i.e., contain no self-loops or parallel arcs.
A digraph is called \emph{oriented} if it contains neither self-loops nor 2-cycles, i.e., for each pair of nodes $i, j \in \nodes$, it contains at most one of the arcs $(i,j)$ and $(j,i)$.
The~\emph{girth} of a~digraph~$\dig$, denoted by $\girth(\dig)$, is the length of its shortest cycle; we write $\girth(\dig)=\infty$ if $\dig$ is acyclic.

We write $\dominator(i) = {\setbuild{j \in \nodes}{(j, i) \in \arcs}}$ for the in-neighborhood of node $i$. 
The in-degree of node $j$ is then simply the size of the in-neighborhood, $\indegree{j} = \card{\dominator(j)}$.
When necessary, we will subscript this notation with the digraph \dig with respect to which the neighborhood is considered.
For any digraph \digraph, we write $\minindegree{\dig} = \min_{j \in \nodes} \indegree{j}$ for the minimum in-degree.
As discussed in the introduction, a key quantity in our analysis is the minimum normalized in-degree over a class of graphs.
For any set \graphclass of digraphs, we define the \emph{minimum normalized in-degree} to be 
\begin{equation}
  \mininratio{\graphclass}
  = \sup_{\digraph \in \graphclass} \minindegree{\dig}/\card{\nodes}.
\end{equation}
That is, \mininratio{\graphclass} is the minimum in-degree, normalized by the number of nodes, which is guaranteed to be achieved by at least one node in \dig for each $\dig \in \graphclass$.

We extend the social-choice notion of the \emph{uncovered set} to general digraphs. 
In the tournament of an~election, defined below, a candidate \emph{covers} another if every candidate defeating the former also defeats the latter. Equivalently, the former’s in-neighborhood is a strict subset of the latter’s. We use this inclusion condition to define covering in general digraphs.

\begin{definition}[Uncovered Set]
	Given a simple digraph \digraph, 
	we say that node~$i$ \emph{covers} node~$j$ if $\dominator(i) \subsetneq \dominator(j)$.\footnote{This condition implies that $(j,i) \notin \arcs$: 
	otherwise $j \in \dominator(i) \subsetneq \dominator(j)$, 
	contradicting the fact that $\dig$ has no self-loops.}
	The~uncovered set of a simple digraph $\dig$, denoted by $U(\dig)$, is the set of nodes not covered by any other~node.
\end{definition}

We will use the standard notions of composition and extension of digraphs.
Given a simple digraph \digraph with $k=\card{\nodes}$ nodes, and (node-disjoint) digraphs $H_1 = (\nodes[1], \arcs[1]), \ldots, H_k = (\nodes[k], \arcs[k])$, 
the~\emph{composition $\dig[H_1, H_2, \ldots, H_k]$} (also called substitution) is obtained by replacing each vertex $i$ of \dig with the digraph $H_i$. 
More~precisely, the~nodes are $\bigcup_{i=1}^k \nodes[i]$, and the arcs are $\bigcup_{i=1}^k \arcs[i] \cup \setbuild{(u_i, v_j)}{u_i \in \nodes[i], v_j \in \nodes[j], (i,j) \in \arcs}$.
For the specific case when each of the $H_i$ is an independent set (i.e., they do not contain any arcs), $\dig[H_1, H_2, \ldots, H_k]$ is called an \emph{extension} of \dig.

A class \graphclass of digraphs is \emph{closed under composition/substitution} if for every \digraph with $k=\card{\nodes}$ vertices and $H_1, \ldots, H_k$ such that $\dig, H_1, \ldots, H_k \in \graphclass$, the composition $\dig[H_1, \ldots, H_k]$ is also in \graphclass.
It~is \emph{closed under extension} if for every digraph $\dig \in \graphclass$, all extensions of \dig are also in \graphclass.
By definition, any class of digraphs that contains every arcless digraph and is closed under composition is also closed under extensions.

\subsection{Tournaments and Majority Digraphs}
A digraph $\dig = (\nodes, \arcs)$ containing, for each pair $(i,j)$, exactly one of the arcs $(i,j)$ or $(j,i)$ is called a \emph{tournament}.
A common example in social choice is the \emph{majority tournament graph} of an election, which contains the arc $(i,j)$ whenever more than half of the voters prefer $i$ to $j$, with pairwise ties broken arbitrarily. 
We allow the majority threshold to vary through the following notion of $\alpha$-majority digraphs.

\begin{definition}[$\alpha$-Majority Digraphs, see, e.g., \citet{mala:majority-voting-paradoxes,CH_charbit_thesis}] \label{def:dominance_graphs}
	Given a percentile $\alpha \in [\half, 1)$, candidate $c$ \emph{$\alpha$-defeats} candidate $c'$ if (strictly) more than an $\alpha$ fraction of voters prefer $c$ to $c'$, that is,  
	\[{\card{\setbuild{v \in \VOTERS}{c \succ_v c'}} \ge \floor{\alpha n + 1}}.\]
	The \emph{$\alpha$-majority digraph} of an~election \election is the digraph \digraphalphaelec where $(c, c') \in \edgesalpha$ if and only if $c$ $\alpha$-defeats $c'$.
	We denote the class of $\alpha$-majority digraphs of finite elections by \majoritygraphs{\alpha}.
\end{definition}

Note that each $\alpha$-majority digraph $\digalphaelec$ for $\alpha \ge \half$ is oriented.
Furthermore, as alluded to before the definition, the $\half$-majority digraph $\dig^{\half}_{\elec}$ of an election $\elec$ is ``essentially'' the election's tournament graph: it can be completed to the election's tournament by orienting pairwise ties (the only missing arcs) arbitrarily.

The following lemma, proved in \cref{app:other-proofs}, constructively shows that $\alpha$-majority digraphs are closed under composition.

\begin{lemma}
\label{lem:majority-substitution}
Fix an $\alpha\in[\half,1)$.
Let $\digraph \in \majoritygraphs{\alpha}$ and $H_i\in\majoritygraphs{\alpha}$ for every $i\in\nodes$, with corresponding (disjoint) elections $\election[\dig], \election[i], i \in \nodes$.
Consider an election \election with candidates $\CANDS = \biguplus_{i \in \nodes} \CANDS[i]$ and voters $\VOTERS = \VOTERS[\dig] \times \prod_{i \in \nodes} \VOTERS[i]$.
The voter $v = (v_{\dig},(v_i)_{i\in\nodes}) \in \VOTERS$ ranks the candidates as follows.
Let $c \in \CANDS[i], c' \in \CANDS[i']$ be two candidates: if $i \neq i'$, then $v$ ranks $c$ ahead of $c'$ if and only if $v_{\dig}$ ranks $i$ ahead of $i'$.
If $i=i'$, then $v$ ranks $c$ ahead of $c'$ if and only if $v_i$ ranks $c$ ahead of $c'$.

Then, the $\alpha$-majority digraph of \elec is exactly equal to the composition $\dig[H_1, H_2, \ldots, H_{\card{\nodes}}]$.
In particular, $\dig[H_1, H_2, \ldots, H_{\card{\nodes}}] \in \majoritygraphs{\alpha}$, so 
$\majoritygraphs{\alpha}$ is closed under composition, and hence also under extensions.\end{lemma}

\section{Asymmetrically Biased Condorcet (ABC) Game and Lotteries}
\label{sec:abc-game}

We begin with the \emph{Condorcet game} underlying \cml, a classical randomized tournament rule introduced by \citet{kreweras1965} and popularized by \citet{fishburn1984}.
In this zero-sum game, Alice and Bob simultaneously choose nodes of a tournament.
If their choices differ, the player whose node has an arc to the other's wins, receiving payoff $+1$ while the other receives $-1$; if they choose the same node, both receive~$0$.
The unique equilibrium of this game (which is symmetric) defines \cml.
Appendix~\ref{sec:c1-maximal-lotteries} gives a formal review and proves that \cml has $\alpha$-percentile distortion at most $4$ for every $\alpha\in[\half,1)$, and establishes an asymptotically matching lower bound for every unweighted tournament rule. 

One of our main conceptual contributions is an asymmetric variant in which Alice also wins when both players choose the same node: the \emph{asymmetrically biased Condorcet (ABC) game}.
Equivalently, Bob wins exactly when there is an arc from his chosen node to Alice's, and Alice wins otherwise.
This game can be naturally played on arbitrary loop-free digraphs, and applying it to $\alpha$-majority digraphs yields maximal lotteries that adapt to the percentile objective.
We first define the game and its associated lotteries in full generality, then bound their $\alpha$-percentile distortion in terms of the game's value.

\subsection{The ABC Game on General Digraphs}
\label{sec:ABC-game-general}

\begin{definition}[ABC Game on Digraphs]
	The \emph{asymmetrically biased Condorcet (ABC) game} over a simple digraph \digraph, denoted by~$\abcgamedig$, is a zero-sum game in which Alice and Bob choose nodes $a,b \in \nodes$, respectively.
	Alice's payoff is
	\[
	\abcp_A(a,b)=
	\begin{cases}
		-1, & \text{if } (b,a) \in \arcs,\\
		+1, & \text{otherwise}.
	\end{cases}
	\]
    Bob receives the opposite payoff $-\abcp_A(a,b)$.
\end{definition}

Because the game is zero-sum, all (mixed) Nash equilibria give the same payoff to Alice (and hence to Bob), and we consider Alice's payoff under any of the equilibrium strategies the \emph{value} of the game \gamevalue{\abcgamedig}.

Analogous to the definition of \cml as the equilibrium strategies under the~Condorcet game, 
we will define ABC maximal lotteries as Alice's equilibrium strategies for the~ABC~game.
However, for analysis purposes, we want to restrict attention to equilibrium strategies supported only on the uncovered set of \digraph.
We first observe that such equilibria exist; the proof of the following proposition is given in \cref{app:abc-game-proofs}.

\begin{proposition} \label{prop:uncovered-equilibrium}
For every simple digraph \digraph, the ABC game $\abcgamedig$ has a Nash equilibrium $(\avec,\bvec)$ such that $\supp(\avec) \subseteq U(\dig)$.
\end{proposition}

We are now ready to formally define ABC-maximal lotteries. 

\begin{definition}[ABC-Maximal Lotteries on a digraph] 
\label{def:abcml}
    For an arbitrary simple digraph $\digraph$, the~set of \emph{ABC-maximal lotteries} on $\dig$, denoted by  $\allmaximal{\dig}$, is the set of all of Alice's equilibrium strategies supported on $U(\dig)$, i.e.,
    \[
    \allmaximal{\dig} = \setbuild{\avec \in \Delta_{\nodes}}{\supp(\avec) \subseteq U(\dig) \text{ and } (\avec, \bvec) \text{ is a Nash equilibrium of } \abcgamedig \text{ for some } \bvec \in \Delta_{\nodes}}.
    \]
\end{definition} 

Note that $\allmaximal{\dig} \neq \emptyset$ by \cref{prop:uncovered-equilibrium}.

\subsection{ABC-Maximal Lotteries for Elections}
\label{sec:abc-general-election}

We can now define the ABC$\alpha$-maximal lotteries for an \emph{election} simply as the ABC-maximal lotteries for the $\alpha$-majority graph of the election.

\begin{definition}[\abcalphaml] \label{def:abcalphaml}
	Given an election \election and a percentile $\alpha \in [\half, 1)$, 
    the ABC$\alpha$-maximal lotteries of \elec, denoted by \allmaximalalpha{\elec}, are the ABC-maximal lotteries of the digraph~\digalphaelec, i.e., $\allmaximalalpha{\elec} = \allmaximal{\digalphaelec}$.
    We refer to the weighted randomized tournament rule returning an arbitrary lottery from $\allmaximalalpha{\elec}$ as \abcalphaml.
\end{definition}

We next show that our definition of \abcalphaml with $\alpha=\half$ (i.e., for tournaments) subsumes the randomized social choice rule \textsc{Uncovered Set Min-Cover} of \citet{anshelevich:postl:randomized}.
As a corollary (\cref{cor:abc-distortion}), our tighter analysis of \abcalphaml will also yield a slightly improved bound on the distortion of \textsc{Uncovered Set Min-Cover}.

\begin{definition}[\usmc]
	Given a tournament \tournament, let $S = \tuple{U, \edges_U}$ denote the~subgraph of $\tour$ induced by the uncovered set of $\tour$,
	 that is, $U = U(\tour)$ and $\arcs_{U} = {\setbuild{(i, j) \in \arcs}{i \in U \text{ and } j \in U}}$.
	The~randomized tournament rule \usmc is defined as a lottery $\pvec \in \Delta_{U}$ obtained as the optimal solution to the following LP:

    \begin{LP}[eq:LP-min-cover]{Minimize}{p_{\max}}
		  \sum_{(c,c') \in \edges_U} \pcomp{c'} \le p_{\max} & \text{for all } c \in U \\
		  \sum_{c \in U} \pcomp{c} = 1 \\
		  \pcomp{c} \ge 0 & \text{for all } c \in U.
	\end{LP}

    More precisely, we let $\allcover{T}$ denote the set of all optimal solutions $\pvec$ to the linear program \eqref{eq:LP-min-cover}.
\end{definition}

\begin{proposition} \label{prop:abc-min-cover}
	\textsc{Uncovered Set Min-Cover} is equivalent to \abcml, in the following sense.
    Let \election be an arbitrary election, and let \tournament be the tournament graph of $\elec$. 
    Then, $\allcover{\tour} = \allmaximal{\tour}$. 
\end{proposition}

\begin{proof}
    Let $U := U(\tour)$ denote the uncovered set of $\tour$. 
    The last two constraints of LP~\eqref{eq:LP-min-cover} express that Alice plays a distribution over the uncovered set $U$.
    The objective and constraints on $p_{\max}$ express the objective for Alice to minimize, over all deterministic vertex choices $j$ for Bob, the probability that $j$ has an arc to Alice's vertex $i$ drawn from the distribution $\pvec$.
    This objective is equivalent to maximizing the probability that $j$ has \emph{no} arc to $i$, which is --- up to linear scaling --- Alice's objective in the ABC game on $\tour$.

    The LP~\eqref{eq:LP-min-cover} expresses a maximin objective for Alice, but because the game is zero-sum, a strategy is maximin if and only if it is an equilibrium strategy. 
    This completes the proof.
\end{proof}

\subsection{An Upper Bound on the Distortion of \texorpdfstring{\abcalphaml}{ABC-alpha-Maximal Lotteries}}

The following theorem, central to our approach, shows that the value of the ABC game on \digraphalphaelec yields an upper bound on the $\alpha$-percentile distortion of \abcalphaml; for $\alpha$ of the form $\alpha=1-1/s$ for integer $s$, our results in \cref{sec:game-value-distortion} show that this bound is tight.

\begin{theorem} \label{thm:abcalpha-distortion}
	For every election \election and percentile $\alpha \in [\half,1)$, \abcalphaml has $\alpha$-percentile distortion at most $4 - \gamevalue{\abcgamedigalphaelec}$.
    More precisely, for every equilibrium strategy ${\avec \in \allmaximalalpha{\elec}}$, 
    \[ 
    \dist^\alpha_{\elec}(\avec) \leq 4-\gamevalue{\abcgamedigalphaelec}.
    \]
\end{theorem}

The theorem is proved in \cref{app:abc-game-proofs}.
The high-level idea is to upper-bound the cost of candidates in the uncovered set, and (more tightly) candidates without an arc from the optimal candidate.
Then, we exploit the high game value to show that Alice's strategy must be sufficiently supported on the latter type of candidate.

\section{Distortion Lower Bounds from Small Game Values}
\label{sec:game-value-distortion}

\cref{thm:abcalpha-distortion} gives an upper bound on distortion in terms of the game value.
\cref{thm:abc-equivalence} establishes a (slightly restricted) converse: an $\alpha$-majority graph with game value below $1-2/s$ can be used to construct an election where every ABC$\alpha$-maximal lottery has distortion greater than $3+2/s$. 

\begin{theorem}
\label{thm:abc-equivalence}
Let $H=(\nodes[H], \arcs[H]) \in \majoritygraphs{\alpha}$ be an $\alpha$-majority digraph such that $\gamevalue{\abcgame_H} < 1-2/\glb$ where $\glb=\floor{1/(1-\alpha)}$.
Then, there exists an election \elec such that the $\alpha$-percentile distortion of every ABC$\alpha$-maximal lottery for $\elec$ is strictly more than $3 + 2/\glb$, i.e., $\dist_{\elec}^{\alpha}(\avec) > 3 + 2/\glb$ for all $\avec \in \allmaximalalpha{\elec}$.
\end{theorem}

For the choice $\glb=\floor{1/(1-\alpha)}$, the implication also holds vacuously when $\alpha\in[\half,2/3)$: then $\glb=2$, so the hypothesis requires $\gamevalue{\abcgame_H}<0$, whereas every ABC game on an oriented digraph has strictly positive value by \cref{prop:oriented-game-value}. The case of interest is therefore $\alpha\geq2/3$. 
The rest of this section is devoted to proving \cref{thm:abc-equivalence}. 
All omitted proofs are given in \cref{sec:section4-missing-proofs}.

\subsection{High-Level Proof Idea}

Ideally, we would like to design a metric directly on the digraph $H$ such that nodes which Alice plays with high probability have high cost.
Unfortunately, without knowing anything about the structure of $H$, it is not clear how to design such a metric, while simultaneously giving low cost to a node which Alice does not play (or is very unlikely to play).
Instead, we build a new digraph $G$, using digraph composition.
Specifically, our construction is based on a directed cycle $C$ of length $\cl = \power \cdot \glb + 1$ in which each node has an arc to the $\power$ next nodes on the cycle.
$C$ has the property that the value of the ABC game is only slightly above $1-2/\glb$  (our target), and the difference converges to 0 as $\power \to \infty$.
By composing the graph with $\cl-1$ copies of $H$, i.e., ``inserting'' a copy of $H$ into all but one of the vertices of $C$, we then push the game value \emph{below} $1-2/\glb$ again.
We refer to the copy of $H$ inserted into the \Kth{i} node of $C$ as \emph{block $i$}.

This new composed digraph $G$ has the property that at the level of blocks, Alice's and Bob's equilibrium strategies can be sufficiently cleanly characterized.
In particular, let $0$ denote the vertex of $C$ that has not been replaced
by a copy of $H$. We show that Alice assigns fairly high probability  to the copies of $H$ replacing the next $\power$ vertices after $0$
along the cycle. We then substitute two nodes $c_0, c^*$ into this node, with an arc from $c_0$ to $c^*$.
Because $c^*$ is covered, Alice cannot play it.
We then design a metric under which $c^*$ has cost 1, while all the nodes in the next \power blocks have cost 5.
This metric then witnesses the claimed distortion bound.
We now fill in the details of this outline.

Let $H=(\nodes[H], \arcs[H]) \in \majoritygraphs{\alpha}$ be an $\alpha$-majority digraph such that $\gamevalue{\abcgame_H} < 1-2/\glb$, for some integer $\glb \geq 3$, and write $\GVH = \gamevalue{\abcgame_H} < 1-2/\glb$.
Let $\power \geq 1$ be an integer; we will later let $\power \to \infty$.
Let $\cl=\glb \power + 1$. 
For the rest of this section, all integer arithmetic will be modulo \cl, even though we will typically not notate this explicitly.

Let $C = \vec{C}_{\cl}^{\power}$  be the \Kth{\power} power of the directed \cl-cycle $\vec{C}_{\cl}$, i.e., the digraph on node set $\set{0,\ldots,\cl-1}$ in which each node points to the next \power nodes in cyclic order.
That is, $(i,j)$ is an arc of $C$ if and only if $1 \leq (j-i)\bmod \cl \leq \power$.
Let $P=(c_0 \to c^*)$ denote the directed path of length 2 on nodes/candidates $c_0, c^*$, and let 
$G = C[P,H,H,\ldots,H]$
be the composition in which node 0 of $C$ is replaced with $P$, and all nodes $i \neq 0$ are replaced with disjoint copies of $H$.
Let $\nodes[G], \arcs[G]$ be the nodes and arcs of $G$.
Because $C, P, H \in \majoritygraphs{\alpha}$\footnote{For $H$ by assumption; for $P$ by a unanimous profile. 
For $C$, we explicitly construct an election realizing it as an $\alpha$-majority digraph in Section~\ref{subsec:elec-construction}.}, by \cref{lem:majority-substitution}, so is $G$.

We write \nodes[i] for the vertices in the copy of the digraph $H$ that was substituted for node $i \in C$, so $\card{\nodes[0]} = 2$ and $\card{\nodes[i]} = \card{\nodes[H]}$ for all $i \neq 0$.
We will refer to \nodes[i] as the \Kth{i} \emph{block} of $G$.

\subsection{Game Decomposition and the Reduced Game}

Our analysis is centered on decomposing the ABC game on $G$ into games played between blocks (when Alice and Bob choose different blocks) and within blocks (when both choose the same block).
For a mixed strategy $\wvec \in \Delta_{\nodes[G]}$, we write $\projv{\wvec} \in \Delta_{\set{0, \ldots, \cl-1}}$ for the projection onto $C$, i.e., $\proj{\wvec}{i} = \sum_{u \in \nodes[i]} \wcomp{u}$.
We can then think of either Alice or Bob as choosing a node $u \in \nodes[G]$ as follows: first, choose a block $i$ according to the distribution \projv{\wvec}.
Subsequently, choose the specific node $u \in \nodes[i]$ with conditional probabilities $\inblock{\wvec}{i}{u} = \wcomp{u}/\proj{\wvec}{i}$.
Let $\inblockv{\wvec}{i} = (\inblock{\wvec}{i}{u})_{u \in \nodes[i]}$ be the induced distribution on \nodes[i].
The following lemma captures that these induced distributions must themselves be equilibria of the ABC game on the induced subdigraph in block $i$.

\begin{lemma}
    \label{lem:induced-equilibrium}
     If $(\avec,\bvec)$ is an equilibrium for the ABC game on $G$ (supported only on uncovered nodes), then for each block $i$ with $\proj{\avec}{i} > 0$ and $\proj{\bvec}{i} > 0$, the conditional distributions $(\inblockv{\avec}{i}, \inblockv{\bvec}{i})$ form an equilibrium for the ABC game on $G[\nodes[i]]$ (supported only on uncovered nodes).
\end{lemma}

As a corollary, we obtain the following:

\begin{corollary}
    \label{cor:conditional-values}
    If $(\avec, \bvec)$ is an equilibrium of the ABC game on $G$, then Alice's expected payoffs are as follows, as a function of the blocks $i,j$ chosen by the two players: \pagebreak
	\begin{equation}
	  \abcp_A(i,j) = \begin{cases}
	      1 & \text{if } i = j = 0\\
	      \GVH = \gamevalue{\abcgame_H} & \text{if } i = j, i \neq 0\\
	      - 1 & \text{if } i \in \set{j+1, j+2, \ldots, j+\power} \\
	      1 & \text{otherwise}.
	  \end{cases}
	  \label{eqn:reduced-game-values}
	\end{equation}

	In particular, the value of \abcgamedig is
    \begin{align*}
    \gamevalue{\abcgamedig} 
	    & = \proj{\avec}{0} \cdot \proj{\bvec}{0} 
	    + \sum_{i=1}^{\cl-1} \proj{\avec}{i} \cdot \proj{\bvec}{i} \cdot \GVH
	    + \sum_{i=0}^{\cl-1} \proj{\avec}{i} \cdot \left(1 - \proj{\bvec}{i} - 2 \sum_{j=i-\power}^{i-1} \proj{\bvec}{j}\right).
    \end{align*}
\end{corollary}

\begin{proof}
    The proof of the first claim is a direct application of \cref{lem:induced-equilibrium}. 
    It is worth noting that if $i=0$, then Alice's dominant strategy is to play the node $c_0$ with (conditional) probability 1 because it covers $c^*$.
    The game value is obtained by substituting all possible cases.
\end{proof}

\cref{cor:conditional-values} shows that the game value on $G$ can be fully expressed in terms of \projv{\avec} and \projv{\bvec}.
Therefore, we define the \emph{reduced game} on $C$, in which both Alice and Bob play mixed strategies over $\set{0, \ldots, \cl-1}$, and Alice's payoff for the pair $(i,j)$ of pure strategies is given by \cref{eqn:reduced-game-values}. 

In the reduced game, Alice's expected payoff when she plays mixed strategy $\avec$ against Bob's pure strategy $j$ is given by \cref{eqn:bob-payoff-pure-strategy}. To see this, start with Alice's baseline payoff of $1$ in \cref{eqn:reduced-game-values}. Her payoff is $2$ below this baseline for each $i \in \{j+1,\ldots,j+\power\}$ and $1-\GVH$ below it for $i=j\neq 0$. Averaging these payoffs under $\avec$ gives

\begin{equation} \label{eqn:bob-payoff-pure-strategy}
	\abcp_A(\avec, j) = 1 - 2\sum_{i=j+1}^{j+\power} \acomp{i} - (1-\GVH) \cdot \acomp{j} \cdot \indicator{j \neq 0}.
\end{equation}

\subsection{Equilibrium Analysis and Game Value for the Reduced Game}

We now characterize the (unique) equilibrium of the reduced game, and use this characterization to calculate an upper bound on the value of the reduced game (and thus the ABC game on \dig).
We will show that Alice's strategy is obtained as the stationary probability of the following Markov Chain \MC on $\set{0, 1, \ldots, \cl-1}$.

\begin{equation}
\begin{aligned}
    0 \to \power & \quad \text{ with probability 1} \\
    i \to i + \power & \quad \text{ with probability } \frac{1+\GVH}{2} \text{ if } i > 0 \\
    i \to i + \power + 1 & \quad \text{ with probability } \frac{1-\GVH}{2} \text{ if } i > 0.
\end{aligned}
    \label{eqn:MC-transition-probabilities}
\end{equation}

The next two lemmas show that \MC has a unique stationary distribution with full support and that this distribution determines the unique equilibrium of the reduced game. 

\begin{lemma} \label{lem:markov-chain-ergodic}
  The Markov Chain \MC is irreducible and aperiodic, and hence has a (unique) stationary probability distribution $\pvec$ with strictly positive entries.
\end{lemma}

\begin{lemma}
\label{lem:reduced-game-equilibrium}
   The reduced game on $C$ has a unique equilibrium $(\avec,\bvec)$.
   Specifically, $\avec = \pvec$ is the stationary probability distribution of \MC, and $\bvec$ is the reflection of $\avec$ about $0$, meaning $\bcomp{0} = \acomp{0}$, and $\bcomp{i} = \acomp{\cl-i}$ for $i \in \set{1,\ldots,\cl-1}$. 
   Both players assign strictly positive probability to every $i \in \set{0, \ldots, \cl-1}$, so $\acomp{i} > 0$ and $\bcomp{i} > 0$ for all $i$. 
\end{lemma}

As a corollary, we obtain a centerpiece of the proof: a characterization of Alice's probability of playing any node in blocks $1, \ldots, \power$ in terms of the game value.

\begin{corollary}
\label{cor:game-value-to-probabilities}
	Let $\avec \in \allmaximal{G}$ be an arbitrary equilibrium strategy for Alice supported only on uncovered candidates.
	Then, $\acomp{c^*} = 0$, and
	\[ 
	\sum_{i=1}^{\power} \sum_{u \in \nodes[i]} \acomp{u}
	= \frac{1-\gamevalue{\abcgamedig}}{2}.
	\]
\end{corollary}

\begin{proof}
First, because $c^*$ is covered by $c_0$, and $\avec$ is supported only on uncovered candidates, $\acomp{c^*} = 0$.

Let $\bvec$ be such that $(\avec,\bvec)$ is an equilibrium of the ABC game on $G$.
Then $(\projv{\avec}, \projv{\bvec})$ is an equilibrium of the reduced game, which by \cref{lem:reduced-game-equilibrium} has full support.
Now consider Bob playing 0 in the reduced game against \projv{\avec}.
Because doing so is an optimal strategy for Bob,  Alice's payoff is exactly the game's value $\gamevalue{\abcgamedig}$.
On the other hand, Alice's payoff in this case is equal to $1-2\sum_{i=1}^{\power} \proj{\avec}{i} = 1-2\sum_{i=1}^{\power} \sum_{u \in \nodes[i]} \acomp{u}$; the sum represents her total probability of choosing a node in the first $\power$ blocks after block $0$.
Rearranging, we obtain the claimed characterization.
\end{proof}

The next lemma uses the Markov Chain characterization of $\avec$ to upper-bound the value of the reduced game, and thus the value of the ABC game on \dig.

\begin{lemma}
    \label{lem:reduced-game-value}
    If $\GVH < 1-\sfrac{2}{\glb}$, then there exists a sufficiently large $r$ such that for the corresponding digraph \dig (as defined above), $\gamevalue{\abcgamedig} < 1-\sfrac{2}{\glb}$.
\end{lemma}

In order to prove \cref{lem:reduced-game-value}, the key step is to give an upper bound on the stationary probability $\pcomp{0}$ of the node 0 under \MC.
We prove this bound first.

\begin{lemma}
   \label{lem:stationary-proability-upper-bound}
   Let $\pvec$ be the stationary probability distribution of \MC.
   Then, for any $\epsilon > 0$, there exists a sufficiently large \power (depending only on $\GVH$ and \glb) such that $\pcomp{0} \leq \epsilon$.
\end{lemma}

To bound $\pcomp{0}$, we introduce a comparison chain \MCP on the same state space $\set{0,\ldots,\cl-1}$. It agrees with \MC at every nonzero state, but replaces the deterministic transition $0\to\power$ with transitions $0\to\power$ and $0\to\power+1$ of probabilities $(1+\GVH)/2$ and $(1-\GVH)/2$, respectively. Each state has total incoming transition probability $1$, so the uniform distribution is stationary; irreducibility then implies that the expected return time to $0$ is $\cl$. To relate this to \MC, observe that, when started from the same nonzero state, the two chains can be coupled to follow identical trajectories until they first reach $0$. Their expected hitting times to $0$ therefore coincide. Comparing these hitting times from $\power$ and $\power+1$ allows us to transfer the return-time bound from \MCP to \MC, showing that the expected return time to $0$ under \MC is $\Omega(\cl)$. Since $\pcomp{0}$ is the reciprocal of this expected return time, we obtain $\pcomp{0}=O(1/\cl)$, with an implicit constant depending only on $\GVH$ and $\glb$. As $\cl=\glb\power+1$, this proves that $\pcomp{0}\to0$ as $\power\to\infty$.

\begin{proof}[Proof of \cref{lem:reduced-game-value}]
	By \cref{lem:reduced-game-equilibrium}, Bob is indifferent among his pure strategies against Alice's equilibrium strategy $\avec$, so Alice receives the game value against each one. Averaging \cref{eqn:bob-payoff-pure-strategy} over Bob's pure strategies in the reduced game gives

	\begin{align*}
	\gamevalue{\abcgamedig}
	& = \frac{1}{\cl} \cdot \sum_{j=0}^{\cl-1} \left(1 - 2\sum_{i=j+1}^{j+\power} \acomp{i} - (1-\GVH) \cdot \acomp{j} \cdot \indicator{j \neq 0} \right)
	\\ & = 1 - \frac{2}{\cl} \cdot \sum_{j=0}^{\cl-1} \sum_{i=j+1}^{j+\power} \acomp{i} - \frac{1-\GVH}{\cl} \cdot \sum_{j=0}^{\cl-1} \acomp{j} \cdot \indicator{j \neq 0}
	\\ & = 1 - \frac{2 \power}{\cl} - \frac{(1-\GVH) \cdot (1-\acomp{0})}{\cl}
	\\ & = 1 - \frac{2}{\glb} + \frac{(\GVH - (1-2/\glb)) + (1-\GVH) \cdot \acomp{0}}{\cl}. 
	\end{align*}
	
	By the assumption of this lemma, we have that $\GVH-(1-2/\glb) < 0$, a constant independent of \power.
	By \cref{lem:reduced-game-equilibrium}, $\acomp{0}$ equals the stationary probability of \MC at position 0, and by \cref{lem:stationary-proability-upper-bound}, this probability goes to 0 as $\power \to \infty$.
	In particular, for sufficiently large $\power$, we have that $\frac{(\GVH - (1-2/\glb)) + (1-\GVH) \cdot \acomp{0}}{\cl} < 0$, proving that $\gamevalue{\abcgamedig} < 1-\frac{2}{\glb}$.
\end{proof}

\subsection{Construction of the Election Implementing \texorpdfstring{$G$}{G} and the Distortion Guarantee}
\label{subsec:elec-construction}

The following lemma shows that we can construct an election whose $\alpha$-majority digraph is \dig, together with a consistent metric that gives the desired distortion lower bound.

\begin{lemma}
\label{lem:election-metric-construction}
For every integer $\power\geq1$, let $G=C[P,H,\ldots,H]$ be the digraph constructed above with $\cl=\glb\power+1$.
For each $i\in\set{0,\ldots,\cl-1}$, let $\nodes[i]$ be the vertex set of the block replacing vertex $i$ of $C$, so $\nodes[0]=\set{c_0,c^*}$.
There exist an election \elec with candidate set $\CANDS=\nodes[G]$ and a metric $d\cons\prof$ such that $\digalphaelec=G$ and
\begin{equation}
    \cost^{\alpha}_d(c) =
    \begin{cases}
    1 & \text{for } c=c^*,\\
    3 & \text{for } c=c_0,\\
    5 & \text{for } c\in\nodes[i],\ 1\leq i\leq\power,\\
    3 & \text{for } c\in\nodes[i],\ i>\power.
    \end{cases}
    \label{eqn:abc-equivalence-candidate-costs}
\end{equation}
\end{lemma}

In order to prove \cref{lem:election-metric-construction}, we first construct an election on the vertices of $C$ with $\glb+1$ voters. 
Of these, \glb use selected cyclic shifts of the ranking $0\succ1\succ\cdots\succ\cl-1$. 
One additional ranking is chosen so that each arc of $C$ receives $\glb$ votes, while every other ordered pair of distinct vertices receives at most $\glb-1$ votes. 
Therefore, $C$ is obtained as the $\alpha$-majority digraph. 
We compose this election with the elections realizing $H$ for all non-zero vertices of $C$, as well as an election realizing the arc $(c_0, c^*)$.
These elections are constructed so that they allow us to define a consistent metric with the given costs.

With \cref{lem:election-metric-construction} in place, we now complete the proof of \cref{thm:abc-equivalence}.

\begin{proof}[Proof of \cref{thm:abc-equivalence}]
Choose $\power$ large enough that $\gamevalue{\abcgamedig}<1-2/\glb$, as guaranteed by \cref{lem:reduced-game-value}, and let \elec and $d$ be given by \cref{lem:election-metric-construction}.

Let $\avec \in \allmaximalalpha{\elec}$ be an arbitrary ABC$\alpha$-maximal lottery for $\elec$ supported only on uncovered candidates.
By \cref{cor:game-value-to-probabilities}, we have that $\acomp{c^*} = 0$, and $\sum_{i=1}^{\power} \sum_{u \in \nodes[i]} \acomp{u} = \frac{1-\gamevalue{\abcgamedig}}{2}$.
By \cref{eqn:abc-equivalence-candidate-costs}, all candidates besides $c^*$ and those in the first \power blocks have $\alpha$-percentile cost exactly 3.
Thus, the expected $\alpha$-distortion under the distribution $\avec$ is \pagebreak
\[
5 \cdot \sum_{i=1}^{\power} \sum_{u \in \nodes[i]} \acomp{u}
+ 3 \cdot (1 - \sum_{i=1}^{\power} \sum_{u \in \nodes[i]} \acomp{u})
= 5 \cdot \frac{1-\gamevalue{\abcgamedig}}{2}
+ 3 \cdot \frac{1+\gamevalue{\abcgamedig}}{2}
= 4 - \gamevalue{\abcgamedig}.
\]
Finally, the fact that $\gamevalue{\abcgamedig} < 1-2/\glb$ proves that the expected $\alpha$-distortion of $\avec$ is more than ${3+2/\glb}$.
\end{proof}

\section{Characterizing Game Values and Proving \cref{thm:intro:distortion-via-degrees}}
\label{sec:game-value-degree}

\cref{thm:abcalpha-distortion} shows that to upper-bound the percentile distortion of ABC maximal lotteries, it is sufficient to lower-bound the value of ABC games. 
We begin with a simple result, showing that for any oriented digraph, the game value is strictly positive. Its proof is deferred to \cref{app:other-proofs}.

\begin{proposition} 
\label{prop:oriented-game-value}
	If \digraph is oriented (i.e., has no 2-cycles), then $\gamevalue{\abcgamedig} \ge \sfrac{1}{\card{\nodes}}$. 
\end{proposition}

Combining this bound with \cref{thm:abcalpha-distortion}, we obtain the following upper bound on randomized percentile distortion:

\begin{corollary} \label{cor:abc-distortion}
	For every $\alpha \in [\half,1)$, \abcalphaml has $\alpha$-percentile distortion at most $4 - \sfrac{1}{m}$.
\end{corollary}

In particular, for $\alpha=\half$, i.e., the median distortion, \cref{cor:abc-distortion} improves upon the bound of 4 established by \citet{anshelevich:postl:randomized} for \textsc{Uncovered Set Min-Cover}, which we showed equivalent to ABC$\half$-Maximal Lotteries in \cref{prop:abc-min-cover}.

\subsection{The Game Value and Minimum Normalized In-Degree}
\label{subsec:game-value-degree}

Our main technical result in this section is to show that for natural classes \graphclass of digraphs, the game value is precisely characterized by the minimum normalized in-degree.

\begin{theorem}
    \label{thm:game-value-indegree}
    Let \graphclass be a set of digraphs closed under extensions.
    Then, $\inf_{\dig \in \graphclass} \gamevalue{\abcgamedig} = 1-2\mininratio{\graphclass}$.
\end{theorem}

\begin{proof}
  We first show that $\inf_{\dig \in \graphclass} \gamevalue{\abcgamedig} \geq 1-2\mininratio{\graphclass}$.
  Fix a digraph $\digraph \in \graphclass$.
  Let $(\avec,\bvec)$ be an equilibrium of the ABC game on \dig.
  Then, \gamevalue{\abcgamedig} is exactly Alice's payoff under $(\avec, \bvec)$. 

The idea is to replace each vertex by a number of copies
approximately proportional to Bob's probability of choosing it,
thereby converting incoming probability mass into in-degree. Specifically, for every positive integer $T$, let $G_T = (\nodes_T, \arcs_T)$ be the extension of \dig obtained by replacing each vertex $i$ with
\[
    k_i(T):= \floor{T \cdot \bcomp{i}} + 1
\]
independent copies. 
For every arc $(i,j) \in \arcs$, add an arc from every copy of $i$ to every copy of $j$.
Since \graphclass is closed under extensions, $G_T \in \graphclass$.
Moreover, its number of vertices satisfies
\[
    \card{\nodes_T} 
    = \sum_{i \in \nodes} k_i(T)
    \le T \cdot \sum_{i \in \nodes} b_i + \card{\nodes}
    = T + \card{\nodes}.
\]

By the definition of \mininratio{\graphclass}, some vertex $u'_T$ of $G_T$
has in-degree at most $\mininratio{\graphclass} \cdot \card{\nodes_T}$.
Let $u_T \in \nodes$ be the original vertex corresponding to $u'_T$.
By construction,
\[
    T \cdot \sum_{i:(i,u_T)\in \arcs} \bcomp{i}
    \leq \sum_{i:(i,u_T) \in \arcs} k_i(T)
    = \indegree[G_T]{u'_T}
    \leq \mininratio{\graphclass} \cdot \card{\nodes_T}.
\]
Thus, Alice's payoff from choosing $u_T$ against $\bvec$
is at least
\[
    1-2\sum_{i:(i,u_T) \in \arcs} \bcomp{i}
    \ge 1-\frac{2\mininratio{\graphclass} \card{\nodes_T}}{T}
    \ge 1-2\mininratio{\graphclass} -\frac{2\mininratio{\graphclass} \cdot \card{\nodes}}{T}.
\]
Because $\bvec$ is an equilibrium strategy for Bob, the game
value is at least Alice's payoff from this choice.
Since this holds for every positive integer $T$, letting
$T \to \infty$ gives
\[
    \gamevalue{\abcgamedig} \ge 1-2\mininratio{\graphclass}.
\]
As $\dig \in \graphclass$ was arbitrary, the desired bound follows.

We next show that $\inf_{\dig \in \graphclass} \gamevalue{\abcgamedig} \leq 1-2\mininratio{\graphclass}$.
For any \digraph, if Bob plays the uniform strategy $\bvec = \frac{1}{\card{\nodes}} \cdot \onevec$, Alice's payoff from playing any node $i$ is $1 - 2 \cdot \frac{\indegree{i}}{\card{\nodes}}$.
In particular, Alice cannot obtain payoff more than $1-2 \cdot \min_{i \in \nodes} \frac{\indegree{i}}{\card{\nodes}}$; because Bob's equilibrium strategy is minimax, $\gamevalue{\abcgamedig} \leq 1-2 \cdot \min_{i \in \nodes} \frac{\indegree{i}}{\card{\nodes}}$.
Thus, we obtain that
\[
  \inf_{\dig \in \graphclass} \gamevalue{\abcgamedig}
  \leq \inf_{\digraph \in \graphclass} 1-2 \cdot \min_{i \in \nodes} \frac{\indegree[\dig]{i}}{\card{\nodes}}
  = 1 - 2 \cdot \sup_{\digraph \in \graphclass} \min_{i \in \nodes} \frac{\indegree[\dig]{i}}{\card{\nodes}}
  = 1 - 2 \mininratio{\graphclass}.
\]
This completes the proof.
\end{proof}

\subsection{Proof of \cref{thm:intro:distortion-via-degrees}}
\label{sec:proof-of-main-theorem}

We now use \cref{thm:abcalpha-distortion,thm:abc-equivalence,thm:game-value-indegree} to prove \cref{thm:intro:distortion-via-degrees}.
First, observe that by \cref{lem:majority-substitution}, \majoritygraphs{\alpha} is indeed closed under extensions, so we can apply \cref{thm:game-value-indegree} to it.

Let $\glb=\floor{1/(1-\alpha)}$. 
We first handle the case $\glb=2$, equivalently $\alpha\in[\half,\sfrac{2}{3})$.
Every $\alpha$-majority digraph \digraph is oriented, so its average in-degree is at most $(\card{\nodes}-1)/2$, establishing the degree condition.
Moreover, \cref{cor:abc-distortion} gives an $\alpha$-percentile distortion bound of at most $4=3+2/\glb$.
Thus, both conditions hold when $\glb=2$, and we may assume $\glb\geq3$ for the remainder of the proof.

For the ``if'' direction, we assume that every $\alpha$-majority digraph \digraph has a vertex of in-degree at most $\frac{\card{\nodes}}{\floor{1/(1-\alpha)}}$, i.e., that $\mininratio{\majoritygraphs{\alpha}} \leq \frac{1}{\floor{1/(1-\alpha)}}$.
By \cref{thm:game-value-indegree}, for every digraph $\dig \in \majoritygraphs{\alpha}$, the value of the ABC game on \dig is at least $1-\frac{2}{\floor{1/(1-\alpha)}}$, and by \cref{thm:abcalpha-distortion}, the distortion of the ABC$\alpha$-maximal lottery of the corresponding election(s) is at most $4-\left(1-\frac{2}{\floor{1/(1-\alpha)}}\right) = 3 + \frac{2}{\floor{1/(1-\alpha)}}$.
Because this holds for all $\alpha$-majority digraphs, the distortion bound applies for all elections.

For the ``only if'' direction, assume that there exists an $\alpha$-majority digraph \digraph whose minimum in-degree is strictly more than $\frac{\card{\nodes}}{\floor{1/(1-\alpha)}}$.
Let $\beta = \frac{\min_{j \in \nodes} \indegree{j}}{\card{\nodes}} > \frac{1}{\floor{1/(1-\alpha)}}$.
By \cref{thm:game-value-indegree}, for every $\epsilon > 0$, there exists an $\alpha$-majority digraph $\dig_{\epsilon}$ such that the value of the ABC game on $\dig_{\epsilon}$ is less than $1-2\beta+\epsilon$.
In particular, by choosing $\epsilon > 0$ small enough, the value of the ABC game on $\dig_{\epsilon}$, will be less than $1-\frac{2}{\floor{1/(1-\alpha)}}$.

By \cref{thm:abc-equivalence} with $\glb = \floor{1/(1-\alpha)} \geq 3$, there exists an election \elec for which ABC$\alpha$-Maximal Lotteries has $\alpha$-percentile distortion strictly more than $3+2/\glb = 3+\frac{2}{\floor{1/(1-\alpha)}}$.
This completes the proof of \cref{thm:intro:distortion-via-degrees}.

\section{Bounds on the Minimum In-Degree} \label{sec:CH}

\cref{thm:intro:distortion-via-degrees} characterizes the $\alpha$-percentile distortion of \abcalphaml under the assumption that $\mininratio{\majoritygraphs{\alpha}}
= \frac{1}{\floor{1/(1-\alpha)}}$.
Whether this equation is true is exactly the Thomass\'{e}-Charbit (TC) Conjecture.

\begin{conjecture}[Thomass\'{e}-Charbit (TC) Conjecture \citep{CH_charbit_thesis,CHSurvey}]
\label{conj:thomasse-charbit}
Every $\alpha$-majority digraph \digraph has a~node $u \in \nodes$ with in-degree $\indegree{u} < \card{\nodes} / \floor{1/(1-\alpha)}$.
\end{conjecture}

The Thomass\'{e}-Charbit Conjecture was formulated in part as a potentially easier version of and/or stepping stone towards the Caccetta-H\"{a}ggkvist Conjecture.

\begin{conjecture}[Caccetta-H\"{a}ggkvist (CH) Conjecture \citep{CH1978,CHSurvey}]
\label{conj:caccetta-haggkvist}
  Every simple digraph \digraph with girth $\girth(\dig) > \girthlb \in \Z_{\ge 1}$ has a~node $u$ with in-degree $\indegree{u} < \card{\nodes}/\girthlb$.
\end{conjecture}

That \cref{conj:caccetta-haggkvist} implies \cref{conj:thomasse-charbit} follows because every $\alpha$-majority digraph has girth strictly larger than $1/(1-\alpha)$. 
This fact is well-known\footnote{It can be easily observed as follows: if $C=(u_1, u_2, \ldots, u_k)$ is a directed cycle in an $\alpha$-majority digraph $\dig$, then for each $i$, strictly less than a $1-\alpha$ fraction of voters prefer $u_{i+1}$ over $u_i$ (and $u_1$ over $u_k$). 
Therefore, strictly less than a $k \cdot (1-\alpha)$ fraction of voters prefer at least one of the $u_{i+1}$ over $u_i$.
If $k \leq 1/(1-\alpha)$, then there would be at least one voter preferring each $u_i$ over $u_{i+1}$ as well as preferring $u_k$ over $u_1$. This would give the voter cyclic preferences, a contradiction.
Hence, $k > 1/(1-\alpha)$.} (see, e.g., \citep[Page 66]{CH_charbit_thesis}, where it is stated when $\alpha=1-1/s$ for some $s \in \Z_{\ge 2}$),
and stated in the following proposition:

\begin{proposition} 
\label{lem:girth}
	$\girth(\digalphaelec) > 1/(1-\alpha)$ for every election $\elec$ and $\alpha\in[\half,1)$.
\end{proposition}

Just like the TC Conjecture, the CH Conjecture is characterized by ABC game values.
The following proposition is a direct consequence of \cref{thm:game-value-indegree}, applied with $\graphclass_{\girthlb}$ being the class of graphs of girth strictly more than \girthlb (which is obviously closed under extensions).

\begin{proposition}
\label{prop:CH-game-equivalence}
  The Caccetta-H\"{a}ggkvist Conjecture is true if and only if the game value of the ABC game on every digraph \dig of girth more than \girthlb satisfies $\gamevalue{\abcgamedig} \geq 1-\sfrac{2}{\girthlb}$.
\end{proposition}

Unfortunately, the Caccetta-H\"{a}ggkvist Conjecture has been notoriously open for almost 50 years.
As part of attempts to resolve it, in addition to proofs for special cases (typically graphs of very large (linear) girth), there have been several approximation results, showing the existence of nodes with in-degree somewhat larger than the (desired) bound of $\card{\nodes}/\girthlb$.
For a simple digraph \digraph with minimum in-degree $\minin>0$, \citet{2approxCH} proved $\girth(\dig)\le 2\card{\nodes}/(\minin+1)$ and $\girth(\dig)\le\card{\nodes}/\minin+2500$.
The additive constant was reduced to $304$ by \citet{nishimura:short:1988} and to $73$ by \citet{shen:ch:2002}.
\citet{shen:ch:2002} also obtained $\girth(\dig)\le3\ceil{\lambda\card{\nodes}/\minin}$, where $\lambda=\ln((2+\sqrt7)/3)$ and $3\lambda\approx1.312$.
These results are usually stated for out-degrees; reversing all arcs gives the in-degree formulations above.

In \cref{subsec:unconditional-upper-bounds}, we will show that approximation guarantees in terms of minimum node degrees translate into corresponding upper bounds on the $\alpha$-percentile distortion of \abcalphaml.
For this reason, in \cref{subsec:three-halves}, we present a new approximation result for the Caccetta-H\"{a}ggkvist Conjecture which in some relevant regimes improves the distortion guarantees compared to all past results. \

\subsection{A New Approximate Caccetta-H\"{a}ggkvist Bound}
\label{subsec:three-halves}

We prove the following strict three-halves bound for oriented digraphs.

\begin{theorem}[$\sfrac{3}{2}$-Approximate Caccetta-H\"{a}ggkvist]
\label{thm:three-halves-girth}
    Every oriented digraph \digraph with finite girth $g=\girth(\dig)$ has a node $j\in\nodes$ with in-degree $\indegree{j}<\frac{3}{2}\cdot\frac{\card{\nodes}}{g}$.
\end{theorem}

The coefficient $3/2$ cannot be reduced without introducing additive or other correction terms; for example, note that the actual Caccetta-H\"{a}ggkvist Conjecture is equivalent to dropping the factor $3/2$, and replacing the denominator 
$g$ with $g-1$.
Indeed, a regular tournament on $2k+1$ nodes, with $k\ge1$, has girth $g=3$ and minimum in-degree $k$, so $gk/(2k+1)$ approaches $3/2$ as $k\to\infty$.

The high-level idea of the proof (by contradiction) is as follows.
We start by considering a minimum-size counter-example.
We then show that for any vertex $v$, the number of vertices $u$ which cannot reach $v$ via a directed path of length at most $j$ decreases exponentially as a function of $j$.

In particular, for $j$ being half the girth (some care needs to be taken when the girth bound is odd), at least half of the nodes can reach $v$.
By a double-counting argument, there must be at least one node $v$ which can also in turn \emph{reach} half of all nodes using paths of length at most $j$.
For such a node $v$, the combination of the two assumed paths gives a short cycle.
A generic form of this counting argument is encapsulated in the following key lemma:

\begin{lemma}\label{lem:three-halves-counting}
	If $a, b \in \Z_{\ge 1}$ and $c \in (0, 1)$ satisfy
	$(1-c)^a+(1-c)^b\le1$,
	then every simple digraph \digraph with minimum in-degree at least $c \cdot \card{\nodes}$ contains a directed cycle of length at most $a+b$.
\end{lemma}

\begin{proof}
	Let $k=a+b$, and suppose that the claim is false.
	Let $\dig=(\nodes,\arcs)$ be a counterexample with as few nodes as possible, and write $\num = \card{\nodes}$ and $r=\min_{u \in \nodes} \indegree[\dig]{u} \ge c \cdot \num$ (by the contradictory assumption).\footnote{In this proof, there is no reference to voters, so we use $n$ with this different meaning.}
	For an arbitrary node $v \in V$ and $j \ge 1$, let $B_j^-(v)$ consist of the nodes other than $v$ that can reach $v$ by a directed path of length at most $j$.
	Define $B_j^+(v)$ analogously using paths starting at $v$, and set $B_0^-(v) = \emptyset$. 
    Let $\rs{j}{v} = \num - \card{B_j^-(v)}$ be the number of nodes which do not have a non-trivial directed path of length $j$ or less to $v$ (including $v$ itself).
	We show by induction on $j$ that the number of such nodes decreases exponentially in $j$, i.e., for each $0 \leq j \leq k$,
	\begin{equation}
    \label{eq:three-halves-reservoir}
		\rs{j}{v} \le \num \cdot (1-c)^j.
	\end{equation}
	The base case $j=0$ is trivial, and $j=1$ holds because $\card{B_1^-(v)} \geq r \geq c \num$ by contradiction assumption.
    
	For the induction step, consider $1 \leq j < k$.
    The set $S=B_j^-(v) \supseteq B_1^-(v)$ is nonempty because $r>0$, and a proper subset of \nodes because it excludes $v$.
	Some node $u \in S$ must have (strictly) fewer than $c \cdot \card{S}$ in-neighbors in $S$; otherwise, the induced subgraph $\dig[S]$ would be a smaller counterexample, and we assumed that \dig was minimal.
	The node $u$ therefore has strictly more than $r - c \card{S}$ in-neighbors outside $S$, and all of these in-neighbors must be in $B_{j+1}^-(v)$; the only possible exception is $v$, and an arc $v \to u$ would close a path from $u$ to $v$ into a directed cycle of length at most $j+1\le k$, which we assumed for contradiction did not exist. Therefore, $v$ does not have an arc to $u$.
	We obtain the following bound:
    \[
    \rs{j+1}{v} \leq \rs{j}{v} - (r - c \cdot \card{B_j^-(v)})
    = \rs{j}{v} - (r - c \cdot (\num - \rs{j}{v}))
    \leq (1-c) \rs{j}{v},
    \]
    because $r \geq c \cdot \num$.
	Iteration proves \eqref{eq:three-halves-reservoir}, or equivalently, that for all $0 \leq j \leq k$, 
	\begin{equation} \label{eq:three-halves-reached}
		\card{B_j^-(v)} \ge \num \left( 1-(1-c)^j \right).
	\end{equation}
	
	We now count the ordered pairs of distinct nodes joined by a directed path of length at most $a$.
	Counting by the starting node and by the ending node must give the same number:
	\[
		\sum_{v\in V} \card{B_{a}^+(v)}
		=\sum_{v\in V} \card{B_{a}^-(v)}
		\ge \num^2 \cdot \left( 1 - (1-c)^{a} \right).
	\]
	Because the maximum is at least the average, some node $v$ satisfies $\card{B_a^+(v)} \ge \num \cdot (1-(1-c)^a)$.
	For this same node, \cref{eq:three-halves-reached} gives $\card{B_b^-(v)} \ge \num \cdot (1-(1-c)^b)$.
	The two sets $B_a^+(v)$ and $B_b^-(v)$ are disjoint: a node in their intersection would give a nonempty closed directed walk of length at most $a+b=k$, and therefore a directed cycle of length at most $k$.
	Since both sets also exclude $v$, we obtain the contradiction
	\begin{equation*}
		\num - 1 \ge \card{B_a^+(v)} + \card{B_b^-(v)}
		\ge \num \cdot \left (2-(1-c)^a-(1-c)^b \right) \ge \num.\tag*{\qedhere}
	\end{equation*}
\end{proof}

Because $a \mapsto (1-c)^a$ is convex, the precondition of \cref{lem:three-halves-counting} will be easiest to meet (conditioned on $k$) by choosing $a$ and $b$ as close to equal as possible. The following lemma characterizes a choice of $c$ which guarantees the precondition.

\begin{lemma}
\label{lem:three-halves-numerical}
	For every integer $k \ge 4$, setting $c=3/(2(k+1))$ gives
	\[
		(1-c)^{\floor{k/2}}+(1-c)^{\ceil{k/2}} < 1.
	\]
\end{lemma}

\begin{proof}
	Write $x=1-c$ and $y=1/x$.
	If $k=2s$ with $s\ge2$, then $y=1+3/(4s-1)$, so the binomial theorem gives
	\[
	y^s\ge1+\frac{3s}{4s-1}+\frac{9s(s-1)}{2(4s-1)^2}
	=2+\frac{(s-1)(s+2)}{2(4s-1)^2}>2.
	\]
	Hence $(1-c)^{\floor{k/2}} + (1-c)^{\ceil{k/2}} =  2x^s < 1$.
    
	If $k=2s+1$ with $s\ge2$, then $y=1+3/(4s+1)$.
	Again by the binomial theorem, we get
	\[
	y^{s+1} > 1+\frac{3(s+1)}{4s+1} + \frac{9s(s+1)}{2(4s+1)^2}
	 = 1 + y + \frac{(s-2)(s+1)}{2(4s+1)^2} \ge 1+y.
	\]
	It follows that $(1-c)^{\floor{k/2}} + (1-c)^{\ceil{k/2}} =  x^s+x^{s+1}=(y+1)/y^{s+1}<1$.
\end{proof}

With these lemmas in place, we can now prove \cref{thm:three-halves-girth}.

\begin{proof}[Proof of \cref{thm:three-halves-girth}]

Let \digraph be an oriented digraph on $n=\card{V}$ with finite girth $g = \girth(\dig)$ and minimum in-degree \minindegree{\dig}.
  Because \dig is oriented, we have that $g \geq 3$.
  We distinguish three cases, based on the value of $g$.
  \begin{enumerate}
    \item If $g=3$, summing the in-degrees shows that \dig has at least $\num \cdot \minindegree{\dig}$ arcs. Because \dig is oriented and loop free, we can bound $\num \cdot \minindegree{\dig} \le \num (\num-1)/2$. 
    So $\minindegree{\dig} < \num/2$, proving the claim.
	
    \item If $g=4$, we use the in-degree form of Shen's directed-triangle theorem~\cite{shen:triangles:1998}, which states that every simple oriented digraph of minimum in-degree at least $(3-\sqrt{7}) \cdot \num$ contains a directed triangle.\footnote{This follows from Shen's out-degree formulation by reversing all arcs, which preserves directed triangles.}
	Since \dig has no directed triangle, $\minindegree{\dig}/\num < 3-\sqrt{7} < \sfrac{3}{8}$, which again proves the claim.
	
	\item Finally, for the case $g \ge5$ assume for contradiction that $\minindegree{\dig} \ge 3\num/(2g)$.
	Set $k=g-1 \ge 4$, $a = \floor{k/2}$, $b=\ceil{k/2}$, and $c=3/(2g)$.
	\Cref{lem:three-halves-numerical} verifies the hypothesis of \cref{lem:three-halves-counting}.
	Since $\minindegree{\dig} \ge c \num$, the latter lemma produces a directed cycle of length at most $a+b=g-1$, a contradiction.
    \end{enumerate}
    Thus, the claimed bound holds in all cases.
\end{proof}

\subsection{Unconditional Upper Bounds on Distortion from Approximate CH Bounds}
\label{subsec:unconditional-upper-bounds}

We prove a general theorem which translates approximate Caccetta-H\"{a}ggkvist degree bounds into distortion bounds for \abcalphaml.

\begin{theorem}[Distortion bounds from degree bounds]
\label{thm:degree-distortion-translation}
Let $f:\mathbb{Z}_{\ge3} \to \mathbb{R}_{\ge0}$ be non-increasing.
Suppose that there is a constant $\gamma \in \mathbb{R}$ such that every oriented digraph \digraph with minimum in-degree
$\minindegree{\dig}>0$ and finite girth $g$ satisfies
\[
    \minindegree{\dig} \le \card{\nodes} \cdot f(g) + \gamma.
\]
Then, for every election \elec, every
$\alpha \in [\half,1)$, and every lottery
$\wvec \in \allmaximalalpha{\elec}$, the expected $\alpha$-percentile distortion of $\wvec$ is at most
\[
    3+2 f \left(\floor{1/(1-\alpha)}+1 \right).
\]
\end{theorem}

\begin{proof}
We first show that the additive term $\gamma$ is immaterial.
Fix an oriented digraph \digraph with minimum in-degree
$\minindegree{\dig} > 0$ and girth $g$. 
For every positive integer $T$,
let $I_T$ be the arcless digraph on $T$ vertices, and let
$\dig_T := \dig[I_T,\ldots,I_T]$ 
be the extension obtained by substituting a disjoint copy of $I_T$ for each vertex of \dig.
This extension is oriented, has $T \cdot \card{\nodes}$ vertices and minimum in-degree $T \cdot \minindegree{\dig}$, and retains girth $g$. 
Applying the assumed bound to $\dig_T$ gives
$T \cdot \minindegree{\dig}  \le T \cdot \card{\nodes} \cdot f(g) + \gamma$.
Dividing by $T \cdot \card{\nodes}$ and letting $T \to \infty$, we obtain $\frac{\minin(\dig)}{\card{\nodes}} \le f(g)$.

Now fix $\alpha\in[\half,1)$ and write
$\glb = \floor{1/(1-\alpha)}$.
Consider any $\dig \in \majoritygraphs{\alpha}$.
If its minimum in-degree is zero, the ABC game's value is 1, and thus the distortion is at most 3, proving the claim.
Otherwise, its girth $g$ is finite, and Proposition~\ref{lem:girth} gives
$g > 1/(1-\alpha)$. 
Since $g$ is an integer, $g\ge\glb+1$.
As $f$ is non-increasing, 
$\frac{\minindegree{\dig}}{\card{\nodes}} \le f(g) \le f(\glb+1)$.
Taking the supremum over all $\alpha$-majority digraphs gives $    \mininratio{\majoritygraphs{\alpha}} \le f(\glb+1)$.

Because \majoritygraphs{\alpha} is closed under extensions by \cref{lem:majority-substitution}, Theorem~\ref{thm:game-value-indegree} implies that
the ABC game on \digalphaelec has value at least
$1-2f(\glb+1)$.
Theorem~\ref{thm:abcalpha-distortion} consequently bounds the $\alpha$-percentile
distortion of $\wvec$ by $3+2f(\glb+1)$, which completes the proof.
\end{proof}

By applying \cref{thm:degree-distortion-translation} with $f(g) = \frac{3}{2g}$ (the bound proved in \cref{thm:three-halves-girth}), we obtain the following unconditional bound on the distortion of \abcalphaml.

\begin{theorem}\label{thm:abc-distortion-unconditional}
For every election $\elec$, every $\alpha\in[\half,1)$, and every lottery $\wvec \in \allmaximalalpha{\elec}$, the $\alpha$-percentile distortion of $\wvec$ is at most 
\[
3 + \frac{3}{\floor{1/(1-\alpha)}+1}
\leq 6 - 3\alpha.
\]

\end{theorem}

Together with \cref{cor:abc-distortion}, this gives an upper bound of ${\min\set{4,6-3\alpha}}$ 
on the $\alpha$-percentile distortion of every lottery in $\allmaximalalpha{\elec}$, and hence on optimal randomized $\alpha$-percentile distortion.

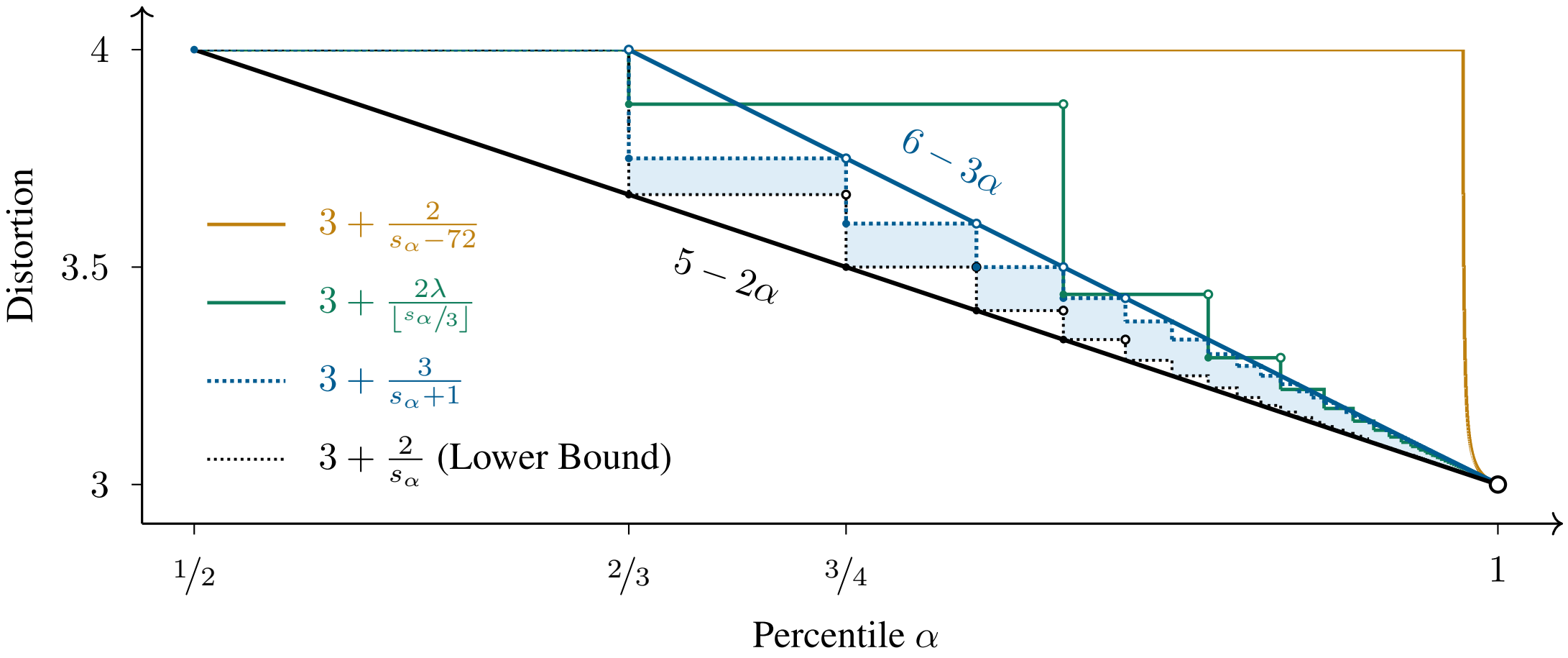
\begin{figure}[t]
\centering
\begin{tikzpicture}[color=black,x=24cm,y=4cm,font=\small]
  \definecolor{introUpper}{RGB}{0,92,145}
  \definecolor{refinedUpper}{RGB}{0,92,145}
  \definecolor{introLower}{RGB}{0,0,0}
  \definecolor{introCH}{RGB}{0,0,0}
  \definecolor{shenMult}{RGB}{15,125,91}
  \definecolor{shenAdd}{RGB}{190,128,15}
  \definecolor{regionFill}{RGB}{222,237,247}
  \begin{scope}
  \clip (0.5,3) rectangle (1,4);
  \pgfmathsetmacro{\lam}{ln((2+sqrt(7))/3)}
  \foreach \k in {2,...,600} {
    \pgfmathsetmacro{\leftx}{1-1/\k}
    \pgfmathsetmacro{\rightx}{1-1/(\k+1)}
    \pgfmathsetmacro{\lowy}{3+2/\k}
    \pgfmathtruncatemacro{\denmult}{floor(\k/3)}
    \ifnum\denmult=0
      \def\multcap{4}
    \else
      \pgfmathsetmacro{\multcap}{min(4,3+2*\lam/\denmult)}
    \fi
    \ifnum\k<73
      \def\addcap{4}
    \else
      \pgfmathsetmacro{\addcap}{min(4,3+2/(\k-72))}
    \fi
    \pgfmathsetmacro{\cap}{min(4,3+3/(\k+1),\multcap,\addcap)}
    \fill[regionFill] (\leftx,\lowy) rectangle (\rightx,\cap);
  }
  \pgfmathsetmacro{\lam}{ln((2+sqrt(7))/3)}
  \draw[shenAdd,line width=0.9pt] (0.5,4) -- ({1-1/75},4) -- ({1-1/75},{3+2/3});
  \foreach \k in {75,...,600} {
    \draw[shenAdd,line width=0.9pt]
       ({1-1/\k},{3+2/(\k-72)}) -- ({1-1/(\k+1)},{3+2/(\k-72)}) -- ({1-1/(\k+1)},{3+2/(\k-71)});
  }
  \draw[shenMult,line width=0.9pt] (0.5,4) -- ({2/3},4) -- ({2/3},{3+2*\lam});
  \foreach \q in {1,...,200} {
    \draw[shenMult,line width=0.9pt]
      ({1-1/(3*\q)},{3+2*\lam/\q}) -- ({1-1/(3*\q+3)},{3+2*\lam/\q}) -- ({1-1/(3*\q+3)},{3+2*\lam/(\q+1)});
  }
  \foreach \k in {2,...,600} {
    \draw[introCH,densely dotted,line width=0.75pt]
      ({1-1/\k},{3+2/\k}) -- ({1-1/(\k+1)},{3+2/\k}) -- ({1-1/(\k+1)},{3+2/(\k+1)});
  }
  \foreach \k in {2,...,600} {
    \draw[refinedUpper,densely dotted,line width=1pt]
      ({1-1/\k},{3+3/(\k+1)}) -- ({1-1/(\k+1)},{3+3/(\k+1)}) -- ({1-1/(\k+1)},{3+3/(\k+2)});
  }
  \draw[introUpper,line width=1.15pt] ({2/3},4) -- (1,3);
  \draw[introLower,line width=1.15pt] (0.5,4) -- (1,3);
  \end{scope}
  \pgfmathsetmacro{\lam}{ln((2+sqrt(7))/3)}
  \foreach \k in {3,...,6} {
    \fill[introCH] ({1-1/\k},{3+2/\k}) circle[radius=1pt];
    \draw[introCH,fill=white,line width=.6pt]
      ({1-1/(\k+1)},{3+2/\k}) circle[radius=1pt];
  }
  \foreach \k in {2,...,6} {
    \fill[refinedUpper] ({1-1/\k},{3+3/(\k+1)}) circle[radius=1pt];
    \draw[refinedUpper,fill=white,line width=.6pt]
      ({1-1/(\k+1)},{3+3/(\k+1)}) circle[radius=1pt];
  }
  \foreach \q in {1,...,3} {
    \fill[shenMult] ({1-1/(3*\q)},{3+2*\lam/\q}) circle[radius=1pt];
    \draw[shenMult,fill=white,line width=.6pt]
      ({1-1/(3*\q+3)},{3+2*\lam/\q}) circle[radius=1pt];
  }
  \draw[fill=white,line width=.8pt] (1,3) circle[radius=2pt];
  \draw[->,line width=.6pt] (0.48,2.91) -- (1.025,2.91);
  \draw[->,line width=.6pt] (0.48,2.91) -- (0.48,4.10);
  \foreach \x/\tick in {0.5/{\tfrac12},0.6666667/{\tfrac23},0.75/{\tfrac34},1/{1}} {
    \draw (\x,2.91) -- ++(0,-.025) node[below=2pt] {$\tick$};
  }
  \foreach \y in {3,3.5,4} {
    \draw (0.48,\y) -- ++(-.004,0) node[left=2pt] {$\y$};
  }
  \node[below] at (.75,2.72) {Percentile $\alpha$};
  \node[rotate=90] at (.433,3.55) {Distortion};
  \path (0.5,4) -- (1,3)
    node[pos=.42,below=5pt,sloped,text=black] {$5-2\alpha$};
  \path ({2/3},4) -- (1,3)
    node[pos=.35,above=4pt,sloped,text=introUpper] {$6-3\alpha$};
    
    \begin{scope}[yshift=-5pt]
      \draw[shenAdd,line width=.9pt]
        (.505,3.642)--(.535,3.642);
      \node[anchor=base west,text=shenAdd] at (.542,3.62)
        {$3+\frac{2}{s_\alpha - 72}$};
    
      \draw[shenMult,line width=.9pt]
        (.505,3.462)--(.535,3.462);
      \node[anchor=base west,text=shenMult] at (.542,3.44)
        {$3+\frac{2\lambda}{\floor{\sfrac{s_\alpha}{3}}}$};
    
      \draw[refinedUpper,densely dotted,line width=1pt]
        (.505,3.282)--(.535,3.282);
      \node[anchor=base west,text=refinedUpper] at (.542,3.26)
        {$3+\frac{3}{s_\alpha+1}$};
    
      \draw[introCH,densely dotted,line width=.75pt]
        (.505,3.102)--(.535,3.102);
      \node[anchor=base west,text=black] at (.542,3.08)
        {$3+\frac{2}{s_\alpha}$ (Lower Bound)};
    \end{scope}
\end{tikzpicture}

\caption{Bounds on the $\alpha$-percentile distortion of \abcalphaml.
Percentiles with the same value of $s_\alpha=\floor{1/(1-\alpha)}$ lie on the same step of each staircase bound.
Solid and dotted black are asymptotic lower bounds for arbitrary and weighted tournament rules, respectively; 
the dotted bound is tight under CH/TC. 
Solid blue is our $6-3\alpha$ upper bound, and dotted blue is its refined bound $3+3/(s_\alpha+1)$;
green and orange follow from Shen's multiplicative and additive girth bounds~\citep{shen:ch:2002}, giving $3+2\lambda/\floor{\sfrac{s_\alpha}{3}}$ and ${3+2/(s_\alpha}-72)$, where $\lambda=\ln((2+\sqrt{7})/3)$.
The distortion of \abcalphaml lies in the shaded region between the dotted staircase and the displayed upper bounds.
The additive bound is strictly best among these unconditional upper bounds for all $300/301\approx0.996678\le\alpha<1$. 
The endpoint $\alpha=1$ is shown only as a limit.}
\label{fig:percentile-prior-bounds}
\end{figure}

Further applying \cref{thm:degree-distortion-translation} to Shen's multiplicative and additive bounds gives the comparison in \cref{fig:percentile-prior-bounds}. 
Our $\sfrac{3}{2}$-approximation's $6-3\alpha$ guarantee improves these translated bounds on broad percentile ranges; the additive bound is strongest among the displayed unconditional guarantees only very close to $\alpha=1$. 
The blue shading shows the gap between the asymptotic lower bound for weighted-tournament rules and the smallest displayed upper bound.

\section{Lower Bounds on \texorpdfstring{$\alpha$}{alpha}-Percentile Distortion} 
\label{sec:lower_bound}

\subsection{An Asymptotic Lower Bound of \texorpdfstring{$5-2\alpha$}{5-2 alpha} for All Randomized Voting Rules}
\label{subsec:general-lower-bound}

In the deterministic setting, \citet{anshelevich:bhardwaj:elkind:postl:skowron} showed that the $\alpha$-percentile distortion of every voting~rule is unbounded for $\alpha \in [0, \sfrac{1}{2})$, at least~5 for $\alpha \in [\sfrac{1}{2}, \sfrac{2}{3})$, and at least~3 for $\alpha \in [\sfrac{2}{3}, 1)$.
Subsequently, \citet{kApprovalVeto} improved the latter lower bound from~3 to~5 for $\alpha \in [\sfrac{2}{3}, 1-\sfrac{1}{m})$, and showed that these bounds are tight: the optimal bound is~5 for $\alpha \in [\sfrac{1}{2}, 1-\sfrac{1}{m})$ and~3 for $\alpha \in [1-\sfrac{1}{m}, 1)$. 

In the randomized setting, \citet{anshelevich:postl:randomized} gave a lower bound of 3 for $\alpha = \half$.
We now give a lower bound for every $\alpha \in [\half, 1)$. 
For the special case $\alpha=\half$, \cref{thm:lower_bound} improves the lower bound   from $3$ to $4-\sfrac{4}{m}$, with a slightly sharper bound of $4-\sfrac{3}{m}$ for odd $m$. 
The proofs of both theorems in this section are given in \cref{app:lower-bound-proofs}.

\begin{theorem} \label{thm:lower_bound}
	For every $\alpha \in [\half,1)$, the $\alpha$-percentile distortion of every randomized voting rule is at least 
	\[
		5 - \frac{2\floor{\alpha m + 2}}{m},
	\]
	which converges to $5-2\alpha$ as $m \to \infty$.
\end{theorem}

\begin{corollary}
\label{cor:lower-bound-median-maximum}
	For median~cost ($\alpha=\half)$, every randomized rule has distortion at least $4-\sfrac{4}{m}$; the bound improves to $4-\sfrac{3}{m}$ for odd~$m$.
	For~maximum cost, every randomized rule has distortion at least $3-\sfrac{2}{m}$.
\end{corollary}

\begin{proof}
    The result for the median cost is obtained simply by substituting $\alpha=\half$ into \cref{thm:lower_bound}.
    For the maximum cost, observe that the construction in the proof of \cref{thm:lower_bound} has $n=m$, so the maximum-cost objective corresponds to $\alpha=1-\frac{1}{m}$.
    Substituting this value of $\alpha$ into \cref{thm:lower_bound} gives the claimed~bound.
\end{proof}

\subsection{A Stronger Lower Bound for Weighted Tournament Rules}
\label{subsec:weighted-tournament-lower-bound}

We next provide a stronger lower bound for weighted tournament rules.
Recall that a weighted tournament rule \citep{laslier1997} is a voting rule which receives only the pairwise victory margins for each pair of candidates instead of the full election \elec; that is, it learns, for each pair $c,c'$ of candidates, the number of voters $v$ ranking $c \succ_v c'$.
Many well-known deterministic voting rules, such as Copeland, Kemeny, Ranked Pairs, and Schulze are weighted tournament rules; among randomized voting rules, \cml and C2 Maximal Lotteries as well as the ABC Maximal Lotteries we introduce are weighted tournament rules \citep{laslier1997,kemeny:mathematics-without-numbers,tidemanIndependenceClonesCriterion1987,schulzeNewMonotonicCloneindependent2011,kreweras1965,fishburn1984,frank:lederer:c1}. 
Our lower bound matches, asymptotically, the upper bound for \abcalphaml, assuming that the Caccetta-H\"{a}ggkvist Conjecture is true. 
The asymptotic lower bound forms a staircase in $\alpha$, matching the lower bound $5-2\alpha$ obtained from \cref{thm:lower_bound} in the limit $m \to \infty$ when $\alpha=1-1/k$ for an integer $k \ge 2$, and strictly exceeding it otherwise.

\begin{theorem}
\label{thm:weighted-tournament-lower-bound}
For every weighted tournament rule $\alg$, every $\alpha \in [\half, 1)$, 
and every $\epsilon > 0$, there exists an election \elec such that 
$\dist^{\alpha}_{\elec}(\alg(\elec)) \geq 3+\frac{2}{\floor{1/(1-\alpha)}} - \epsilon$.
\end{theorem}

The proof, given in \cref{app:lower-bound-proofs}, defines an election with recursively nested cyclic preferences. 
The fact that the voting rule is a weighted tournament rule allows us to restrict the possible equilibria enough to show that one of a set of metrics we define results in high $\alpha$-percentile distortion.

\section{Conclusion and Open Problems}
\label{sec:conclusion}

We studied the $\alpha$-percentile distortion of randomized voting rules.
Our main conceptual contribution was the introduction of ABC-Maximal Lotteries, an asymmetrically biased version of the well-known \cml which naturally allows their extension to non-tournament digraphs.
Our analysis showed that \abcalphaml has $\alpha$-percentile distortion at most $3+\frac{2}{\floor{1/(1-\alpha)}}$ if and only if the corresponding Thomass\'{e}-Charbit degree condition holds. 
When this condition holds, its distortion matches our lower bound for weighted tournament rules, and it is therefore optimal among all such rules.
Furthermore, 
in that case, its distortion is optimal among all (including non-tournament) randomized voting rules for all $\alpha$ of the form $1-1/s$ for integer $s$. 

Because the Thomass\'{e}-Charbit Conjecture would be implied by the famous Caccetta-H\"{a}ggkvist Conjecture (of which it is a special case), our work adds yet another reason to aim for either conjecture's resolution.
It should be noted that the important (and equally notorious) special case $\girth=3$ would be resolved positively by the recently claimed proof by ChatGPT Astra \citep{OpenAI:seymour} of Seymour's Two-Neighborhood Conjecture \citep{dean:latka:squaring-tournament,kaneko:locke:minimum-degree,CHSurvey}.
However, the girth-3 case by itself does not lead to any improved distortion bounds, and the conjecture appears to be still completely open for $\girth > 3$. 

A very intriguing open question is resolving the gap between the lower bound of $5-2\alpha$ on the distortion of arbitrary randomized voting rules, and the bound of $3+\frac{2}{\floor{1/(1-\alpha)}}$ for weighted tournament rules.
Can the lower bound for general rules be improved, or is there a genuine gap between the randomized distortion that can be achieved for the two classes of rules?
Under the Thomass\'{e}-Charbit Conjecture, both classes achieve the same optimal distortion at every
$\alpha=1-1/s$ for an integer $s\ge2$, so any advantage of general rules can occur only between these percentiles.

While our bound on the distortion of \abcalphaml is conditioned on the Thomass\'{e}-Charbit Conjecture, it is of course conceivable that a different randomized voting rule, perhaps even a different weighted tournament rule, could achieve the same bounds unconditionally. 
Absent a resolution of the Thomass\'{e}-Charbit Conjecture, this constitutes an interesting direction for future work.

In the introduction, we mentioned that for the median distortion specifically, \cref{thm:lower_bound} establishes a lower bound of $4-\sfrac{3}{m}$ for odd $m$, and $4-\sfrac{4}{m}$ for even $m$.
In \cref{sec:game-value-degree}, we showed that ABC$\half$-Maximal Lotteries have median distortion 
at most $4-\sfrac{1}{m}$.
This leaves a small gap, and closing this gap could be of interest, in particular if it leads to new interesting voting rules or insights.

\subsubsection*{AI Methodology}

The question, ABC game, and ABC$\alpha$-maximal lotteries were formulated without any input from LLMs.
Similarly, the results in \cref{sec:abc-game,subsec:game-value-degree,subsec:general-lower-bound} and in Appendices \ref{sec:max-cost}, \ref{subsec:c1-maximal-lotteries}, \ref{sec:total-cost}, \ref{app:abc-game-proofs}, \ref{app:general-lower-bound} and \ref{subsec:positive-game-value} were obtained without any AI assistance, revealing the connections to the Thomass\'{e}-Charbit and Caccetta-H\"{a}ggkvist conjectures.
The lower bound in \cref{subsec:weighted-tournament-lower-bound} was based on a construction developed without AI assistance, but completed with AI.
The results in \cref{sec:game-value-distortion,sec:CH} were obtained by GPT-6 Astra in multiple lengthy
interactive sessions.
We found the writeup to be very hard to understand, so we completely rewrote the proofs of both results from scratch, including changing the proof structure.
In the process of finalizing the~manuscript, we had GPT-6 Astra and GPT-6.1 Sol check for typos, inconsistencies, and other minor mistakes.

\bibliographystyle{plainnat}

\bibliography{davids-bibliography/names,davids-bibliography/conferences,davids-bibliography/bibliography,davids-bibliography/publications,references}

\clearpage

\appendix
\crefalias{section}{appendix}

\section{Improved Bounds for Maximum Cost}
\label{sec:max-cost}

An interesting special case of the $\alpha$-percentile distortion is obtained when $\alpha\in[1-\sfrac{1}{n},1)$: in that case, $\floor{\alpha n+1}=n$, so the objective is to (approximately) minimize the cost of the worst-off voter.
This is also known as the max-cost objective.
In this case, the $\alpha$-majority digraph specializes to the \emph{Pareto dominance digraph}: $(a,b)\in \edgesalpha$ if and only if every voter prefers $a$ to $b$.
Since Pareto dominance is acyclic, this digraph always has a source node, and its source nodes are precisely the~set of \emph{Pareto undominated} candidates, i.e., the candidates $a$ such that for all candidates $b \neq a$, at least one voter $v$ prefers $a$ over $b$.

Every candidate $a \in P$ gives Alice payoff $\abcp_A(a,b)=1$ against every pure strategy $b$ of Bob, 
so every lottery supported on $P$ is maximin.
Conversely, if a mixed strategy $\xvec \in \Delta_{\CANDS}$ assigns positive probability 
to some candidate $c\notin P$,  then some candidate $b$ Pareto dominates $c$, 
and $\abcp_A(\xvec,b) = 1-2\sum_{(b,a) \in \edgesalpha} \xcomp{a} < 1$.
Thus, Alice's equilibrium strategies are exactly the lotteries supported on $P$.
Moreover, the $\alpha$-uncovered~set is exactly  $U(\digalphaelec)=P$: 
every source has an empty in-neighborhood and is therefore uncovered, while every non-source has a nonempty in-neighborhood and is covered by any source.
Therefore, for every election $\election$ and $\alpha\in[1-\sfrac{1}{n},1)$, we have that 
$\allmaximal^\alpha{\elec} = \Delta_{P(\elec)}$.

While the game value of 1, together with \cref{thm:abcalpha-distortion}, implies an upper bound of 3 on the max-cost distortion, in the following \cref{thm:abcalpha-max-cost}, we show that choosing \emph{uniformly} from $P$ guarantees a slight improvement over this bound, in fact exactly matching the lower bound.

\begin{theorem} \label{thm:abcalpha-max-cost}
	Choosing uniformly from the Pareto undominated candidates $P$ has $\alpha$-percentile distortion at most $3-\sfrac{2}{m}$ for all $\alpha \in [1-\sfrac1n, 1)$.
\end{theorem}

\begin{proof}
	Fix an election $\elec$, a constant $\alpha\in[1-\sfrac{1}{n},1)$, and a metric $d\cons\prof$. 
	Then, $\cost^\alpha_d(c)=\max_{v\in\VOTERS}d(v,c)$ for every $c\in\CANDS$.
	Let $\wvec$ be the uniform lottery over the set of Pareto undominated candidates $P = U(\digalphaelec)$. 
	There exists a Pareto undominated optimal candidate $c^\star\in P$.
	Indeed, starting from any optimal candidate, if it~is Pareto dominated, replace it by a candidate that Pareto dominates it.
	Metric consistency ensures that this~replacement cannot increase its max cost, and hence the resulting candidate remains optimal.
	Because Pareto domination is acyclic, this process eventually terminates at a Pareto undominated optimal candidate. 

	For every $c \in P\setminus\set{c^\star}$, 
	we have $(c^\star, c)\notin \edgesalpha$ 
	because $c$ is a source node.
	Thus, \cref{lem:cost-comparison-no-edge} gives $\cost^\alpha_d(c)\le3\cdot\cost^\alpha_d(c^\star)$.
	Consequently,
	\[
		\cost^\alpha_d(\wvec)
		=
		\frac1{\card{P}} \cdot \sum_{c\in P}\cost^\alpha_d(c)
		\le
		\frac{1+3(\card{P}-1)}{\card{P}}\cdot\cost^\alpha_d(c^\star)
		=
		\left(3-\frac2{\card{P}}\right) \cdot \min_{c\in\CANDS}\cost^\alpha_d(c).
	\]
	Since $\card{P} \le m$, we have $\dist^\alpha_{\elec}(\wvec) \le 3-\sfrac2m$, as desired.
\end{proof}

Notice that the bound of \cref{thm:abcalpha-max-cost} is best possible among all randomized voting rules, as it matches the lower bound of \cref{cor:lower-bound-median-maximum}.

\section{The Condorcet Game and its Percentile Distortion}
\label{sec:c1-maximal-lotteries}

We review the \emph{Condorcet game} underlying the classical randomized tournament rule \emph{\cml} \citep{kreweras1965,fishburn1984} and the tournament solution known as the bipartisan set \cite{laslier1997}. 
We first prove an upper bound of $4$ for the $\alpha$-percentile distortion of \cml, and then prove a lower bound of $4-3/m$ for all randomized unweighted tournament rules on elections with $m=3^t$ candidates. Together, these results establish asymptotic tightness for every fixed $\alpha\in[\half,1)$.

Throughout this section, let $\tour=(\CANDS,\arcs)$ be the majority tournament of an election \election, with pairwise ties oriented arbitrarily.
Thus, every arc $(i,j)\in\arcs$ is supported by at least $n/2$ voters who prefer $i$ to $j$.
We distinguish the tournament $\tour$ from the $\half$-majority digraph $\dig^{\half}_{\elec}$, in which tied pairs have no arc.
The uncovered~set $U(\tour)$ uses the definition from \cref{sec:prelims}; on a tournament, candidate $j$ covers candidate~$i$ precisely when~${\dominator[\tour](j)\subsetneq\dominator[\tour](i)}$.

\begin{definition}[Condorcet Game]
\label{def:c1-condorcet-game}
The \emph{Condorcet game} over $\tour$, denoted by $\mathcal{G}^C_{\tour}$, is a zero-sum game in which Alice and Bob simultaneously choose candidates $i,j\in\CANDS$, respectively.
Alice's payoff is
\[
p^C_A (i,j)=
\begin{cases}
0, & \text{if } i=j,\\
+1, & \text{if } (i,j)\in\arcs,\\
-1, & \text{if } (j,i)\in\arcs,
\end{cases}
\]
and Bob receives $-p^C_A(i,j)$.
The payoff matrix is skew-symmetric: $p^C_A(i,j)=-p^C_A(j,i)$.
For mixed strategies $\avec,\bvec\in\Delta_{\CANDS}$, we write
$p^C_A(\avec,\bvec) = \sum_{i,j \in \CANDS} \acomp{i} \bcomp{j} \cdot p^C_A(i,j)$.
\end{definition}

The only difference between this game and the ABC game on $\tour$ is the payoff when both players choose the same candidate: it is $0$ in the Condorcet game and $1$ for Alice in the ABC game.
As for any finite zero-sum game, Alice's equilibrium strategies are her maximin strategies, and the equilibrium payoff is the~value of the game.
Unlike the ABC game, the Condorcet game always has value 0 and a~unique equilibrium.

\begin{proposition}[\citet{laslier1997}, Proposition 6.2.2 and Theorem 6.2.6]
\label{prop:c1-equilibrium}
For every tournament $\tour$, the Condorcet game has value $\gamevalue{\mathcal{G}^C_{\tour}}=0$ and a unique equilibrium $(\avec^*,\bvec^*)$, which is symmetric: $\avec^*=\bvec^*$.
\end{proposition}

The classical rule \cml and the tournament solution known as the bipartisan set are both based on the Condorcet game.

\begin{definition}[\cml and Bipartisan Set]
\label{def:c1-maximal-lotteries}
Given a tournament $\tour$, \emph{\cml} outputs the lottery $\avec\in\Delta_{\CANDS}$ for which $(\avec,\avec)$ is the unique equilibrium of $\mathcal{G}^C_{\tour}$.
The \emph{bipartisan set} of $\tour$ is $B(\tour)=\supp(\avec)$.
The lotteries and bipartisan set of an election \elec are defined as the lotteries and bipartisan set of \elec's majority tournament $\tour$.
\end{definition}

The support of the equilibrium is contained in the uncovered set.

\begin{theorem}[\citet{laslier1997}, Theorem 6.3.3]
\label{thm:c1-bipartisan-uncovered}
$B(\tour)\subseteq U(\tour)$ for every tournament $\tour$.
\end{theorem}

We now use these properties, together with \cref{lem:cost-comparison-no-edge,lem:cost-in-uncovered-set}, to bound the $\alpha$-percentile distortion of \cml.

\subsection{Upper Bound for \cml}
\label{subsec:c1-maximal-lotteries}

\begin{theorem}
\label{thm:cml}
For every $\alpha\in[\half,1)$, \cml has $\alpha$-percentile distortion at most $4$.
\end{theorem}

\begin{proof}
	Consider an election \election, and let $\avec\in\Delta_{\CANDS}$ be the lottery returned by \cml on its majority tournament $\tour$.
	By the minimax theorem and \cref{prop:c1-equilibrium}, Alice's expected payoff against any pure strategy $j\in\CANDS$ of Bob satisfies
	\begin{equation} \label{eq:cml:1}
		p^C_A(\avec,j) = \sum_{(i,j)\in\arcs}\acomp{i}-\sum_{(j,i)\in\arcs}\acomp{i}\ge\gamevalue{\mathcal{G}^C_{\tour}} = 0.
	\end{equation}
	Since the two sums together equal $1-\acomp{j}$, it follows that
	\begin{equation} \label{eq:cml:2}
		\sum_{(j,i)\in\arcs}\acomp{i}\le\frac{1-\acomp{j}}{2}.
	\end{equation}
	
	Let $\alpha\in[\half,1)$ and a metric $d\cons\prof$.
	By \cref{thm:c1-bipartisan-uncovered}, $\supp(\avec)\subseteq U(\tour)$.
	The bound $\cost^\alpha_d(i) \le 3 \cdot \cost^\alpha_d(j)$ for $(i,j) \in \arcs$ follows directly from \cref{lem:cost-comparison-no-edge}, since at most $n/2\le\alpha n$ voters prefer $j$ to $i$, so $(j,i)$ is absent from the $\alpha$-majority digraph.
	For $i \in U(\tour)$, the argument of \cref{lem:cost-in-uncovered-set} gives $\cost^\alpha_d(i) \le 5 \cdot \cost^\alpha_d(j)$: if $(j,i) \in \arcs$, the fact that $i$ is uncovered implies the existence of a path $i \to k \to j$, and each of its arcs is supported by at least $n/2$ voters, even when a pairwise tie is oriented arbitrarily.
	Thus, both supporting sets intersect the set of $q=\floor{\alpha n}+1>n/2$ voters closest to $j$, so the same voter choices and distance bounds apply.
	Applying these cost comparisons gives, for every candidate $j$,
	\begin{align*}
	\cost^\alpha_d(\avec)
		& = \acomp{j} \cdot \cost^\alpha_d(j)
		  + \sum_{(i,j)\in\arcs} \acomp{i} \cdot \cost^\alpha_d(i)
		  + \sum_{(j,i)\in\arcs} \acomp{i} \cdot \cost^\alpha_d(i)\\
		& \le \left( \acomp{j} + 3 \cdot \sum_{(i,j)\in\arcs} \acomp{i}
		  + 5 \cdot \sum_{(j,i)\in\arcs} \acomp{i} \right) \cdot \cost^\alpha_d(j)\\
		& = \left( \acomp{j} + 3 \cdot (1-\acomp{j})
		  + 2  \cdot \sum_{(j,i)\in\arcs} \acomp{i} \right) \cdot \cost^\alpha_d(j)\\
		& \le (4 - 3 \cdot \acomp{j}) \cdot \cost^\alpha_d(j)
		  \; \le \; 4 \cdot \cost^\alpha_d(j),
	\end{align*}
	where the penultimate inequality uses \cref{eq:cml:2}.
	Letting $j$ specifically be an optimal candidate and taking the supremum over consistent metrics $d$ proves $\dist^\alpha_{\elec}(\avec) \le 4$.
\end{proof}

\paragraph{Total cost}
\citet{frank:lederer:c1} showed that \cml has total-cost distortion at most $4$.
The two tournament cost comparisons also hold for total cost, by Corollary~8 and Theorem~15 of \citet{anshelevich:bhardwaj:elkind:postl:skowron}.
Substituting these inequalities in the proof of \cref{thm:cml} gives a~short alternative proof of that result.
See \cref{sec:total-cost} for the corresponding ABC guarantee and comparison.

\subsection{Lower Bound for Unweighted Tournament Rules}

\begin{corollary}\label{cor:unweighted-percentile-lower-bound}
For every randomized unweighted tournament rule $\alg$, every fixed $\alpha\in[\half,1)$, and every integer $t\ge1$, there is an election with $m=3^t$ candidates on which $\alg$ has $\alpha$-percentile distortion at least $4-3/m$.
Consequently, every such rule has asymptotic $\alpha$-percentile distortion at least $4$.
\end{corollary}

\begin{proof}
Use the three-voter construction from the proof of \cref{thm:weighted-tournament-lower-bound}, which also applies when $t=1$.
The candidates are indexed by $X=\{0,1,2\}^t$, with $m=3^t$, and the voter types are $v_0,v_1,v_2$.
Its majority tournament is the iterated lexicographic product of a directed three-cycle.
Choose an integer $L\ge1$ with $2L+1>1/(1-\alpha)$, and replace each of $v_0,v_2$ by $L$ copies while retaining one copy of $v_1$.
Every original two-against-one majority remains strict: its two sides now have weights $L+1$ and $L$, or $2L$ and $1$.
Thus, voter replication leaves the labeled unweighted majority tournament unchanged, although it may change pairwise vote counts.

Copy the metric rows from the construction along with the voters; this preserves consistency and all quadrilateral inequalities.
The candidate $c^*$ has $2L$ voter distances equal to $1$ and one equal to $5$.
Of the remaining candidates, $(m-1)/2$ have $L$ distances equal to $1$, $L$ equal to $3$, and one equal to $5$; the other $(m-1)/2$ have $L$ distances equal to $3$ and $L+1$ equal to $5$.
Our choice of $L$ and the fact that $\alpha\ge\half$ imply
\[
L+1\le\floor{\alpha(2L+1)}+1\le2L.
\]
Hence these three classes have $\alpha$-percentile costs $1$, $3$, and $5$, respectively, and the optimal cost is $1$.

For each $z\in X$, relabel every candidate $c_x$ as $c_{x+z}$, with addition coordinate-wise modulo $3$, in both the election and its consistent metric.
These translations preserve the first coordinate at which two labels differ and the cyclic orientation of their digits there, so all the resulting elections have the same labeled unweighted majority tournament.
They also have the same number of voters.
Hence $\alg$ returns the same lottery $\pvec$ on every one of them; no neutrality assumption is needed.
Across these $m$ relabeled elections and metrics, each fixed candidate label has percentile cost $1$ once, $3$ exactly $(m-1)/2$ times, and $5$ exactly $(m-1)/2$ times.
The average expected percentile cost of $\pvec$ is therefore
\[
\sum_{x\in X} \pcomp{x} \cdot \frac{1+3(m-1)/2+5(m-1)/2}{m}
= 4-\frac{3}{m}.
\]
Since each constructed metric has optimal cost $1$, at least one has distortion at least this average.
Letting $t\to\infty$ proves the asymptotic claim.
\end{proof}

Together, \cref{thm:cml,cor:unweighted-percentile-lower-bound} show that the upper bound of $4$ for \cml is asymptotically tight as the number of candidates grows.
The finite-candidate lower bound above is established for $m=3^t$, not as an equality of distortion for each fixed $m$.

\section{The Total-Cost Distortion of \texorpdfstring{\abcml}{ABC (1/2)-Maximal Lotteries}}
\label{sec:total-cost}

While our development of Asymmetrically Biased Condorcet (ABC) Games and the corresponding lotteries was primarily motivated by the goal of obtaining randomized voting rules with low/optimal \emph{$\alpha$-percentile distortion}, ABC Maximal Lotteries are natural in their own right, and it is therefore worthwhile to investigate their distortion with respect to the total-cost objective.
Indeed, the study of randomized voting rules with low total-cost distortion has been a very active and fruitful area of research lately \citep{breaking_barrier,frank:improved:2026,ye:half:2026,shah:improving:2026,cai:etal:stable:2026}, and among others has led to renewed interest in \cml \citep{frank:lederer:c1} and related randomized voting rules.

Recall that the \emph{total cost} of a candidate $c$ under a metric $d \cons \prof$ is defined by $ \cost^+_d(c) = \sum_{v \in \VOTERS} d(v,c)$;
correspondingly, the total cost of a lottery $\wvec \in \Delta_{\CANDS}$ is $\cost^+_d(\wvec) = \Expect[c \sim \wvec]{\cost^+_d(c)}$.
Then, the \emph{total-cost distortion} of a lottery $\wvec \in \Delta_{\CANDS}$ for a given election \election is
\[
\dist^+_{\elec}(\wvec) = \sup_{d \cons \prof} \frac{\cost^+_d(\wvec)}{\min_{c \in \CANDS} \cost^+_d(c)},
\]
and the total-cost distortion of a randomized voting rule $\alg$ is $\dist^+(\alg) = \sup_{\elec} \dist^+_{\elec}(\alg(\elec))$.

Our main result here is the following theorem, showing total-cost distortion bounds for \abcml mirroring the $\alpha$-percentile distortion bounds of \cref{thm:abcalpha-distortion}.

\begin{theorem} \label{thm:abctotal-distortion}
	For every election \election, \abcml has total-cost distortion at most $4 - \GV \left( \abcgametourelec \right)$.
    More precisely, for every equilibrium strategy $\pvec \in \allmaximalalpha[\half]{\elec}$, the expected total-cost distortion of $\pvec$ is at most $4 - \GV  \left( \abcgametourelec \right)$.
\end{theorem}

\begin{proof}
   The proof is virtually identical to that of \cref{thm:abcalpha-distortion}, simply substituting bounds of \citet{anshelevich:bhardwaj:elkind:postl:skowron} bounding the total cost of candidates in place of \cref{lem:cost-comparison-no-edge,lem:cost-in-uncovered-set}.
   
	Fix an election \election, and let $\wvec \in \allmaximalalpha[\half]{\elec}$ be an arbitrary ABC\half-maximal lottery.
    Let $\digraph = \tourelec$ be the election's \half-majority digraph.
    Thus, $\supp(\wvec) \subseteq U(\dig)$, and there exists a distribution $\bvec$ such that $(\wvec,\bvec)$ is a  mixed Nash equilibrium of the ABC game $\abcgame = \abcgamedig$.

	For any metric $d \cons \prof$ and any candidate $j \in \CANDS$, we now bound the total cost of $\wvec$ as follows:
	\begin{align*}
		\cost^+_d(\wvec)
		&= \sum_{(j, i) \notin \arcs} \wcomp{i} \cdot \cost^+_d(i) 
	    + \sum_{(j, i) \in \arcs} \wcomp{i} \cdot \cost^+_d(i)  \\
		& \le 3 \sum_{(j,i) \notin \arcs} \wcomp{i} \cdot \cost^+_d(j) 
		+ \sum_{(j, i) \in \arcs} \wcomp{i} \cdot \cost^+_d(i)
		\tag{by Corollary~8 of \citet{anshelevich:bhardwaj:elkind:postl:skowron}} \\
		&\le \left( 3 \sum_{(j,i) \notin \arcs} \wcomp{i}
		+ 5 \sum_{(j,i) \in \arcs}\wcomp{i} \right) \cdot \cost^+_d(j)
		\tag{by $\supp(\wvec) \subseteq  U(\dig^{1/2}_{\elec})$ and Theorem~15 of \citet{anshelevich:bhardwaj:elkind:postl:skowron}} \\
		& = \left(3 + 2 \sum_{(j,i)\in \arcs} \wcomp{i} \right) \cdot \cost^+_d(j) \\
		& \le \left( 4-\GV  \left( \abcgame \right) \right) \cdot \cost^+_d(j). 	\tag{by \cref{eqn:abcalphaml:comparison-total} with $\alpha=\half$}
	\end{align*}

	Thus, we conclude that $\dist^+_{\elec}(\wvec) \le 4-\GV \left(\abcgame\right)$, completing the proof.
\end{proof}

Combining \cref{thm:abctotal-distortion} with \cref{prop:oriented-game-value}, we obtain the following corollary:

\begin{corollary} \label{cor:abc-total-distortion}
	\abcml has total-cost distortion at most $4 - \sfrac{1}{m}$.
\end{corollary}

\citet{frank:lederer:c1} showed that \cml achieves total-cost distortion at most $4$.
Thus, \cref{cor:abc-total-distortion} gives a slight improvement; the use of \abcml in place of \cml exploits the fact that better bounds are obtained when the candidate chosen by the lottery and the optimal candidate coincide.
\citet{frank:lederer:c1} also gave a lower bound of $4-\sfrac{3}{m}$ on the total-cost distortion of randomized tournament rules.
While \cref{cor:abc-total-distortion} is somewhat closer to this lower bound, it obviously still leaves a small gap.

\section{Deferred Proofs for \cref{sec:abc-game}}
\label{app:abc-game-proofs}

Here, we provide the proofs deferred from \cref{sec:abc-game}.

\subsection{Strategies Supported on the Uncovered Set}

We begin by proving \cref{prop:uncovered-equilibrium}, showing that Alice has an optimal/equilibrium strategy supported only on nodes in the uncovered set.

\begin{proof}
	Let $(\avec,\bvec)$ be a mixed Nash equilibrium of $\abcgamedig$.
	Suppose that some node $i \in \supp(\avec)$ is covered by some node $i'$, i.e.,
	${\dominator(i') \subsetneq \dominator(i)}$.
	We first show that $\abcp_A(i',j) \ge \abcp_A(i,j)$ for every $j \in \nodes$.
	We distinguish two cases:
	\begin{itemize}
		\item If $(j,i) \notin \arcs$, then
		$j\notin\dominator(i)\supsetneq\dominator(i')$, and hence
		$(j,i') \notin \arcs$; thus,
		$\abcp_A(i',j) = \abcp_A(i,j) = 1$.
		\item If $(j,i) \in \arcs$, then
		$\abcp_A(i,j) = -1 \le \abcp_A(i',j)$
		since $\abcp_A(i',j) \in \set{-1,1}$.
	\end{itemize}
	
	Now define a new mixed strategy $\avecp \in \Delta_{\nodes}$ by moving all
	probability mass that $\avec$ assigns to $i$ onto $i'$:
	\begin{align*}
		\acompp{i'} & = \acomp{i'}+\acomp{i}
		& %
		\acompp{i} & = 0
		& %
		\acompp{j}& = \acomp{j}
		\quad\text{for all } j  \in \nodes \setminus \set{i,i'}.
	\end{align*}
	Then, for every $j \in \nodes$, we have
	\[
		\abcp_A(\avecp,j)-\abcp_A(\avec,j)
		= \sum_{k\in\nodes} \left( \acompp{k} -\acomp{k} \right) \cdot \abcp_A(k,j)
		= \acomp{i} \cdot \left( \abcp_A(i',j)-\abcp_A(i,j) \right) \ge 0.
	\]
	Thus, $\abcp_A(\avecp,j) \ge \abcp_A(\avec,j) \ge \gamevalue{\abcgamedig}$ for all $j \in \nodes$.
	Since $\avecp$ guarantees a payoff of at least \gamevalue{\abcgamedig} against every pure strategy $j$ of Bob,
	$\avecp$ is also a maximin strategy for Alice.
	Since $\bvec$ is minimax for Bob, $(\avec',\bvec)$ is again a mixed Nash equilibrium by the minimax theorem.
	
	Repeating this argument finitely many times eliminates all covered nodes from Alice's support.
	Therefore, there exists a mixed Nash equilibrium $(\avec,\bvec)$ of $\abcgamedig$ such~that $\supp(\avec) \subseteq U(\dig)$.
\end{proof}

\subsection{Distortion Bounds based on Game Value}

Next, we provide the proof of \cref{thm:abcalpha-distortion}.
The proof rests on two lemmas, bounding the costs of the candidates in the support of the lotteries.
The first lemma generalizes Theorem~24 of \citet{anshelevich:bhardwaj:elkind:postl:skowron}, who proved it for majority tournaments and the median objective ($\alpha=\half$). 
The lemma shows that when the arc $(j,i)$ is not present in the $\alpha$-majority digraph, then $i$ cannot be much worse than $j$.

\begin{lemma} 
\label{lem:cost-comparison-no-edge}
   For all $\alpha \in [\half, 1)$ and $d \cons \prof$, 
   if $(j,i) \notin \edgesalpha$,
   then $\cost^{\alpha}_d(i) \le 3 \cdot \cost^{\alpha}_d(j)$.
\end{lemma} 

\begin{proof}
	Let $q := \floor{\alpha n + 1}$ and let $r := \cost^{\alpha}_d(j)$.
	By the definition of $\cost^{\alpha}_d(j)$, there exists a set $Q$ of $q$ voters such that $d(v,j) \le r$ for every $v \in Q$.
	
	Since $(j,i) \notin \edgesalpha$, strictly fewer than $q$ voters prefer $j$ to $i$. 
	Therefore, there exists some voter $v \in Q$ who prefers $i$ to $j$. 
	Since $d \cons \prof$, this implies $d(v,i) \le d(v,j)$.
	As $v \in Q$, we also have $d(v,j) \le r$, and hence $d(v,i) \le r$.
	
	For any voter $v' \in Q$,
	by the triangle inequality,
	$d(v',i) \le d(v',j) + d(v,j) + d(v,i) \le r + r + r = 3r$.
	Thus, there are at least $q$ voters whose distance to $i$ is at most $3r$. 
	Therefore, $\cost^{\alpha}_d(i) \le 3r = 3 \cdot \cost^{\alpha}_d(j)$, as desired.
\end{proof}

The second lemma shows that the distortion of any candidate in the uncovered set cannot be much larger than optimal.
It generalizes Theorem~27 of \citet{anshelevich:bhardwaj:elkind:postl:skowron}, who had proved it for majority tournaments and the median objective ($\alpha=\half$).

\begin{lemma} 
\label{lem:cost-in-uncovered-set}
    For all $\alpha \in [\half, 1)$, $j \in \CANDS$ and $d \cons \prof$, 
	if $i \in U(\digalpha)$,
    then $\cost^{\alpha}_d(i) \le 5 \cdot \cost^{\alpha}_d(j)$. 
\end{lemma}

\begin{proof}
	Let $q := \floor{\alpha n + 1}$ and $r := \cost^\alpha_d(j)$. 
	By the definition of $\cost^{\alpha}_d(j)$, there exists a set $Q$ of $q$~voters such that $d(v,j) \le r$ for every $v \in Q$.
	
	Fix the $\alpha$-majority digraph \digraphalpha.
    If $(j,i) \notin \edgesalpha$, the result follows from \cref{lem:cost-comparison-no-edge}. 
	Hence, suppose that $(j,i) \in \edgesalpha$, which implies that $j \in \dominator[\dig](i)$. 
    Because $\digalpha$ has no self-loops, $j \notin \dominator(j)$, implying that $\dominator(j) \neq \dominator(i)$.
    Because $i$ is uncovered, $\dominator(j)$ cannot be a \emph{strict} subset of $\dominator(i)$, and we proved that it cannot equal $\dominator(i)$, so we obtain that 
    $\dominator(j) \nsubseteq \dominator(i)$.
	Thus, there exists a candidate $k \in \dominator(j) \setminus \dominator(i)$, 
	i.e., $(k,j) \in \edgesalpha$ and $(k,i) \notin \edgesalpha$.

	Because $(k,j) \in \edgesalpha$, at least $q$ voters prefer $k$ to $j$.
	As $\card{Q}=q>n/2$, this set of voters intersects~$Q$.
	Let $v \in Q$ be some voter who prefers $k$ to $j$.
	Since $d \cons \prof$, this implies that $d(v,k) \le d(v,j) \le r$.
	Hence, by~the triangle inequality, we get
	\begin{equation} 
    	d(j,k) \le d(j,v)+d(v,k) \le 2r. 
        \label{eqn:cost-uncovered:b-c-distance}
	\end{equation}
	
	Because $(k,i) \notin \edgesalpha$, fewer than $q$ voters prefer $k$ to $i$.
	As $\card{Q}=q$, not all voters in $Q$ prefer $k$ to $i$.
	Therefore, there exists some voter $v' \in Q$ who prefers $i$ to $k$.
	Since $d \cons \prof$, this implies $d(v',i) \le d(v',k)$.
	Combining this with the triangle inequality, 
	the fact that $v' \in Q$, and \cref{eqn:cost-uncovered:b-c-distance}, we get
	\begin{equation} 
		d(v',i) \le d(v',k) \le d(v',j)+d(j,k) \le r+2r=3r.
        \label{eqn:cost-uncovered:vp-a-distance}
	\end{equation}
	
	Applying the triangle inequality once more, and using that $v' \in Q$ together with \cref{eqn:cost-uncovered:vp-a-distance}, we get
	\begin{equation} 
		d(i,j) \le d(i,v')+d(v',j) \le 3r+r=4r.
        \label{eqn:cost-uncovered:a-b-distance}
	\end{equation}
	
	Finally, for every voter $v'' \in Q$, the triangle inequality and \cref{eqn:cost-uncovered:a-b-distance} give
	\begin{equation*} 
		d(v'',i) \le d(v'',j)+d(j,i) \le r+4r=5r.
	\end{equation*}
	
	Therefore, at least $q$ voters are within distance $5r$ of $i$;
	thus, $\cost^\alpha_d(i) \le 5r = 5 \cdot \cost^\alpha_d(j)$, as~desired.
\end{proof}

With these two lemmas in place, we can now prove \cref{thm:abcalpha-distortion}.

\begin{proof}[Proof of \cref{thm:abcalpha-distortion}]
	Fix an election \election and $\alpha\in[\half,1)$, and let $\avec \in \allmaximalalpha{\elec}$ be an arbitrary ABC$\alpha$-maximal lottery.
    Thus, $\supp(\avec) \subseteq U(\digalphaelec)$, and there exists a distribution $\bvec$ such that $(\avec,\bvec)$ is a~Nash equilibrium of the ABC game $\abcgame = \abcgamedigalphaelec$.

	By the minimax theorem, Alice's expected payoff from playing the~mixed strategy $\avec$ against any pure strategy $j \in \CANDS$ of Bob is \begin{equation} 
		\abcp_A(\avec, j) = \sum_{(j,i) \notin \edgesalpha} \acomp{i} - \sum_{(j,i) \in \edgesalpha} \acomp{i} \ge \gamevalue{\abcgame}.
        \label{eqn:abcalphaml:comparison-single-strategy}
	\end{equation}
	
 	Since $\sum_{(j,i) \notin \edgesalpha} \acomp{i} + \sum_{(j,i) \in \edgesalpha} \acomp{i} = 1$ for all $j \in \CANDS$, \cref{eqn:abcalphaml:comparison-single-strategy} implies that
 	\begin{equation} 
		\sum_{(j,i) \in \edgesalpha} \acomp{i} \le \frac{1 -  \gamevalue{\abcgame}}{2}. 
        \label{eqn:abcalphaml:comparison-total}
	\end{equation}

	For any metric $d \cons \prof$ and any candidate $j \in \CANDS$, we now bound the $\alpha$-percentile cost of $\avec$ as follows:
	\begin{align*}
		\cost^\alpha_d(\avec)
		&= \sum_{(j,i) \notin \edgesalpha} \acomp{i} \cdot \cost^\alpha_d(i) 
	    + \sum_{(j,i) \in \edgesalpha} \acomp{i} \cdot \cost^\alpha_d(i)  \\
		&\le 3 \sum_{(j,i) \notin \edgesalpha} \acomp{i} \cdot \cost^\alpha_d(j) 
		+ \sum_{(j,i) \in \edgesalpha} \acomp{i} \cdot \cost^\alpha_d(i)
		\tag{by \cref{lem:cost-comparison-no-edge}} \\
		&\le \left( 3 \sum_{(j,i)\notin \edgesalpha} \acomp{i}
		+ 5 \sum_{(j,i)\in \edgesalpha}\acomp{i} \right) \cdot \cost^\alpha_d(j)
		\tag{by $\supp(\avec)\subseteq U(\dig^\alpha_{\elec})$ and \cref{lem:cost-in-uncovered-set}} \\
		&= \left(3 + 2 \sum_{(j,i)\in \edgesalpha}\acomp{i}\right) \cdot \cost^\alpha_d(j) \\
		& \leq \left(4-\gamevalue{\abcgame}\right) \cdot \cost^\alpha_d(j). 	\tag{by \cref{eqn:abcalphaml:comparison-total}}
	\end{align*}

	Thus, we conclude that $\dist^\alpha_{\elec}(\avec) \leq 4-\gamevalue{\abcgame}$ for all $\alpha \in [\half, 1)$, completing the proof.
\end{proof}

\section{Deferred Proofs for \cref{sec:game-value-distortion}}
\label{sec:section4-missing-proofs}

Here, we provide the proofs deferred from \cref{sec:game-value-distortion}.

\subsection{Equilibria Within Blocks}

We first prove that in the ABC game on \dig, the conditional equilibria when Alice and Bob play in the same block are the same as in the original digraph $H$.

\begin{proof}[Proof of \Cref{lem:induced-equilibrium}]
    Suppose for contradiction that for some $i$, the distribution \inblockv{\avec}{i} is not a best response for Alice to \inblockv{\bvec}{i}. 
    Then, by deviating to some strategy $\wvec \in \Delta_{\nodes[i]}$, Alice obtains a strictly higher payoff against $\inblockv{\bvec}{i}$.
    Replacing the components $\acomp{u}$ for $u \in \nodes[i]$ with $\proj{\avec}{i} \cdot \wcomp{u}$ now affects the game value (for Alice) as follows: if Alice or Bob choose a node in any block $j \neq i$, Alice's payoff stays the same. 
    If both Alice and Bob choose nodes in block $i$ (which happens with strictly positive probability), Bob's conditional distribution is \inblockv{\bvec}{i}.
    By playing $\avec'$, Alice plays the conditional distribution $\inblockv{\avec'}{i} = \wvec$ and guarantees herself strictly higher payoff.
    Hence, $\avec$ was not a best response, a contradiction.
    The same reasoning applies when \inblockv{\bvec}{i} is not a best response for Bob to \inblockv{\avec}{i}.

    Finally, any uncovered node in $G$ is uncovered in $G[\nodes[i]]$, so if one or both of the strategies $\avec, \bvec$ were supported on uncovered nodes, so are the induced strategies.
\end{proof}

\subsection{The Markov Chain Stationary Distribution}
\label{subsec:markov}

We first prove that the Markov Chain \MC we defined is ergodic.

\begin{proof}[Proof of \Cref{lem:markov-chain-ergodic}]
  Because $\text{gcd}(\cl,\power) = 1$, the arcs $(i, i + \power)$ form a Hamiltonian cycle, and thus witness that \MC is irreducible.
  Using exactly one arc of the form $(i,i+\power+1)$ and the remaining arcs $(i,i+\power)$ gives a cycle through the node 0 of length \glb.
  Because $\text{gcd}(\cl,\glb) = 1$, the Hamiltonian cycle and this cycle together witness that \MC is aperiodic.
  Therefore, \MC is finite and ergodic, and has a unique strictly positive stationary probability distribution $\pvec$.
\end{proof}

Next, we verify that the stationary distribution of \MC indeed defines the unique equilibrium of the ABC game on \dig.

\begin{proof}[Proof of \cref{lem:reduced-game-equilibrium}]
We begin by showing that the given $(\avec,\bvec)$ do indeed form a mixed equilibrium of the reduced game.
Then, we show that the equilibrium is unique.

Let $\avec$ be the unique stationary probability distribution of \MC.
The following system of equations gives the balance equations for the Markov Chain \MC at node $j+\power$, for all $j$:
\begin{equation}
  \acomp{j+\power}  
  = \begin{cases}
  \acomp{0} + \frac{1-\GVH}{2} \cdot \acomp{-1} 
  & \text{ if } j = 0\\
  \frac{1+\GVH}{2} \cdot \acomp{1} 
  & \text{ if } j = 1\\
  \frac{1+\GVH}{2} \cdot \acomp{j} 
  + \frac{1-\GVH}{2} \cdot \acomp{j-1} 
  & \text{ if } j \notin \set{0,1}. \\
  \end{cases}
  \label{eqn:balance-equation}
\end{equation}

We can rearrange \eqref{eqn:balance-equation} as follows:
\begin{equation}
  2\acomp{j+\power} + (1-\GVH) \cdot \acomp{j} \cdot \indicator{j \neq 0} 
  = 2\acomp{j} + (1-\GVH) \cdot \acomp{j-1} \cdot \indicator{j-1 \neq 0}.
  \label{eqn:bob-indifference}
\end{equation}

Since the reduced game is zero-sum, Bob's payoff $\abcp_B(\avec,j)$ is the negative of Alice's payoff in \cref{eqn:bob-payoff-pure-strategy}.
Writing Bob's indifference condition $\abcp_B(\avec,j-1) = \abcp_B(\avec,j)$, canceling out common terms, and rearranging shows that the indifference condition $\abcp_B(\avec,j-1) = \abcp_B(\avec,j)$ is equivalent to \cref{eqn:bob-indifference}.
This proves that Bob is indifferent between all pure strategies $j$ whenever Alice plays $\avec$.

Now let $\bvec$ be the reflection of $\avec$ about 0, as specified in the statement of the lemma. Then, we can derive that
\begin{align}
      2\bcomp{j-\power} + (1-\GVH) \cdot \bcomp{j} \cdot \indicator{j \neq 0}
      & = 
      2\acomp{(-j)+\power} + (1-\GVH) \cdot \acomp{-j} \cdot \indicator{j \neq 0} \nonumber \\ & 
      \stackrel{\cref{eqn:bob-indifference}}{=} 
      2\acomp{-j} + (1-\GVH) \cdot \acomp{(-j)-1} \cdot \indicator{(-j)-1 \neq 0} \nonumber \\ & 
      = 2\bcomp{j} + (1-\GVH) \cdot \bcomp{j+1} \cdot \indicator{j+1 \neq 0}.
      \label{eqn:derived-alice-indifference}
\end{align}
Exactly as before, by writing down Alice's indifference between playing strategies $j$ and $j+1$ against Bob playing strategy $\bvec$ and rearranging, we observe that Alice's indifference is equivalent to \cref{eqn:derived-alice-indifference}.
Because Alice is indifferent between all pure strategies against $\bvec$, and Bob is indifferent between all pure strategies against $\avec$, the pair $(\avec,\bvec)$ forms an equilibrium.

Finally, we prove that $(\avec,\bvec)$ is the \emph{unique} equilibrium of the reduced game.
Let $(\avec',\bvec')$ be any equilibrium of the reduced game.
By the interchangeability property of Nash equilibria in zero-sum games, $(\avec', \bvec)$ is also an equilibrium.
Because Bob is playing a full-support strategy, he must be indifferent between all pure strategies $j$.
But then, \cref{eqn:bob-indifference} must hold, which has \avec as its unique solution. So $\avec' = \avec$.
An identical argument shows that $\bvec' = \bvec$.
\end{proof}

\subsection{Bounding the Stationary Probability at State Zero}

Here, we show that the stationary probability of \MC at the node 0 goes to 0 as $\power \to \infty$.

\begin{proof}[Proof of \cref{lem:stationary-proability-upper-bound}]
In order to bound $\pcomp{0}$, we let $\mu_0$ denote the expected return time of \MC to $0$, and use that $\pcomp{0} = 1/{\mu_0}$.
We let $h_i$ denote the expected time for \MC to hit $0$ starting from $i$.
Then, because \MC deterministically transitions from 0 to \power, we obtain that $\mu_0 = 1 + h_{\power}$.

In order to obtain a lower bound on $h_{\power}$, we relate \MC with an easier-to-analyze Markov Chain \MCP: namely, the one in which the deterministic move from $0$ to \power is replaced with the same rule applying to all $i > 0$ in \cref{eqn:MC-transition-probabilities}.
That is, \MCP transitions from 0 to $\power$ with probability $\frac{1+\GVH}{2}$ and to $\power+1$ with probability $\frac{1-\GVH}{2}$.
The (ergodic) Markov Chain \MCP has the property that the total incoming transition probability to each node $i$ is equal, and it therefore has the uniform probability distribution $\pcompp{i} = 1/\cl$ as its stationary distribution.
As a result, its expected return time to 0 is $\mu'_0 = \cl$.

Next, we observe that the hitting times at node 0 from any node $i$ are equal under \MC and \MCP.
This is because until a walk hits 0 for the first time, all transition probabilities under \MC and \MCP are the same.
Thus, the hitting times at node 0 from node $i$ under the chain \MCP are $h'_i = h_i$ for all $i$, and in particular $h_{\power} = h'_{\power}$.
Furthermore, we observe that 
\begin{equation}
\cl = \frac{1}{\pcompp{0}} = \mu'_0 
= 1+ \frac{1+\GVH}{2} \cdot h'_{\power} + \frac{1-\GVH}{2} \cdot h'_{\power+1}, 
\label{eqn:return-time-modified}
\end{equation}
by considering the two possible first steps of \MCP.
We will now bound $h'_{\power+1}$ in terms of $h'_{\power}$.
For notational convenience in the following, we will write $q = \frac{1+\GVH}{2}$ for the transition probability from $i$ to $i+\power$; then, the transition probability from $i$ to $i+\power+1$ is $\frac{1-\GVH}{2} = 1-q$.

Any walk that starts from $\power$ and takes exactly two steps of length $\power+1$ and $\glb-3 \geq 0$ steps of length \power ends up at $1$ (without having visited 0); after one more step of length \power, it ends up at $\power +1$.
Such a sequence of steps occurs with probability
$\binom{\glb-1}{2} \cdot q^{\glb-2} \cdot (1-q)^2 =: \eta$.
Thus, we obtain that $h'_{\power} \geq \eta \cdot h'_{\power+1}$; notice that $\eta$ depends on $\GVH$ and \glb, but \emph{not} on \power (which we will later make large).
Substituting this inequality into \cref{eqn:return-time-modified}, we obtain that
\[
\cl -1 = q \cdot h'_{\power} + (1-q) \cdot h'_{\power+1}
\leq q \cdot h'_{\power} + ((1-q)/\eta) \cdot h'_{\power},
\]
and thus 
\[
  h_{\power} = h'_{\power} \geq \frac{\eta}{\eta q + 1 - q} \cdot (\cl-1).
\]
Hence, $\mu_0 \geq 1 + \frac{\eta}{\eta q + 1 - q} \cdot (\cl-1) \geq \frac{\eta}{\eta q + 1 - q} \cdot \cl$, and  $\pcomp{0} = 1/\mu_0 \leq \frac{\eta q + 1 - q}{\eta} \cdot \frac{1}{\cl}$.
As $\power \to \infty$, $\cl \to \infty$, while all other quantities are constant with respect to $\power$, showing that for sufficiently large $\power$, we have that $\pcomp{0} < \epsilon$.
\end{proof}

\subsection{Construction of the Election and \texorpdfstring{$\alpha$}{alpha}-distortion Cost} 
\label{subsec:elec-construction2}

Here, we prove \cref{lem:election-metric-construction}, showing that there is an election whose $\alpha$-majority digraph is the constructed \dig, along with a consistent metric $d$ resulting in high distortion.

We prove the lemma in three steps: first we construct an election implementing \dig, then a metric consistent with this election, and finally we compute the resulting $\alpha$-percentile costs.

\paragraph*{An election implementing $G$.} Because $H \in \majoritygraphs{\alpha}$, there exists an election $\elec_H = (\VOTERS_H, \CANDS_H, \prof_H)$ with $H = \digalpha_{\elec_H}$.
We will construct another election $\elec_C$ such that $C  = \digalpha_{\elec_C}$, i.e., an election such that its $\alpha$-majority digraph equals $C$.
From these two elections $\elec_H, \elec_C$, we then build a new election according to \cref{lem:majority-substitution}, substituting $H$ for all nodes $i \neq 0$.
We then specify how to replace $i=0$ with the two candidates $c_0, c^*$ in the rankings.

The election $\elec_C$ has \cl candidates, and $\glb+1$ voters, with the following rankings:
\begin{enumerate}
    \item All but one of the voters have rankings that are simply cyclic shifts of the identity ranking $0 \succ 1 \succ 2 \succ \cdots \succ \cl-1$.
    More specifically, the \Kth{j} \emph{shift voter} has the shifted cyclic ranking that ranks $j \cdot \power + 1$ first, for $j = 1, \ldots, \glb$.
    Observe that due to modulo arithmetic, the \Kth{\glb} shift voter actually ranks 0 first; we therefore also refer to this voter as the \emph{identity voter}.
    \item The one voter with a different ranking is the \emph{interleaving voter} who has the ordering
\begin{align*}
& \underbrace{\power \succ 2\power \succ 3\power \succ \cdots \succ \glb\power}
\succ \underbrace{\power-1 \succ 2\power -1 \succ \cdots \succ \glb\power -1} 
\succ \underbrace{\power-2 \succ 2\power-2 \succ \cdots \succ \glb\power - 2 }
\\ \succ & \cdots \succ 
\underbrace{1 \succ \power +1 \succ 2\power + 1 \succ \cdots \succ (\glb-1) \power + 1} \succ 0.
\end{align*}

That is, the interleaving voter lists candidates $j\power-k$ in increasing order of $k=0,\ldots,\power-1$ and, for each fixed $k$, in increasing order of $j=1,\ldots,\glb$, followed by $0$.
\end{enumerate}

Consider an arbitrary pair $(i,i')$ with $1 \leq i < i' \leq \cl-1$.
Write $i=j \cdot \power - k, i' = j' \cdot \power - k'$ with $j,j' \in \set{1, \ldots, \glb}$ and $k,k' \in \set{0, \ldots, \power-1}$.
The number of shift voters ranking $i'$ ahead of $i$ is exactly $j'-j$.
Because $j \leq j'$, the interleaving voter ranks $i'$ ahead of $i$ if and only if $k' < k$.
When $(i,i')$ is an arc of $C$, we have $i'-i \leq \power$, so $j'=j$ (in which case all shift voters rank $i$ ahead of $i'$), or $j'=j+1$ and $k' \geq k$, in which case the interleaving voter ranks $i$ ahead of $i'$.
In either case, all but one voter rank $i$ ahead of $i'$.
When $(i,i')$ is not an arc of $C$, we have $i'-i > \power$, which implies that $j' \geq j + 2$, or $j' = j + 1 $ and $k' < k$. In each case, at least one shift voter and a second shift voter or the interleaving voter rank $i'$ ahead of $i$, for a total of at least two voters.

Next, consider an arbitrary pair $(i,i')$ with $0 \leq i' < i \leq \cl-1$.
The identity voter ranks $i'$ ahead of $i$. 
By the same argument as for the other case, when $i'-i \leq \power (\mod \cl)$, all other shift voters and the interleaving voter rank $i$ ahead of $i'$.
Otherwise, at least one other shift voter or the interleaving voter rank $i'$ ahead of $i$.

Finally, consider a pair $(0,i)$ with $1\le i\le\cl-1$. If $i\le\power$, all $\glb$ shift voters rank $0$ ahead of $i$, while the interleaving voter ranks $i$ ahead of $0$. If $i>\power$, both the first shift voter and the interleaving voter rank $i$ ahead of $0$. Thus, the same bounds on the number of voters with an opposite ordering also hold for these pairs.

In total, we have thus verified that for every arc $(i,i')$ of $C$, at most one voter (out of $\glb+1$ total) has an opposite ordering, whereas for every non-arc $(i,i')$ of $C$, at least two voters have an opposite ordering.
Because $\frac{\glb-1}{\glb+1} < \alpha < \frac{\glb}{\glb+1}$, this proves that $C$ is the $\alpha$-majority digraph of $\elec_C$.

The actual election \elec is now obtained according to \cref{lem:majority-substitution}, substituting a disjoint copy of the digraph $H$ for each node $i \in C, i \neq 0$.
For any voter $v = (v_C, v_{H,1}, \ldots, v_{H,\cl-1})$ for whom $v_C$ is not the identity voter, we insert the two additional candidates $c_0, c^*$ in the order $c_0 \succ c^*$ in the place where 0 occurred in the prior ranking of $v$.
When $v_C$ is the identity voter, we insert $c_0, c^*$ in the order $c^* \succ c_0$ in the place where 0 occurred in the prior ranking of $v$.
Because there are $\glb+1$ types of voter $v_C$, the fraction of voters $v$ whose first component is not the identity voter is $\frac{\glb}{\glb+1} > \alpha$, so the arc $(c_0, c^*)$ is also in \digalphaelec.
Combined with \cref{lem:majority-substitution}, this proves that $G = \digalphaelec$.

\paragraph*{Constructing a metric consistent with the election.}
We now define a metric consistent with \elec under which $c^*$ has $\alpha$-percentile cost $1$, all candidates $c$ with an arc $(c_0,c)$ (except for $c^*$) have cost 5, and the remaining candidates have $\alpha$-percentile cost $3$.
We will use this metric to lower-bound the distortion of the ABC-maximal  lottery on $G$.

The cost to a voter $(v_C, v_H)$ of a candidate $c$ in block $i > 0$ will only depend on $v_C$ and $i$.
That is, for each voter, all candidates in the same block \nodes[i] (for $i \neq 0$) will have the same cost, and this cost depends only on the voter's ranking over blocks, but not on the voter's ranking within (copies of) $H$.
Specifically, the costs are given by \cref{tab:distortion-lb-costs}.

\begin{table}
\begin{center}
\begin{tabular}{@{}llll@{}}
\toprule
Voter type $v_C$ & $c^*$ & $c_0$ & $c \in \nodes[i]$ for $i > 0$ \\
\midrule
Interleaving voter & $5$ & $5$ & $5$\\
Identity voter (shift voter with $j=\glb$) & $1$ & $3$ & $3$\\
Shift voter with $j=1$ & $1$ & $1$ & $ \begin{cases} 5 & \text{if } i \le \power \\ 1 & \text{otherwise} \end{cases} $ \\
Shift voter with $2 \leq j \leq \glb-1$ & $1$ & $1$ & $ \begin{cases} 3 & \text{if } i \leq j \cdot \power\\ 1 & \text{otherwise} \end{cases} $\\
\bottomrule
\end{tabular}
\caption{Costs of candidates to voters of different types}
\label{tab:distortion-lb-costs}
\end{center}
\end{table}

First observe that these distances are in fact consistent with \elec. 
We next verify the triangle inequality $d(v,c) \leq d(v,c') + d(v',c') + d(v',c)$ for all $v,v',c,c'$.
When $v=(v_C,v_H)$ and $v_C$ is the interleaving voter, then $d(v,c) = 5 = d(v,c')$, so the triangle inequality holds.
When $d(v,c) \leq 3$, it also holds obviously.
The only other case where $d(v,c) = 5$ is when $v_C$ is the shift voter with $j=1$, and $c \in \nodes[i]$ for $1 \leq i \leq \power$.
In this case, simply note that for all $v'$, we have $d(v',c) \geq 3$, so the triangle inequality holds.

\paragraph*{Computing the $\alpha$-percentile costs.}
Because there are exactly $\glb+1$ voter types, with the same number of voters each, and $\frac{\glb-1}{\glb+1} < \alpha < \frac{\glb}{\glb+1}$, the $\alpha$-percentile cost of a candidate $c$ is exactly the second-highest cost for $c$ among the $\glb+1$ voter types.
From \cref{tab:distortion-lb-costs}, we then obtain that the $\alpha$-percentile costs $\cost^{\alpha}(c)$ are as follows:
\begin{equation*}
    \cost^{\alpha}_{d}(c) = 
    \begin{cases}
    1 & \text{for } c = c^*\\
    3 & \text{for } c = c_0\\
    5 & \text{for } c \in \nodes[i], 1 \leq i \leq \power \\
    3 & \text{for } c \in \nodes[i], i > \power
    \end{cases}
\end{equation*}
This completes the proof of \cref{lem:election-metric-construction}.
\section{Deferred Proofs from \cref{sec:lower_bound}}
\label{app:lower-bound-proofs}

In this section, we provide the deferred proofs from \cref{sec:lower_bound}.

\subsection{General Lower Bound}
\label{app:general-lower-bound}

We begin by proving \cref{thm:lower_bound}, establishing a lower bound of $5-2\alpha$ on the $\alpha$-percentile distortion of all randomized voting rules.

\begin{proof}[Proof of \cref{thm:lower_bound}]
    Fix a constant $\alpha \in [\half,1)$.
	Consider an election \election with an equal number of voters and candidates, that is, $n = m$.\footnote{The construction can be easily generalized to $n > m$ by replacing each of the $m$ voters with a cluster of $n/m$ voters with identical preferences.}
	Let $\VOTERS = \set{v_1, \ldots, v_m}$, $\CANDS = \set{c_1, \ldots, c_m}$ and $\prof = (c_i \succ c_{i+1} \succ \cdots \succ c_m \succ c_1 \succ c_2 \succ \cdots \succ c_{i-1})_{i \in [m]}$.
	That is, the voters' preferences are cyclic shifts of $c_1 \succ c_2 \succ \cdots \succ c_m$.

    We begin by constructing a metric $d \cons \prof$ where $c_m$ has optimal $\alpha$-percentile cost of 1.
	Let $k := \floor{m/2}$ and $\delta := m - 2k$.
	In other words, we have  $m = 2k + 1$ and $\delta = 1$ if $m$ is odd, and $m = 2k$ and $\delta = 0$ if $m$ is even.
	Let $\ell$ be such that $\floor{m \alpha + 1} = k + \ell$, and note that $\ell \ge 1$ since $\alpha \ge 1/2$.  
	Furthermore, let $t := k - \ell + \delta$ and note that $m = k + \ell + t$ by construction.
	  
	We construct a metric $d : \VOTERS \times \CANDS \rightarrow \R_{\ge 0}$ as follows:
	$$d(v_i, c_j) = \begin{cases}
		 5, & \text{if } i \le t\\
		 5, & \text{if } i = t+1\text{ and } j \le t \\
		 3, & \text{if } i > t+1 \text{ and } j < i\\  
		 1, & \text{otherwise.} 
	\end{cases}$$
	
	We also provide a tabular representation of $d$ in \cref{fig:lower_bound}.
	
	\begin{figure}[htb]
	\[\begin{array}{c||ccccc|cccccccc|c}
	 d        & c_1    &    & \cdots  &    & c_t    & c_{t+1} & c_{t+2} & c_{t+3} &    & \cdots &    & c_{m-2} & c_{m-1} & c_m    \\ \hline \hline 
	 v_1      & 5      &    & \cdots  &    & 5      & 5       & 5       & 5       &    & \cdots &    & 5       & 5       & 5      \\ 
	          &        &    &         &    &        &         &         &         &    &        &    &         &         &        \\  
	 \vdots   & \vdots &    &         &    & \vdots & \vdots  & \vdots  & \vdots  &    &        &    & \vdots  & \vdots  & \vdots \\  
	          &        &    &         &    &        &         &         &         &    &        &    &         &         &        \\ 
	 v_t      & 5      &    & \cdots  &    & 5      & 5       & 5       & 5       &    & \cdots &    & 5       & 5       & 5      \\ \hline 
	 v_{t+1}  & 5      &    & \cdots  &    & 5      & 1       & 1       & 1       &    & \cdots &    & 1       & 1       & 1      \\ 
	 v_{t+2}  & 3      &    & \cdots  &    & 3      & 3       & 1       & 1       &    & \cdots &    & 1       & 1       & 1      \\  
	 v_{t+3}  & 3      &    & \cdots  &    & 3      & 3       & 3       & 1       &    & \cdots &    & 1       & 1       & 1      \\  
	          &        &    &         &    &        &         &         &         &    &        &    &         &         &        \\  
	 \vdots   & \vdots &    &         &    & \vdots & \vdots  & \vdots  & \vdots  &    &        &    & \vdots  & \vdots  & \vdots \\ 
	          &        &    &         &    &        &         &         &         &    &        &    &         &         &        \\ 
	 v_{m-2}  & 3      &    & \cdots  &    & 3      & 3       & 3       & 3       &    & \cdots &    & 1       & 1       & 1      \\   
	 v_{m-1}  & 3      &    & \cdots  &    & 3      & 3       & 3       & 3       &    & \cdots &    & 3       & 1       & 1      \\  
	 v_m      & 3      &    & \cdots  &    & 3      & 3       & 3       & 3       &    & \cdots &    & 3       & 3       & 1      \\
	\end{array}\]
	\caption{The tabular representation of the metric $d$ in the proof of \cref{thm:lower_bound}.} \label{fig:lower_bound}
	\end{figure}

	We now verify that $d$ is a metric in its voter--candidate form: 
	$d(v_i, c_j) \leq d(v_i, c_{j'}) + d(v_{i'}, c_{j'}) + d(v_{i'}, c_j)$
	for all pairs of voters $v_i, v_{i'} \in \VOTERS$ and candidates $c_j, c_{j'} \in \CANDS$.
	We will distinguish three cases:
	
	\begin{itemize}
	  	\item If $i \le t $ then $d(v_i, c_j) = 5 = d(v_i, c_{j'}) \le d(v_i, c_{j'}) +  d(v_{i'},c_{j'}) + d(v_{i'},c_j)$. 
	  	\item If $i=t+1$ and $j \le t$ then $d(v_{i'}, c_j) \ge 3$, and thus, $d(v_i, c_j) = 5 \le  d(v_i,c_{j'}) + d(v_{i'},c_{j'}) + d(v_{i'}, c_j)$.
		\item In the remaining cases,  $d(v_i, c_j) \le 3 \le d(v_i, c_{j'}) + d(v_{i'}, c_{j'}) + d(v_{i'}, c_j)$.
	\end{itemize}

	Next, observe from the tabular representation in \cref{fig:lower_bound} that the metric $d$ is consistent with the rankings.
	Moreover, since $\floor{m\alpha + 1} = k + \ell = m - t$, we observe that
	$$\cost^\alpha_d(c_j) = \begin{cases}
		 1 & \text{for } j = m, \\ 
		 3 & \text{for } t < j < m, \\
		 5 & \text{for } 1 \leq j \leq t.
	\end{cases}$$
	
	We now show that for every lottery $\wvec \in \Delta_{\CANDS}$, there exists a cyclic shift of the~above metric $d$ under which $\wvec$ incurs an $\alpha$-percentile cost of at least
	$5 - \frac{2(\floor{m\alpha + 1} + 1)}{m}$.
	For each $r \in [m]$, let $d_r$ denote the~metric obtained from $d$ by shifting both voter and candidate indices cyclically by $r-m$, that is,
	$$d_r(v_i,c_j) := d(v_{i-r+m \bmod m}, c_{j-r+m \bmod m}) \quad  \text{for all $i, j \in [m]$}.$$
	
	Since $\prof$ itself is cyclic, each $d_r$ is again consistent with $\prof$, 
	and under $d_r$, candidate $c_r$ plays exactly the~same role that $c_m$ plays under $d$,
	that is, $c_r$ has optimal $\alpha$-percentile cost of $1$ under $d_r$.
	Furthermore, there are exactly $m-t-1$ candidates with cost $3$, and exactly $t$ candidates with cost $5$ for each metric $d_r$.
	
	Now, we fix an arbitrary lottery $\wvec \in \Delta_{\CANDS}$. 
	Averaging the $\alpha$-percentile cost of $\wvec$ over each metric~$d_r$, 
	each candidate $c_j$ appears exactly once as the unique optimal candidate with cost $1$, exactly $m-t-1$ times as a candidate with cost $3$, and exactly $t$ times as a candidate with cost $5$. 
	Therefore, we have \pagebreak
	    \begin{align*}
			\frac{1}{m} \cdot \sum_{r=1}^m \cost^\alpha_{d_r}(\wvec)
			&= \frac{1}{m}\sum_{r=1}^m \sum_{j=1}^m \wcomp{c_j}  \cdot \cost^\alpha_{d_r}(c_j) \\  
			&= \frac{1}{m} \cdot \sum_{j=1}^m \wcomp{c_j} \cdot \left( 5t + 3(m-t-1) + 1 \right) \\
			&= \frac{5t + 3(m-t-1) + 1}{m} \cdot \sum_{j=1}^m \wcomp{c_j} \\
			&= \frac{5t + 3(m-t-1) + 1}{m} \tag{since $\sum_{j=1}^m w_{c_j} = 1$} \\
	        &= 3+2 \cdot \frac{t-1}{m} \\
	        &= 5 - \frac{2\floor{\alpha m + 2}}{m}.  %
		\end{align*}
    
	Thus, there exists an $r^* \in [m]$ 
	such that $\cost^\alpha_{d_{r^*}}(\wvec) \ge 5 - \frac{2\floor{\alpha m + 2}}{m}$.
	Since ${\cost^\alpha_{d_{r^*}}(c_{r^*}) = 1}$, it follows that
	$\dist^\alpha_{\elec}(\wvec) \ge 5 - \frac{2\floor{\alpha m + 2}}{m}$,
	which completes the proof.
\end{proof}

\subsection{Lower Bound for Weighted Tournament Rules}

\begin{figure}[!ht]
\centering
\definecolor{lbCheap}{RGB}{34,116,76}
\definecolor{lbMedium}{RGB}{37,94,145}
\definecolor{lbExpensive}{RGB}{170,75,20}
{\small
\begin{tabular}{cl}
\toprule
Voter & Ranking\\
\midrule
$v_0$ & $00\succ01\succ02\succ10\succ11\succ12\succ20\succ21\succ22$\\
$v_1$ & $11\succ12\succ10\succ21\succ22\succ20\succ01\succ02\succ00$\\
$v_2$ & $22\succ20\succ21\succ02\succ00\succ01\succ12\succ10\succ11$\\
\bottomrule
\end{tabular}
}
\par\medskip

\begin{tikzpicture}[
    >=Stealth,
    candidate/.style={circle,draw,minimum size=7mm,inner sep=1pt,font=\small},
    arc/.style={->,draw=black!80,semithick,shorten <=2pt,shorten >=2pt}
]
    \foreach \i in {0,1,2} {
        \draw[black!35] (4*\i,-0.15) circle[radius=1.25];
        \node[text=black,font=\small] at (4*\i,0.85) {$\i *$};
    }
    \node[candidate,draw=lbCheap,fill=lbCheap!10,text=lbCheap] (00) at (-0.65,0.25) {$00$};
    \node[candidate,draw=lbExpensive,fill=lbExpensive!10,text=lbExpensive] (01) at (0.65,0.25) {$01$};
    \node[candidate,draw=lbMedium,fill=lbMedium!10,text=lbMedium] (02) at (0,-0.85) {$02$};
    \foreach \j/\x/\y in {0/3.35/0.25,1/4.65/0.25,2/4/-0.85} {
        \node[candidate,draw=lbExpensive,fill=lbExpensive!10,text=lbExpensive] (1\j) at (\x,\y) {$1\j$};
    }
    \foreach \j/\x/\y in {0/7.35/0.25,1/8.65/0.25,2/8/-0.85} {
        \node[candidate,draw=lbMedium,fill=lbMedium!10,text=lbMedium] (2\j) at (\x,\y) {$2\j$};
    }
    \foreach \i in {0,1,2} {
        \draw[arc] (\i0) -- (\i1);
        \draw[arc] (\i1) -- (\i2);
        \draw[arc] (\i2) -- (\i0);
    }
    \draw[arc] (1.25,-0.15) -- (2.75,-0.15);
    \draw[arc] (5.25,-0.15) -- (6.75,-0.15);
    \draw[arc] (8,1.1) .. controls (8,2.1) and (0,2.1) .. (0,1.1);
    \node[anchor=west,text=lbCheap,font=\small] at (9.9,0.45) {$\bullet$ cost $1$};
    \node[anchor=west,text=lbMedium,font=\small] at (9.9,-0.15) {$\bullet$ cost $3$};
    \node[anchor=west,text=lbExpensive,font=\small] at (9.9,-0.75) {$\bullet$ cost $5$};
\end{tikzpicture}
\caption{
The nine-candidate example; the label $xy$ denotes $c_{xy}$. 
The diagram shows the $\alpha$-majority digraph for $\alpha\in[\sfrac12,\sfrac23)$. Each arrow between blocks represents all nine arcs in its direction. 
The displayed arcs have weight $2$ in the weighted tournament graph, while their reverse arcs have weight $1$ and are omitted from the diagram. 
The colors show percentile costs under the metric discussed in the intuition paragraph.
\label{fig:weighted-majority-example}
}
\end{figure}
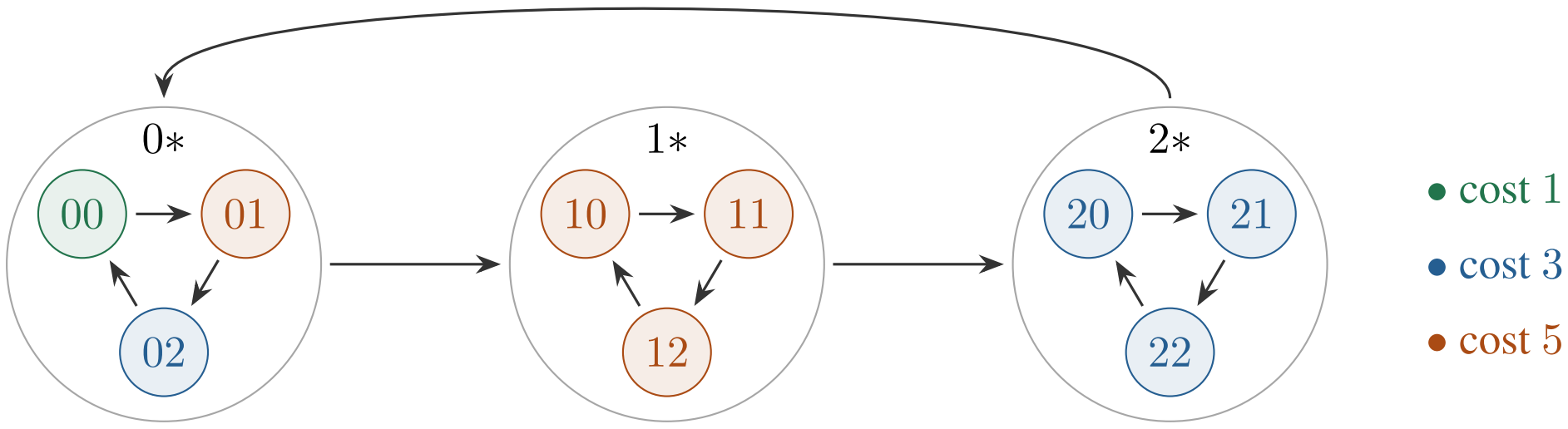

Next, we prove the stronger lower bound for weighted tournament rules, i.e., \cref{thm:weighted-tournament-lower-bound}.
We begin by providing some intuition for the proof. 
Our construction of a family of elections can be considered a recursive generalization of the cyclic preferences from the proof of \cref{thm:lower_bound}.
We illustrate it with a second level of recursion, for $\alpha \in [\sfrac{1}{2}, \sfrac{2}{3})$.
Our illustrative election is shown in \cref{fig:weighted-majority-example}. 
It has $n=3$ voters and $m=9$ candidates.
The candidates are indexed by pairs of digits, and each voter ranks them lexicographically using one of the cyclic orders $0 \succ 1 \succ 2$, $1 \succ 2 \succ0$, and $2 \succ 0 \succ1$.
Thus, the $\alpha$-majority digraph consists of three blocks, each comprising a directed three-cycle,
with the arcs between blocks following the same cyclic pattern. 
In the weighted tournament, each arc of this digraph has weight $2$, and its reverse has weight $1$. 
One can construct a metric consistent with these rankings in which $c_{00}$ has percentile cost $1$, the four candidates whose first nonzero digit is $1$ have cost $5$, and the remaining four candidates have cost $3$. 
Moreover, adding the same pair of digits modulo $3$ to every candidate label in the election and metric
preserves all pairwise vote counts while moving the cost-$1$ candidate to any desired label. 
Since the relabeled weighted tournament is unchanged, any weighted tournament rule must return the same lottery on these nine elections.
Across the nine relabelings, each candidate label has cost $1$ once, cost $3$ four times, and cost $5$ four times.
Averaging therefore shows that on at least one of these elections, the rule has expected cost
at least $(1+4\cdot3+4\cdot5)/9=11/3$, and the same lower bound holds for distortion because the optimal cost is $1$.
Extending the construction recursively to longer digit strings gives a bound approaching $4$.
For general $\alpha\in[\half,1)$, we set $n=\floor{1/(1-\alpha)}+1$ and use $n$ voters and repeated directed $n$-cycles instead of 3-cycles.

\begin{proof}[Proof of \Cref{thm:weighted-tournament-lower-bound}]
    Fix $\alpha \in [\half, 1)$ and set $n=\floor{1/(1-\alpha)} + 1$. Consider a fixed $t>1$ (we will later let $t \to \infty$), and let $m=n^t$.
    We will construct a family of $m$ elections $\elec$ with $n$ voters and $m$ candidates.
    The elections will have the same labeled weighted tournament, as we discussed in the intuition paragraph, and each will have a consistent metric. 
    Under these $m$ metrics, every candidate will have cost $1$ once, cost $5$ exactly $(m-1)/(n-1)$ times and cost $3$ otherwise. Averaging over these elections will then prove the desired bound. 

    Let $X=\set{0,1, \ldots, n-1}^t$ be the set of candidate labels, strings of $t$ digits from $\set{0, \ldots, n-1}$. 
    The candidates $\CANDS = \setbuild{c_{\xvec}}{\xvec \in X}$ are indexed by this set, and the voters are $\VOTERS = \set{v_0, v_1, \ldots v_{n-1}}$. 
    Voter $v_r$ ranks the strings lexicographically according to the following digit order:
    \[ 
    r \succ r+1 \succ \cdots \succ n-1 \succ 0 \succ \cdots \succ r-1.
    \]
    That is, the rankings of the voters form cyclic preferences over $n$ digits.

    For distinct indices $\xvec, \yvec \in X$, let $i$ be their first differing coordinate and let $\delta(\xvec, \yvec) \in \set{0, \ldots n-1}$ be congruent to $y_i-x_i$ modulo $n$. 
    Exactly $n-\delta(x,y)$ cyclic digit orders place $x_i$ before $y_i$. 
    Therefore, the number of voters preferring $c_{\xvec}$ over $c_{\yvec}$ is $n-\delta(\xvec, \yvec)$.
    
    Let $c^*=c_{\zerovec}$ where \zerovec is the all-0 string. 
    Define $B$ as the set of candidates whose first nonzero digit is $1$, and $A = \CANDS \setminus (B \cup \set{c^*})$. 
    The size of $B$ is
    \[ 
    \card{B} = \sum_{i=1}^t n^{t-i} = \frac{n^t-1}{n-1} = \frac{m-1}{n-1}.
    \]
    Define voter--candidate distances by the following table:
    \[
    \renewcommand{\arraystretch}{1.35}
    \begin{array}{c||c|c|c}
    d & \hspace{3ex} c^* \hspace{3ex} & c\in A & c\in B\\ \hline
    v_0 & 1 & 3 & 3\\
    v_1 & 5 & 5 & 5\\
    v_2 & 1 & 1 & 5\\
    v_r,\ 3\le r\le n-1 & 1 &
    \begin{cases}
    1,&\text{if }c\succ_{v_r}c^\star,\\
    3,&\text{if }c^\star\succ_{v_r}c
    \end{cases}
    &3
    \end{array}
    \]
    When $n=3$, the last row is of course an empty set.

    We first verify the triangle inequality $d(v,c) \leq d(v,c') + d(v',c') + d(v',c)$.
    Consider voters $v,v'$ and candidates $c,c'$.
    If $d(v,c) \leq 3$, the triangle inequality holds since all pairwise distances are at least $1$. 
    If $v=v_1$, the triangle inequality clearly holds as well.
    The only remaining case is $v=v_2$ and $c \in B$; here, we use that $d(v',c) \geq 3$.

    Next, we verify the consistency of this metric with the constructed election. Voter $v_0$ ranks $c^*$ first and is equidistant from the remaining candidates. 
    Voter $v_1$ is equidistant from all candidates. 
    For voter $v_2$, the digits $2, \dots n-1$ precede $0$, which precedes $1$. 
    Hence, according to $v_2$'s ranking, $c^*$ precedes all candidates in $B$. 
    For the remaining voters, $c^*$ precedes all candidates in $B$ and the remaining relations are already established by comparison with $c^*$. 
    Thus, $d \sim \prof$.

    By the choice of $n$, we have $1-\frac{1}{n-1} \leq \alpha < 1-\frac{1}{n}$, and since $\alpha \geq \half$, we obtain that $n \geq 3$.
    Therefore, $n-1 > \alpha n > n-2$. 
    Hence, $\floor{\alpha n}=n-2$, so the $\alpha$-percentile cost of a candidate is its $(n-1)^{\text{st}}$ smallest distance to any voter, i.e., its second-largest. Thus,
    
\[
\cost^\alpha_d(c)=
\begin{cases}
1,&c=c^\star,\\
3,&c\in A,\\
5,&c\in B.
\end{cases}
\]

We now construct a modified election for each $\zvec \in X$.
We do so by replacing the candidate label $\xvec$ by $\xvec+\zvec$ in every ranking, where addition (and subtraction) is coordinate-wise modulo $n$.
In other words, we map the candidate $c_{\xvec}$ to $c_{\xvec + \zvec}$.
We write $\elec_{\zvec}$ for the resulting election, and set 
\[ 
d_{\zvec} (v, c_{\xvec}) = d(v, c_{\xvec-\zvec}). \]
This relabeling preserves the triangle inequalities and consistency, and $c_{\zvec}$ becomes the unique cost-$1$ candidate under $d_{\zvec}$. 
Moreover, adding the same string to two labels preserves their first differing coordinate and their digit difference there. 
Thus, for every pair $c,c'$ of candidates, the same number of voters prefer $c$ over $c'$ under \elec and $\elec_{\zvec}$.

Because $\alg$ is a weighted tournament rule, it must have the same winner distribution $\pvec$ under \elec and $\elec_{\zvec}$ for all $\zvec$.
For any fixed candidate $c_{\xvec}$, the string $\xvec-\zvec$ takes each value in $X$ once as $\zvec$ ranges over $X$. 
So $c_{\xvec}$ has cost $1$ once, cost $5$ exactly $\card{B}$ times, and cost $3$ the remaining $m - |B| - 1$ times. 
Therefore, the average expected cost of $\pvec$ across all elections $\elec_{\zvec}$ is
\begin{align*}
    \frac{1}{m} \cdot \sum_{\zvec \in X} \cost^\alpha_{d_{\zvec}} (\pvec) 
    &= \sum_{c \in C} \pcomp{c} \frac{1+3(m-\card{B}-1) + 5 \cdot \card{B}}{m} \\
    &= 3 + \frac{2 (\card{B}-1)}{m} 
    = 3+\frac{2}{n-1}-\frac{2n}{(n-1)m}.
\end{align*}
At least one election $\elec_{\zvec}$ with its consistent metric $d_{\zvec}$ gives \alg an expected cost of at least this average. 
Since the optimal cost is $1$, this proves the same bound on the $\alpha$-percentile distortion. 
Finally, as $t \to \infty$, we have $m \to \infty$, so the subtracted term goes to 0; substituting the definition of $n$ now completes the proof.
\end{proof}

\section{Other Deferred Proofs}
\label{app:other-proofs}

Here, we provide missing proofs from other sections.

\subsection{Closure under Composition}

We first prove \cref{lem:majority-substitution}, showing constructively that $\alpha$-majority digraphs are closed under composition.

\begin{proof}[Proof of \cref{lem:majority-substitution}]

Let $u,u' \in \biguplus_{i \in \nodes} \nodes[i]$ be nodes/candidates of $\dig[H_1, H_2, \ldots, H_{\card{\nodes}}]$.
Let $u \in \nodes[i], u' \in \nodes[i']$.
We distinguish two cases:
\begin{enumerate}
\item If $i \neq i'$, then by definition of digraph composition, we have that $(u,u')$ is an arc of $\dig[H_1, H_2, \ldots, H_{\card{\nodes}}]$ if and only if $(i,i') \in \arcs$.
By the definition of an $\alpha$-majority graph, the latter is equivalent to more than an $\alpha$ fraction of voters in \VOTERS[\dig] preferring $i$ over $i'$.
Each voter $v \in \VOTERS[\dig]$ occurs as the first component of exactly $\prod_i \card{\VOTERS[i]}$ voters in \elec.
Therefore, the fraction of voters $\tilde{v} \in \VOTERS$ who prefer $u$ over $u'$ equals the fraction of voters $v \in \VOTERS[\dig]$ who prefer $i$ over $i'$.
Therefore, $(u,u')$ is an arc of $\dig[H_1, H_2, \ldots, H_{\card{\nodes}}]$ if and only if more than an $\alpha$ fraction of voters in \elec prefer $u$ over $u'$.
\item If $i = i'$, then $(u,u')$ is an arc of $\dig[H_1, H_2, \ldots, H_{\card{\nodes}}]$ if and only if $(u,u') \in \arcs[i]$.
The latter is equivalent to more than an $\alpha$ fraction of voters in \VOTERS[i] preferring $u$ over $u'$.
Each voter $v \in \VOTERS[i]$ occurs as the \Kth{i} component of exactly $\card{\VOTERS[\dig]} \cdot \prod_{j \neq i} \card{\VOTERS[j]}$ voters in \elec.
Therefore, the fraction of voters $\tilde{v} \in \VOTERS$ who prefer $u$ over $u'$ equals the fraction of voters $v \in \VOTERS[i]$ who prefer $u$ over $u'$.
Therefore, $(u,u')$ is an arc of $\dig[H_1, H_2, \ldots, H_{\card{\nodes}}]$ if and only if more than an $\alpha$ fraction of voters in \elec prefer $u$ over $u'$.
\end{enumerate}

This completes the proof that $\dig[H_1, H_2, \ldots, H_{\card{\nodes}}]$ is the $\alpha$-majority digraph of \elec, and thus of closure under composition.
For closure under extensions, note that all digraphs without arcs are $\alpha$-majority digraphs, e.g., by making all pairs of candidates tied with each other.

\end{proof}

\subsection{Positive Game Value on Oriented Digraphs}
\label{subsec:positive-game-value}

Next, we prove \cref{prop:oriented-game-value}, showing that the value of the ABC game is always strictly positive on oriented digraphs.

\begin{proof}[Proof of \cref{prop:oriented-game-value}]
	Let $(\avec,\bvec)$ be a mixed Nash equilibrium of the ABC game $\abcgamedig$ over the oriented digraph \dig.
    Because playing $\avec$ must give Alice at least the same payoff as copying Bob's strategy $\bvec$, we obtain that
	\begin{align*}
		\gamevalue{\abcgamedig}   
		& = \sum_{(j,i) \notin \edges} \acomp{i} \cdot \bcomp{j}  - \sum_{(j,i) \in \edges} \acomp{i} \cdot \bcomp{j} \\
		& \geq \sum_{(j,i) \notin \edges} \bcomp{i} \cdot \bcomp{j}  - \sum_{(j,i) \in \edges} \bcomp{i} \cdot \bcomp{j} \\
		& \geq \sum_{k \in \nodes} \bcomp{k} \cdot \bcomp{k} + \sum_{(i,j) \in \edges} \bcomp{i} \cdot \bcomp{j}  - \sum_{(j,i) \in \edges} \bcomp{i} \cdot \bcomp{j} \tag{\text{because } \dig \text{ is oriented }} \\
		&= \sum_{k \in \nodes} \bcomp{k}^2 \\
		& \ge \card{\nodes} \cdot \left( \frac{1}{\card{\nodes}} \sum_{k \in \nodes} \bcomp{k} \right)^2 = \frac{1}{\card{\nodes}},
	\end{align*}
	where the last inequality used the Cauchy--Schwarz inequality.
\end{proof}

\end{document}